\documentclass[
reprint,
twocolumn,
superscriptaddress,
nofootinbib,
amsmath,amssymb,
aps,
prd,
]{revtex4-2}

\usepackage{graphicx}\usepackage{dcolumn}\usepackage{bm}\usepackage{xcolor}
\usepackage{amsmath}
\usepackage{lipsum}

\usepackage{soul}

\definecolor{darkpink}{RGB}{200,55,113}
\usepackage[
  colorlinks=true,
  linkcolor=darkpink,
  citecolor=green,
  urlcolor=darkpink
]{hyperref}

\definecolor{aicomment}{RGB}{204,85,0}

\begin{document}

\title{Finite-temperature effects on the mass, radius, and love of neutron stars}

\author{Brook Burbridge}
\email{bburb4@illinois.edu}
\affiliation{Illinois Center for Advanced Studies of the Universe \& Department of Physics, University of Illinois Urbana-Champaign, Urbana, IL 61801, USA}

\author{Isaac Legred}
\email{ilegred2@illinois.edu}
\affiliation{Illinois Center for Advanced Studies of the Universe \& Department of Physics, University of Illinois Urbana-Champaign, Urbana, IL 61801, USA}

\author{Carlos Conde-Ocazionez}
\email{carlosc7@illinois.edu}
\affiliation{Illinois Center for Advanced Studies of the Universe \& Department of Physics, University of Illinois Urbana-Champaign, Urbana, IL 61801, USA}

\author{Jacquelyn Noronha-Hostler}
\email{jnorhos@illinois.edu}
\affiliation{Illinois Center for Advanced Studies of the Universe \& Department of Physics, University of Illinois Urbana-Champaign, Urbana, IL 61801, USA}

\author{Nicol\'as Yunes}
\email{nyunes@illinois.edu}
\affiliation{Illinois Center for Advanced Studies of the Universe \& Department of Physics, University of Illinois Urbana-Champaign, Urbana, IL 61801, USA}

\begin{abstract}
Neutron stars are commonly modeled at zero temperature. However, finite-temperature effects can modify their structure and tidal response, motivating an assessment of the zero-temperature approximation used to interpret gravitational waves from binary inspirals and in young proto-neutron stars. 
Within a low-temperature equation of state, we compare two limiting thermal prescriptions, isentropic and globally thermally equilibrated, within a common finite-temperature expansion of the equation of state, assuming $\beta$-equilibrium. 
The stellar models incorporate a crust and an ideal-gas surface extension to describe the transition from the high-density core to the stellar surface. 
We investigate the resulting effects on mass--radius and tidal deformability relations, including the temperature-induced displacement of the cold $\Lambda$--$C$ and binary Love relations for SLy4, as well as the binary tidal deformability as a function of chirp mass. 
Our results demonstrate how the radial distribution of thermal support affects the neutron star structure and tidal observables. 

 \end{abstract}

\maketitle

\section{\label{sec:Introduction}Introduction}

The study of neutron stars (NSs) provides a unique opportunity to explore matter under extreme densities and gravitational fields, bringing together astrophysics and nuclear physics.
The macroscopic structure of static NSs is governed by the Einstein field equations, which describe the relation between matter and spacetime curvature, together with an equation of state (EoS) specifying pressure and energy density as functions of baryon density, temperature, and composition.
The Einstein equations and the EoS determine macroscopic observables, such as mass, radius, and tidal response of NSs. 
However, because the behavior of matter at supranuclear density remains uncertain, the NS EoS is not uniquely determined \cite{Oertel:2016bki,Baym:2017whm,Lovato:2022vgq,Sorensen:2023zkk}.
Constraining the EoS is, therefore, a central objective in the study of compact objects.

The primary observational channels for NSs are gravitational wave (GW) and electromagnetic (EM) measurements.
GW observations of compact binary inspirals with ground-based interferometers \cite{LIGOScientific:2014pky} constrain NS masses and tidal deformabilities, and thus the EoS, as demonstrated by GW170817 \cite{LIGOScientific:2017vwq, Abbott:2018exr, Abbott:2018wiz}.
Complementary constraints on NS mass and radius arise from X-ray timing observations from missions such as the Neutron Star Interior Composition Explorer (NICER)~\cite{Guillot:2019vqp, Bogdanov:2019ixe, Bogdanov:2019qjb, Bogdanov:2021yip, eXTP:2016rzs}, through pulse-profile modeling~\cite{Miller:2019cac, Riley:2019yda, Miller:2021qha, Riley:2021pdl, Choudhury:2024xbk, Miller:2025qfq}.
Together, GW and EM observations provide powerful complementary probes of NS structure and the underlying dense-matter EoS.

Generally, an EoS depends on multiple thermodynamic and compositional variables, such as $p(\varepsilon,T,Y_Q,Y_S,\ldots)$, where $p$ is pressure, $\varepsilon$ is energy density, $T$ is temperature, and $Y_Q$ and $Y_S$ are the charge and strangeness fractions of the baryons, respectively.
For mature NSs, however, the internal temperatures are typically small compared to the characteristic Fermi temperatures ($T_F$) of their constituent particles.
Consequently, thermal contributions to the EoS are often neglected in equilibrium structure calculations, and observations are commonly interpreted using the zero-temperature approximation \cite{Haensel:2007yy, Lattimer:2000nx}.
At zero temperature, pressure is determined by degeneracy effects and nuclear interactions.
Imposing $\beta$-equilibrium and electric charge neutrality with leptons further constrains the particle composition, allowing the EoS to be expressed as a one-dimensional barotropic relation, $p(\varepsilon)$.

Newly formed NSs, however, pass through several distinct thermal stages, each requiring a different modeling framework.
Immediately following a supernova, the remnant exists as a hot proto-neutron star (PNS) in which neutrinos are trapped, since the stellar radius greatly exceeds the neutrino mean free path.
This phase is often modeled using approximately isentropic configurations with entropy per baryon $s/n_B \approx k_B$, where $s$ and $n_B$ are the entropy and baryon number densities, respectively, and $k_B$ is the Boltzmann constant.
Subsequent deleptonization through neutrino diffusion can heat the core and raise its entropy per baryon to $s/n_B \approx 2k_B$.
As the matter becomes transparent to neutrinos, the star enters long-term cooling and gradually approaches thermal equilibrium \cite{Burrows:1986me, Prakash:1996xs,Steiner:2000bi}.

At finite temperature, however, $\beta$-equilibrium alone does not generally reduce the EoS to a barotropic relation, as an additional thermal condition is required to specify the thermodynamic trajectory through the multidimensional EoS.
A common strategy is to assume a simplified thermodynamic profile, such as constant entropy per baryon or isothermality throughout the star \cite{Goussard:1996dp,Burgio:2009be,Lander:2020bou,Laskos-Patkos:2022lgy, Prakash:1996xs}.
In general relativity, isothermality requires uniform redshifted temperature rather than uniform local temperature \cite{Gittins:2024oeh}.
Specifying such a condition allows the EoS to be restricted to a one-dimensional relation, although the corresponding thermodynamic trajectory may need to be determined together with the stellar structure.

The choice of thermal profile can also modify the tidal deformability, which directly affects the phase evolution of the GW inspiral signal.
The existence of universal relations involving tidal deformabilities, in particular, raises the question of how these relations change when finite-temperature effects are included.
For a finite-temperature EoS, relating the equilibrium stellar structure to the tidal response requires care, because thermodynamic derivatives along the background profile need not coincide with those describing adiabatic perturbations.
This motivates examining how the assumed thermal profile affects tidal deformability and departures from the corresponding cold relations.

Previous studies of isothermal and isentropic stars have shown that thermal effects can modify NS structure, tidal deformability, and relations among stellar observables \cite{Kanakis-Pegios:2022abm,Laskos-Patkos:2022lgy,Raduta:2020fdn}.
The importance of the radial thermal structure was further explored by \citet{Guedes:2024gxo}, who used thermal and compositional profiles from core-collapse simulations and examined the sensitivity of tidal properties to the adopted surface cutoff.
More directly relevant to the present work, \citet{Gittins:2024oeh} compared configurations with uniform redshifted temperature and uniform entropy per baryon using the same finite-temperature EoS, focusing on how these prescriptions affect the NS oscillation spectrum.

These studies, however, do not examine how the choice between uniform entropy per baryon and uniform redshifted temperature affects the binary Love relations within a common low-temperature expansion of the EoS.
Finite-temperature thermodynamics is often described using tabulated EoSs \cite{Shen:1998gq, Shen:2011qu, Lattimer:1991nc}, while an expansion about the zero-temperature limit provides an alternative in the low-temperature regime~\cite{Raithel:2019gws}.
In this work, we use the expansion developed by \citet{Mroczek:2024sfp}, with SLy4 as the underlying cold EoS \cite{Douchin:2001sv}, to construct nonrotating NS models assuming $\beta$-equilibrium and freely streaming neutrinos.
The core model is smoothly matched at the pressure level to a tabulated finite-temperature crust \cite{Du:2021rhq}.
For the nonzero-temperature globally thermally equilibrated configurations, we additionally employ an ideal-gas surface extension with a separate atmospheric temperature prescription.

With this thermally-augmented EoS, we solve the Tolman--Oppenheimer--Volkoff (TOV) equations while determining the temperature and baryon chemical potential under each thermal prescription.
The static quadrupolar tidal equations are expressed in terms of derivatives along the equilibrium stellar background after the integration of the structure equations.
We construct sequences by varying the central energy density at fixed central temperature, considering central temperatures from $0$ to $15$~MeV for the isentropic configurations and from $0$ to $5$~MeV for the globally thermally equilibrated configurations.
We compare their radial thermodynamic profiles, mass--radius relations, and tidal deformability--compactness relations.
For binaries whose components share the same thermal prescription and central temperature, we then calculate the binary Love relations between the symmetric and antisymmetric combinations of the component deformabilities, together with the effective binary tidal deformability as a function of chirp mass.
We also examine the sensitivity of the stellar properties to the thermal expansion coefficients, the surface stopping condition, and the atmospheric temperature prescription.

We find that thermal effects primarily manifest as changes in the NS radius, with the magnitude of the effect increasing toward lower central energy densities.
In the isentropic configurations, the temperature decreases rapidly toward the surface, leaving the outer layers comparatively cold and producing modest changes in the stellar structure.
The globally thermally equilibrated interiors, by contrast, retain appreciable thermal support at larger radii and exhibit substantially larger changes in radius.
At fixed central energy density, the temperature-dependent changes in gravitational mass remain at the few-percent level or below, while the radius increases modestly for the isentropic models and by tens of percent for the hottest globally thermally equilibrated models we considered.
The quantitative radius changes in the globally thermally equilibrated configurations remain sensitive to the treatment of the low-density atmosphere.

These differences also appear in the tidal deformability--compactness relation.
At fixed compactness and at the highest central temperatures considered, the displacement from the corresponding cold relation remains below approximately $3.5\%$ for the isentropic configurations but reaches approximately $27$--$61\%$ for the globally thermally equilibrated configurations.
In contrast, the binary Love relations change by only a few percent or less under both thermal prescriptions.
For nearly equal-mass binaries, the effective binary tidal deformability at the highest central temperatures differs from the cold value by approximately $2.4$--$6.0\%$ for the isentropic models and $0.5$--$1.8\%$ for the globally thermally equilibrated models, depending on chirp mass.
Thus, within the SLy4-based models considered here, appreciable changes in radius and in the tidal deformability--compactness relation do not imply comparably large changes in the effective binary tidal deformability.  
By quantifying how thermal structure changes the connection between NS radii and tidal observables, these results provide a basis for assessing finite-temperature effects in the joint interpretation of EM and GW measurements of dense matter.

The remainder of this paper is organized as follows.
In section \ref{sec:Structure of Thermal NSs}, we review the theoretical framework used to model thermal NSs, including the derivation of the TOV equations and the formalism used to compute tidal deformabilities.
Section \ref{sec:EoS} describes the small-temperature expansion, the thermodynamically consistent matching between the core and crust EoSs, and the treatment of the low-density stellar surface. 
In section \ref{sec:Stellar Structure}, we examine the resulting internal structure of the NSs. 
We first compare the radial thermodynamic profiles predicted by the two thermal prescriptions before investigating the corresponding microscopic properties of the stellar interior. 
Section \ref{sec:Properties-of-Hot-NSs} then presents the resulting macroscopic NS properties, including the mass--radius relations, the dependence of stellar mass and radius on central energy density, and several tidal deformability relations relevant to gravitational-wave observations. 
Finally, in section \ref{sec:Discussion}, we discuss the physical implications of our results, the limitations of the present framework, and possible directions for future work.

Throughout this work, we choose Schwarzschild-like coordinates $(t,r,\theta, \phi)$. We use Greek letters $(\alpha, \beta, ...)$ to denote spacetime indices. The metric, denoted $g_{\mu \nu}$ has the signature $(-,+,+,+)$. We use geometric units $(G=1=c)$ for calculating NS macroscopic properties and natural units $\hbar=c=k_B=1$ for thermodynamic quantities such that $s/n_B$ is dimensionless.

\section{\label{sec:Structure of Thermal NSs}The Structure of Thermal neutron stars}

In this section, we review the TOV equations (Sec.~\ref{sec:TOV}) and the derivation of the tidal deformability equations (Sec.~\ref{sec:tides}). Throughout, we comment on where temperature dependence enters the equations of structure. 

\subsection{TOV Derivation}
\label{sec:TOV}
To connect a given EoS to observable macroscopic properties, one must solve the equations governing hydrostatic equilibrium in general relativity.
Henceforth we assume a non-rotating NS, and in this subsection, this star is assumed to be isolated.
In order to determine the mass and radii of a set of NSs with finite temperature, we must first begin with the construction of the TOV equations.
The general line element for a static, spherically symmetric spacetime is given by 
\begin{align}
    ds^{2} = -e^{\nu(r)}dt^{2} + e^{\lambda(r)}dr^{2}+r^{2}d\theta^{2}+r^{2}\sin^{2}\theta d\phi^{2},
    \label{eq:line}
\end{align}
where $\nu(r)$ and $\lambda(r)$ are radial metric functions that characterize the gravitational field of the star.
The solution exterior to the NS is the Schwarzschild metric,
\begin{align}
\nonumber
    ds^{2} &= -\left(1- \frac{2M}{r}\right)dt^{2} + \left(1- \frac{2M}{r}\right)^{-1}dr^{2} \\
    & \quad + r^2\left( d\theta^2 +\sin^{2}\theta d\phi^{2} \right).
\end{align}

Computation of the Einstein tensor along with Einstein's field equations $G_{\mu \nu} = 8\pi T_{\mu \nu}$, as well as the use of a perfect fluid stress-energy tensor, $T^{\mu}{}_{\nu} = \text{Diag}(-\varepsilon,p,p,p)$, and the covariant conservation of this stress-energy tensor, $\nabla_{\mu}T^{\mu}{}_{\nu} = 0$, yields the equations
\begin{align}
    \lambda = -\log \left( 1- \frac{2m}{r} \right),\\
    \frac{d \nu}{dr}=\frac{2(4 \pi p r^{3} + m)}{r(r-2m)}, \\
    \frac{dm}{dr} = 4 \pi r^{2} \varepsilon  \\
    \frac{dp}{dr} = -\frac{(p+\varepsilon)}{2} \frac{d \nu}{dr}.
\end{align}
Here the central boundary conditions are $m(0)=0$ and $p(0)=p_0$ where $p_0$ is the chosen central pressure. 
Since the equations are singular at $r=0$, the numerical integration is initiated at a small but finite radius, $0<r_c\ll R$, using a series expansion about the stellar center tailored to the underlying assumptions of the physical profile, given in Apps. \ref{sec:isentropic-integration} and \ref{sec:gte-integration}.
The integration is continued outward until the pressure reaches the defined surface condition, which is explained further in Sec. \ref{sec:EoS} and App. \ref{sec:error-quantification}.

\subsection{Tidal Deformability Derivation}
\label{sec:tides}

Let us now consider a NS that is not in isolation, but instead, it is perturbed by some external, static, quadrupolar tidal field, $\mathcal{E}_{ij}$. 
The relativistic description of tidal perturbations in compact stars with barotropic EoSs has been extensively studied \cite{Hinderer:2007mb, Binnington:2009bb, Damour:2009vw}. 
If temperature plays a role and/or the matter is out of $\beta$-equilibrium, the EoS is multidimensional, $p(\varepsilon, T, Y_Q,Y_S,\dots)$,
and the treatment of tidal perturbations requires additional care \cite{Penner:2011pd, Sawyer:1989dp}.
In the present work, we therefore formulate the perturbation equations directly in terms of the background stellar structure, without imposing the barotropic relation $\delta p = (dp/d\varepsilon)\delta\varepsilon$.

We begin by introducing a static quadrupolar perturbation of the spherically-symmetric metric.
The perturbed line element is defined as
\begin{align}
\nonumber
    ds^2&=-e^{\nu(r)} \Big[ 1+\epsilon H_0(r) Y_{2m}(\theta, \phi)\Big]dt^2 + \epsilon H_1(r) dr dt \\
    \nonumber
    & + e^{\lambda(r)} \Big[ 1+\epsilon H_2(r) Y_{2m}(\theta, \phi) \Big] dr^2 \\
    \nonumber
    & + r^2 \Big[ 1+\epsilon K(r)Y_{2m}(\theta, \phi)\Big] d\theta^2 \\
    & + r^2 \sin^2(\theta)\ \Big[ 1+\epsilon K(r)Y_{2m}(\theta, \phi) \Big] d\phi^2,
    \label{eq:pert-met}
\end{align}
where $H_0(r)$, $H_1(r)$, $H_2(r)$, and $K(r)$ are radial perturbations to be determined from solving the Einstein equations, and $Y_{2m}(\theta, \phi)$ are $l=2$ spherical harmonics.

The matter sector is modeled as a perturbed perfect fluid.
The nonzero components of the perturbed stress-energy tensor therefore take the form
\begin{align}
    T^t{}_t &= -\bar{\varepsilon} - \delta \varepsilon, \label{eq:pert-1}\\
    T^r{}_r = T^\theta{}_\theta = T^\phi{}_\phi &= \bar{p} + \delta p, \label{eq:pert-2}
\end{align}
where $\bar{\varepsilon}$ and $\bar{p}$ denote the background energy density and pressure, while $\delta p$ and $\delta \varepsilon$ represent their first-order perturbations. 

Substituting these expressions into the perturbed Einstein equations yields a set of relations among the metric perturbations.
From the condition $G^r{}_t = 8\pi T^r{}_t$, it follows that
$H_1(r) = 0$. Similarly, the combination
$\delta G^\theta{}_\theta - \delta G^\phi{}_\phi
 = 8\pi (\delta T^\theta{}_\theta - \delta T^\phi{}_\phi)$
implies
\begin{align}
    H_0(r) = -H_2(r) \equiv H(r).
\end{align}
Using these relations, the mixed component
$G^\theta{}_r = 8\pi T^\theta{}_r$ gives
\begin{align}
    K'(r) = -\Big[H'(r) + H(r)\nu'(r)\Big].
\end{align}

In the conventional derivation, the next step is to determine the energy density perturbation $\delta \varepsilon$ in order to obtain a second-order differential equation for $H(r)$.
For a barotropic EoS, $\delta \varepsilon$ is related to $\delta p$ by 
\begin{align}
\textrm{\underline{Barotropic EoS only}:} \qquad    \delta\varepsilon = \left(\frac{dp}{d\varepsilon}\right)^{-1}\delta p
    = \frac{\delta p}{c_s^2}.
    \label{eq:barotropic-assumption}
\end{align}
The perturbed Einstein equations then give 
\begin{align}
\textrm{\underline{Barotropic EoS only}:} \quad      \delta G^t{}_t - \delta G^r{}_r = -8\pi\left(1+\frac{1}{c_s^2}\right)\delta p .
\end{align}
The $c_s^2$ that appears in the above equation is \textit{not} necessarily adiabatic. That is, in general, the adiabatic and the isothermal speeds of sound are defined via
\begin{align}
   c_{s,adiab}^2 \equiv \left. \frac{dp}{d \varepsilon}\right|_{s/n_B}\,,
   \qquad
   c_{s,isoth}^2 \equiv \left.\frac{dp}{d \varepsilon}\right|_{\mu_B/T}\,,
\end{align}
and these speeds of sound are not necessarily equal to the total derivative of the pressure with respect to the energy density, i.e.
\begin{align}
    c_s^2 \equiv \frac{dp}{dr} \left( \frac{d\varepsilon}{dr} \right)^{-1} \neq c_{s,adiab}^2 \neq c_{s,isoth}^2\,.
\end{align}
For cold and barotropic equations of state, however, all of these speeds of sound happen to coincide\footnote{This is for the assumption that the internal composition of the EoS is irrelevant. Even for $T=0$, any EoS that has more than one species (e.g. protons and neutrons), the adiabatic EoS can be different from $dp/d\varepsilon$. However, we consider only functional forms of the EoS here, so we ignore this different in this work. }, since the EoS is 1-dimensional. When including temperature, as we do in this paper, however, this assumption must be relaxed.

For a barotropic EoS, $dp/d\varepsilon$ is unambiguous, but for a multidimensional EoS, $\delta \varepsilon$ depends on how other thermodynamic variables, $X_i$ (e.g., $\mu$ and $T$ or $s$ and $n_B$), respond to perturbations. In general, we must therefore write
\begin{align}
    \delta \varepsilon = \frac{\partial \varepsilon}{\partial X_i}\delta X_i,
\end{align}
so Eq.~\eqref{eq:barotropic-assumption} is only valid once the thermodynamic trajectory is specified.
Adopting the adiabatic sound speed, $c_{s,adiab}^2=d p/d\varepsilon|_{s/n_B}$, as the closure would impose an isentropic response on the perturbations.
Here the background thermodynamic state is constructed iteratively and is not necessarily isentropic. 
We therefore formulate the static perturbation equations without imposing Eq.~\eqref{eq:barotropic-assumption}.
Instead, $\delta p$ and $\delta\varepsilon$ are obtained from the perturbed Einstein equations and stress-energy conservation.

We determine $\delta p$ directly from the angular components of the perturbed Einstein equations. 
Solving
\begin{align}
    \delta G^\theta{}_\theta + \delta G^\phi{}_\phi = 8\pi\left(\delta T^\theta{}_\theta + \delta T^\phi{}_\phi\right),
\end{align}
yields
\begin{align}
    \delta p(r, \theta, \phi) =
    -e^{-\lambda(r)} H(r) Y_{2m}(\theta,\phi) \frac{\lambda'(r)+\nu'(r)}{16\pi r}.
    \label{eq:delta-p}
\end{align}
We then employ covariant conservation of the stress-energy tensor
to determine the energy density perturbation, whose radial component yields
\begin{align}
    \delta\varepsilon(r, \theta, \phi) \! & = \!
    -\frac{(p \!+ \!\varepsilon)H'}{\nu'}\!Y_{2m} \! - \! \frac{2 \delta p'}{\nu '} \! + \! \frac{e^{-\lambda} \! H  (\lambda' \! \!+ \!\nu')}{16 \pi r }Y_{2m}\,.
    \label{eq:delta-rho}
\end{align}
Let us pause here for a second to meditate on the result we have just obtained. Equations~\eqref{eq:delta-p} and~\eqref{eq:delta-rho} say that the perturbation to the pressure and the energy density are fully determined by background quantities and the metric perturbation. This is curious, to say the least, because it looks like the Einstein equations have forced a particular matter response, without us having specified any of the nuclear microphysics.

How can this be? The answer to this question is rooted in the assumptions we have made to derive Eqs.~\eqref{eq:delta-p} and~\eqref{eq:delta-rho}.  We have required the spacetime to be stationary (i.e.~time-independent), and forced the metric to satisfy the time-independent Einstein equations. More specifically, we have made the time-independent ansatz that the perturbed metric can be written as Eq.~\eqref{eq:pert-met} and the perturbed stress-energy tensor is given by Eqs.~\eqref{eq:pert-1} and~\eqref{eq:pert-2}. However, for non-barotropic EoSs, a solution to the perturbed Einstein equations (that is time independent and satisfies the above hypotheses) may not be possible with a $\delta p$ and $\delta \epsilon$ determined from nuclear microphysics. 

This looks like a problem, but is it, really? The answer is no for two reasons: a microscopic one and a macroscopic one. On the microscopic side,  \citet{Mroczek:2024sfp} has shown that in the low $T$ regime (considered here) $c_{s,adiab}^2 \approx c_{s,isoth}^2$, and thus, they are both approximately $c_{s}^2$, for the cases we consider in this paper. This implies that the local structural response of a NS to perturbations should be approximately similar in the isothermal and the adiabatic cases. On the macroscopic side, \citet{Penner:2011pd} has suggested that non-barotropic contributions (such as the chemical composition gradients) to the static tidal deformability $\Lambda$ are negligible. This need not be the case for the dissipative~\cite{Ripley:2023lsq,Ripley:2023qxo} or the dynamical~\cite{HegadeKR:2024agt, Andersson:2017iav, Hinderer:2016eia} tidal deformability, but both of those are beyond the scope of this paper. Therefore, even though, in principle, time-independence is too strong of a condition to impose when studying finite-temperature effects on NSs in general, for the specific calculations we have in mind here, this approximation is suitable.

Now let us substitute Eqs.~\eqref{eq:delta-p} and~\eqref{eq:delta-rho} into the perturbed combination
\begin{align}
G^r{}_r - G^t{}_t - 8\pi(T^r{}_r - T^t{}_t) = 0,
\end{align}
and, retaining only first-order perturbations, we obtain the second-order differential equation governing the metric perturbation $H(r)$, 
\begin{align}
    \label{eq:tid-mas}
    H''(r )= A H(r) + B H'(r),
\end{align}
where
\begin{align}
\nonumber
    A &= \frac{-1}{2 r^2 \nu '(r )} \{-2 r  \big[ \lambda ''(r )+\nu ''(r )\big]\\ \nonumber
    & +\lambda '(r ) \big[-r ^2 \nu '(r )^2 +4 r  \nu '(r )+2 \big]+\\ \nonumber
    &  2 r  \lambda '(r )^2 +\nu '(r ) \big[-12 e^{\lambda (r )}+2 r ^2 \nu ''(r )+2\big]\\ 
    & \quad -r ^2 \nu '(r )^3+6 r  \nu '(r )^2 \},
\end{align}
and
\begin{align}
\nonumber
    B &= \frac{1}{2 r  \nu '(r )^2} \{32 \pi  r  e^{\lambda (r )} p'(r ) \\
    & \quad
    +\nu '(r ) \big[r  \nu '(r )+2\big] \big[\lambda '(r ) -\nu '(r )\big]\}.
\end{align}
When employing the barotropic assumption, as given in Eq.~\eqref{eq:barotropic-assumption}, this expression collapses to the standard static one~\cite{Hinderer:2007mb}.

Using the background TOV equations and their radial derivatives, we can eliminate the metric derivatives and the pressure gradient from these coefficients, obtaining
\begin{align}
    A &= \frac{4(m+4\pi r^3p)^2}{r^2(r-2m)^2}
    + \frac{6-4\pi r^2(5\varepsilon+9p)}{r(r-2m)}
    \nonumber\\
    &\quad + \frac{4\pi r^2\varepsilon'}{m+4\pi r^3p},
    \\
    B &= -\frac{2}{r}
    -\frac{2m+4\pi r^3(p-\varepsilon)}{r(r-2m)}.
\end{align}
The energy-density derivative remains because the TOV equations determine the pressure gradient, while the corresponding energy-density gradient also depends on the EoS and the chosen thermal profile.
Here $\varepsilon'$ is evaluated along the equilibrium stellar background.

To integrate Eq.~\eqref{eq:tid-mas} simultaneously with the TOV equations, it is convenient to reduce it to first-order form.
Following the standard approach (see~\citet{Hinderer:2007mb}), we introduce the dimensionless function
\begin{align}
y(r) = \frac{rH'(r)}{H(r)} .
\end{align}
Substituting this definition into the previous equation yields the first-order differential equation
\begin{align}
    y'(r) = r A + B y(r) + \frac{1}{r}\big[y(r) - y(r)^2\big]\,.
    \label{eq:yPrime}
\end{align}

This formulation allows the tidal perturbation equations to be integrated simultaneously with the TOV equations.
The resulting $y$ that results from solving this equation, evaluated at the stellar surface $y_* = y(R)$ determines the tidal Love number, 
\begin{align}
\nonumber
    k_2 &= \frac{8C^5}{5}(1-2C)^2 \left[ 2 + 2C(y_*-1)-y_* \right] \times \\
    \nonumber
    & \{ 2C (6-3y_*+3C(5y_*-8)) + 4C^3 \times \\
    \nonumber
    & \left[ 13- 11y_*+C(3y_*-2) + 2C^2(1+y_*) \right] +\\
    & 3(1-2C)^2 \left[ 2 - y_*+2C (y_*-1) \right] \log(1-2C)\}^{-1}.
\end{align}
where $C = M/R$ is the stellar compactness. Finally, the tidal Love number is used to define the tidal deformability through the expression 
\begin{align}
    \Lambda = \frac{2k_2}{3C^5}.
\end{align}
Notably, integration of Eq.~\eqref{eq:yPrime} does not require prior specification of the adiabatic sound speed.
This is particularly useful for the finite-temperature configurations considered here, for which the thermodynamic state is iteratively constructed alongside the stellar structure. 
The regularity conditions at the stellar center and the numerical treatment of the central region are discussed in Apps.~\ref{sec:isentropic-integration} and \ref{sec:gte-integration}. 
The resulting surface value $y_*$ is then matched to the exterior Schwarzschild solution through the standard expression for $k_2$ above.

\section{\label{sec:EoS}Equation of State}

When describing NS matter, it is useful to consider how the composition and state of matter change with baryon number density, $n_B$, as well as the temperature, $T$.
The outer layers of a NS correspond to the lowest $n_B$. They are composed of heavy nuclei embedded in an electron gas, with the electrons becoming relativistic at sufficiently high densities.
At $T$ below $\sim 10^9$~K, the outer layers crystallize \cite{Carreau:2019tiv,Fantina:2019lbd}, forming a solid crust, but at higher $T$ it may appear as a liquid plasma \cite{Potekhin:2000ye,Chamel:2008ca}.
As one probes deeper inside the NS at higher $n_B$ neutrons begin to drip out of the nuclei until at large enough $n_B$ is reached the matter is composed of free protons, neutrons, and leptons.  There $T$ effects can affect the onset of neutron drip and/or the relevant nuclei at specific $n_B$ \cite{RavlicNatureComm2023}. 
Around nuclear saturation densities $n_{\rm sat}\sim 0.16\,fm^{-3}$ the matter acts a strongly-interacting liquid of nucleons whose properties can be constrained by nuclear experiments and chiral effective field theory \cite{Drischler:2021kxf,MUSES:2023hyz}. 
At sufficiently high densities at the core of a NS, additional degrees of freedom, such as hyperons or deconfined quarks, may become relevant \cite{Oertel:2014qza,Most:2018eaw,Annala:2019puf,Oertel:2016bki}, though the composition of the densest regions remains uncertain \cite{Mroczek:2024sfp,Huang:2024rvj}. Finite $T$ effects on the core may lead to new phase transitions  or critical points \cite{Gulminelli:2013qr,Demircik:2021zll}, but outside of phase transitions finite $T$ effects are generally considered to be small at large $\mu_B$. 

In microscopic approaches, the finite-$T$ occupation of Fermionic states is described by the Fermi--Dirac distribution.
A wide variety of approaches to thermal NS matter exists, including finite-$T$ mean-field, variational, and other microscopic frameworks \cite{Friedman:1981qw,Prakash:1996xs,Shen:1998gq,Dexheimer:2009hi,Shen:2011qu, Moustakidis:2008hg}.
These approaches provide detailed descriptions of finite-$T$ matter, but the thermal corrections are generally model dependent and can even vary within a given model depending on its underlying parameters.
Two models that produce similar $T=0$, barotropic $p(\varepsilon)$ relations can differ at finite temperature.
This can arise from gapped phases \cite{Gholami:2025yqf}, complex phase transitions at finite $T$, or the model-dependent onset of hyperons or additional mesons.
Thus, it can be useful to describe the cold EoS and its thermal corrections separately.

Practically, modeling of the EoS typically separates the crust of the EoS and the core of the EoS in entirely different frameworks, since their physics, composition, and even the application of special relativity changes so dramatically between these two regimes. Then, a merging procedure is used (see e.g. \cite{ReinkePelicer:2025vuh}) when the EoS have overlap in their regime of validity, typically at some point around $n_{\rm sat}$, to connect these two different EoS. Already, merging EoS at $T=0$ presents challenges because certain choices must be about the appropriate observables to merge \cite{ReinkePelicer:2025vuh} and this problem is enhanced at finite $T$ if one requires that the EoS remains thermodynamically consistent across the merging regime. 

In this work, we construct the finite-$T$ EoS by combining a microscopic crust EoS (crustDFT) \cite{Du:2021rhq} 
 with a core EoS that includes SLy at $T=0$ \cite{Douchin:2001sv} combined with a finite-$T$ expansion of the high-density EoS from \cite{Mroczek:2024sfp}.
 We point out that this approach is to build the framework for future finite $T$ studies where one could systematically vary different components of the EoS. 
At $T>0.6$ MeV, the tabulated EoS does not reach low enough $n_B$ for our simulations. Thus,
we additionally append an ideal-gas atmosphere when the crust table does not extend to the density required by our surface condition.

\subsection{Finite T Expansion of the Core}

The finite $T$-expansion \cite{Mroczek:2024sfp} at the core
is taken at fixed chemical potentials, such that the relevant expansion parameter is $T/\mu_B\ll 0.1$ for the temperatures we explore here.
While this formalism can also accommodate quark degrees of freedom \cite{Gholami:2025yqf}, here we will only consider simple temperature effects - similar to what could be found in npe matter. 
We assume that the matter remains in $\beta$-equilibrium, so that we do not need to consider an independent expansion in the charge chemical potential, $\mu_Q$.
We also assume freely streaming neutrinos, so that trapped-neutrino contributions need not be included.
With these assumptions, we express the EoS in terms of temperature, $T$, and baryon chemical potential, $\mu_B$.

The finite-temperature expansion gives
\begin{align}
n_B(T,\mu_B) \!
    &= \! n_B(\mu_B)\big|_{T=0} \!
    + \frac{1}{2} \!
      \left.\frac{\partial^2 s(T,\mu_B)}
      {\partial T\partial\mu_B}\right|_{T=0,\mu_B} \! \! \! \! \! \!T^2 \!
      + \! \mathcal{O}(T^3), \\
p(T,\mu_B) \!
    &= \! p(\mu_B)\big|_{T=0} \!
    + \! \frac{1}{2} \! \left.\frac{\partial s(T,\mu_B)}
      {\partial T}\right|_{T=0,\mu_B} \! \! \! \!T^2 \!
      + \! \mathcal{O}(T^3), \\
s(T,\mu_B)
    &= \left.\frac{\partial s(T,\mu_B)}
      {\partial T}\right|_{T=0,\mu_B}\! \! \! T + \mathcal{O}(T^2), \\
\varepsilon(T,\mu_B)
    &= s(T,\mu_B)T+n_B(T,\mu_B)\mu_B-p(T,\mu_B). \label{eq:Gibbs}
\end{align}
Here $n_B$, $p$, $s$, and $\varepsilon$ denote the baryon number density, pressure, entropy density, and energy density, respectively.
The $T=0$ SLy EoS enters through the leading-order terms $n_B|_{T=0}$ and $p|_{T=0}$. Our choice of SLy was primarily to restrict ourselves to only nucleonic degrees of freedom since the testing in \citet{Mroczek:2024sfp}  of the finite $T$ expansion was only focused on npe matter and we have not yet included the appropriate gapped terms here to consider color superconducting phases \cite{Gholami:2025yqf}.

The thermal corrections depend on how quickly the entropy vanishes at the $T=0$ limit and its variation with chemical potential.
In \citet{Mroczek:2024sfp}, it was found that for npe matter in the relativistic mean-field (RMF) approximation this derivative grows approximately linearly with $\mu_B$.
Thus, here, we explicitly assume a linear dependence on chemical potential, motivated by those previous calculations.
We therefore parameterize this dependence as
\begin{align}
    \nonumber
    \left. \frac{\partial s\left( T, \mu_B \right)}{\partial T}\right|_{T=0, \mu_B} &=  s_{T} + s_{T, \mu_B} \,  (\mu_B - 1000)\,,
\end{align}
where
\begin{align}
    s_{T} &\equiv
    \left.\frac{\partial s\left( T, \mu_B\right)}{\partial T}\right|_{T=0, \mu_B=1000\text{MeV}}\,,
    \\
    s_{T, \mu_B} &\equiv \left.\frac{\partial ^2 s\left( T, \mu_B\right)}{\partial T\partial \mu_B}\right|_{T=0, \mu_B=1000\text{MeV}}\,.
\end{align}
In practice, we estimate the second derivative $s_{T,\mu_B}$ by a first-order finite difference of Fig.~3 of \citet{Mroczek:2024sfp} between $\mu_B=1000$ and $2000$~MeV to be
\begin{align}
    s_{T}
    & = 1.3\times10^5\,\mathrm{MeV}^2,
    \label{eq:dsdTValue} \\
    s_{T, \mu_B}
    & = 50\,\mathrm{MeV}.
    \label{eq:dsdTdmuValue}
\end{align}
We examine the sensitivity of the resulting stellar observables to these values in App.~\ref{sec:error-quantification}.

\subsection{Crust EoS}

For the crust, we adopt the crustDFT EoS from the MUSES collaboration, which was developed by \citet{Du:2021rhq} by extending the homogeneous nucleonic matter model of \citet{Du:2018vyp} through the inclusion of an ensemble of nuclei.
The crustDFT EoS incorporates constraints from nuclear mass measurements, proton-proton scattering phase shifts, and neutron-star observations, while also being informed by microscopic many-body calculations, such as $T=0$ neutron matter calculations from quantum Monte Carlo methods.
Potentials are based on realistic 2- and 3-body forces derived from chiral effective field theory, with finite-$T$ thermal contributions obtained from many-body perturbation theory.
The resulting EoS is constructed to satisfy thermodynamic consistency across the full density range.
We select the $\beta$-equilibrated entries from the crustDFT table and interpolate the resulting thermodynamic quantities onto the $(T,\mu_B)$ grid used in our stellar-structure calculations.

Because the temperature can fall below the lowest tabulated value near the stellar surface, particularly in the isentropic configurations, we also extend the table from $T=0.1$~MeV to $T=0$.
To extend crustDFT to lower temperatures and obtain a finer temperature grid, we employ a two-step procedure at each fixed $n_B$. 
First, we extend the EOS to $T=0$ by fitting the lowest-temperature data points. 
Specifically, $\varepsilon, p,$ and $\mu_B$ are fitted as quadratic functions of $T^2$, using the five lowest-temperature points. 
The corresponding low-temperature values are then obtained by evaluating these fits at five additional temperature points between $T=0$ and $T=0.1$ MeV. 
For $s$, we assume a quadratic temperature dependence, $s(T)=a_s T^2$, with the coefficient $a_s$ determined through a least-squares fit to the same low-temperature data. 
This functional form is motivated by the observed behavior of $s/T^2$, which exhibits less variation with temperature than $s/T$ in the low-temperature regime. 
Second, we refine the temperature grid between each pair of consecutive original temperature points by inserting five additional points using quadratic interpolation. 
This interpolation is performed independently for $\varepsilon, p, s,$, and $\mu_B$ at each fixed $n_B$. 
The original EoS data points are retained, resulting in an extended EoS table with improved temperature resolution and coverage down to zero temperature.
Further discussion on the preservation of the thermodynamic relations is given after outlining the stitching procedure between the core and crust EoS.

\begin{figure}[htbp]
    \centering
    \includegraphics[width=1 \linewidth]{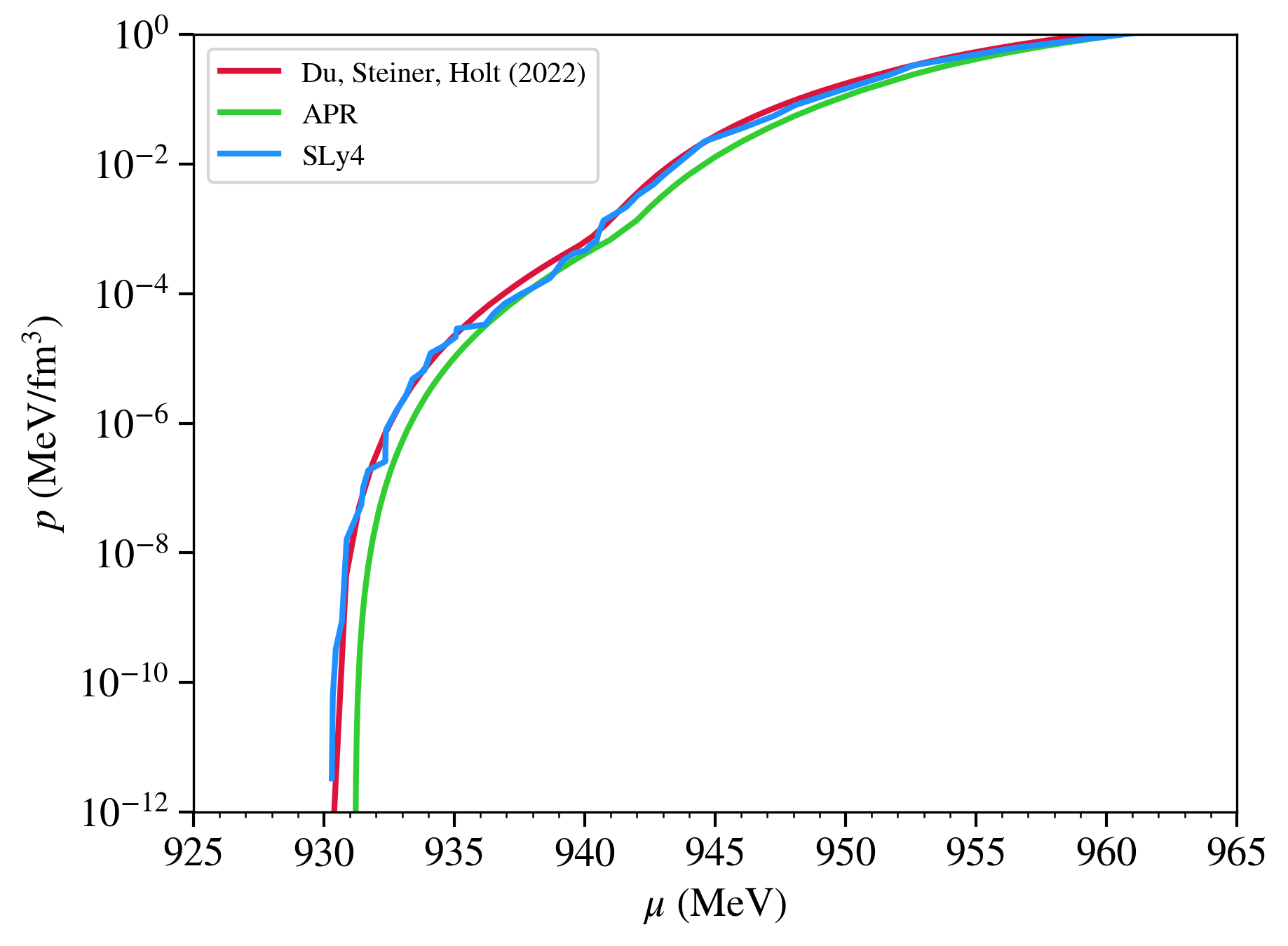}
    \caption{Pressure as a function of baryon chemical potential in the vicinity of the crust-core transition ($\mu_B \approx 925-975$ MeV). The crust EoS of Du, Steiner, and Holt (2022), using its $T=0$ extended slice, is shown in red, while the candidate zero-temperature core EoSs are SLy4 (blue) and APR (green).  }
    \label{fig:APRSlyCrustComp_PvMu}
\end{figure}

As a consistency check, to see if our extrapolation to the $T=0$ limit for crustDFT is reasonable, we compare it to other well-known crust EoS at $T=0$ in Fig.\ \ref{fig:APRSlyCrustComp_PvMu}. 
We compare our extended crustDFT to both the $T=0$ version of  APR \cite{Akmal:1998cf} and SLy4 \cite{Douchin:2001sv}. 
The SLy4 EoS follows the crust pressure profile relatively closely throughout the transition region. To ensure the best continuity possible as we increase $n_B$, we decided to adopt SLy as the core $T=0$ EoS throughout this work as well.
The APR EoS, however, exhibits a larger deviation, which is at least partly due to a different value for the nucleon mass in APR relative to the Skyrme models.
This difference demonstrates that not all combinations of core and crust EoSs naturally provide a smooth transition.

\subsection{Core--Crust Matching Procedure}
\label{subsec: Core--Crust Matching Procedure}

Let us now describe the procedure we used to connect the finite-$T$ core expansion to the tabulated crust EoS, while maintaining thermodynamic consistency.
Around nuclear densities $n_{\rm sat}$, higher-order terms in the finite-$T$ expansion become increasingly important due to the lower $\mu_B$, such that the finite $T$ expansion breaks down at smaller and smaller $n_B$.
Thus, we transition between the finite-$T$ core EoS and the crust EoS across a density threshold of $n_{B, \rm sw}\equiv n_{\rm sat}/2$.

\begin{align}
    n_B(\mu_{\mathrm{transition}},T)
    =\frac{1}{2}n_{\mathrm{sat}}.
\end{align}
The value of $\mu_{\mathrm{transition}}$ obtained in this preliminary integration is then used to construct the matched EoS for that stellar configuration.

Holding $\mu_{\mathrm{transition}}$ fixed, we define the interpolation functions
\begin{align}
    f_{\pm}(\mu,T)
    =\frac{1}{2}\left[
    1\pm\tanh\left(
    \frac{\mu-\mu_{\mathrm{transition}}}{\Gamma(T)}
    \right)\right],
\end{align}
and combine the core and crust pressures as
\begin{align}
\nonumber
    p( T, \mu_B) &= f_{+}(T, \mu_B)  \, p_{\mathrm{core}}(T, \mu_B)  \\
    & \quad + f_{-}(T, \mu_B)  \, p_{\mathrm{crust}}(T, \mu_B) .
\end{align}
Here $\Gamma(T)$ sets the width of the matching region, and we choose $\Gamma(T)=a+bT^2$.
The two thermal prescriptions use the same underlying core and crust EoSs, but generally reach the matching density at different temperatures.
We therefore choose the transition widths separately to provide a smooth core--crust connection in each case,
\begin{align}
    \Gamma_{\rm isentropic}(T) &= 8 + 0.1T^2,\\
    \Gamma_{\rm therm.~eq.}(T) &= 3 + 0.1T^2,
\end{align}
where $T$ and $\Gamma$ are expressed in MeV.
These widths are part of our matching prescription and affect the interpolated pressure and its thermodynamic derivatives in the transition region.

We obtain the remaining thermodynamic quantities by differentiating the matched pressure,
\begin{align}
    n_B\left( T, \mu_B\right) = \left.\frac{\partial p\left (T, \mu_B \right )}{\partial \mu_B}\right|_{T}, \\
    s\left( T, \mu_B\right) = \left.\frac{\partial p(T,\mu_B) }{\partial T}\right|_{{\mu_B}}.
\end{align}
The derivatives act on the interpolation functions as well as on the component pressures, giving
\begin{align}
\nonumber
    n_B(T, \mu_B)  &= \frac{\partial f_+(T, \mu_B)}{\partial \mu} p_{\mathrm{core}}(T, \mu_B) \\
    \nonumber
    & \quad + f_+(T, \mu_B)  n_{B,\mathrm{core}}(T, \mu_B) \\
    \nonumber
    & \quad + \frac{\partial f_-(T, \mu_B)}{\partial \mu_B} p_{\mathrm{crust}}(T, \mu_B) \\
    & \quad + f_-(T, \mu_B)  n_{B, \mathrm{crust}}(T, \mu_B),
\end{align}
and
\begin{align}
\nonumber
    s(T, \mu_B)  &= f_+(T, \mu_B)  s_{\mathrm{core}}(T, \mu_B) \\
    \nonumber
    & \quad + f_-(T, \mu_B)  s_{\mathrm{crust}}(T, \mu_B) \\
    \nonumber
    & \quad + \frac{\partial f_+(T, \mu_B)}{\partial T} p_{\mathrm{core}}(T, \mu_B) \\
    & \quad + \frac{\partial f_-(T, \mu_B)}{\partial T}  p_{\mathrm{crust}}(T, \mu_B).
\end{align}
The interpolation derivatives are
\begin{align}
    \frac{\partial f_\pm(\mu, T)}{\partial \mu} &= \pm\Bigg[ 2 \Gamma(T) \cosh^{2}\left( \frac{\mu - \mu_{\mathrm{transition}}}{\Gamma (T)} \right) \Bigg]^{-1}, \\
    \frac{\partial f_\pm(\mu, T)}{\partial T} &= \mp \frac{b T(\mu - \mu_\mathrm{transition})}{ \Gamma^2} \times \\
    & \Bigg[ \cosh^{2}\left( \frac{\mu - \mu_{\mathrm{transition}}}{\Gamma (T)} \right) \Bigg]^{-1}.
\end{align}
Since $\Gamma'(0)=0$, the interpolation introduces no additional entropy contribution at zero temperature.
The energy density is then obtained from the Gibbs relation, Eq.~\eqref{eq:Gibbs},
\begin{align}
    \varepsilon(T, \mu_B)\!  &= \! -p(T, \mu_B)  \!+\! T s(T, \mu_B)  \!+\! \mu_B n_B(T, \mu_B).
\end{align}
We repeat the stellar-structure integration using the matched EoS, holding $\mu_{\mathrm{transition}}$ fixed.

To examine whether the thermodynamic relations are preserved across the core–crust transition, we verify the consistency of the identities $s = \left.\partial p/\partial T \right|_{\mu_B}$ and $n_B = \left.\partial p/\partial \mu_B \right|_T$.
To this end, we independently calculate the derivatives of the $p$ with respect to $T$ and $\mu_B$ within the transition region and compare the resulting values with the corresponding $s$ and $n_B$. 
We find that the maximum fractional difference in $n_B$ is approximately $5\%$, consistent with the level of error already present in the core and crust EoSs. 
For $s$, the maximum fractional difference is considerably smaller, reaching only approximately $0.2\%$.

\subsection{Extension to Surface}

In the crustDFT tables, the minimum $n_{B, \rm min,table}(T)$ provided depends on the $T$ slice. In fact, $n_{B, \rm min,table}(T)$ increases with $T$, which can become problematic because due to difficulties that arise determine the surface condition. 
For the globally thermally equilibrated configurations especially, the outer layers remain hot, such that the table does not always extend to the necessary $n_{B, \rm surf}$, used to define the stellar surface. 
To overcome this problem, we append a nonrelativistic ideal-gas atmosphere below a chosen density threshold, $n_{B, \rm thesh}$, to continue the integration to the common surface cutoff. 
In the cases we examine, this is approximately equivalent to transitioning to an ideal gas when the temperature exceeds
$T_{min}^{IG}=10^{-2}$ MeV at the number density $n_{B, \rm thesh} = 10^{-6} n_{\rm sat}$.

In the atmosphere, we continue to solve the TOV equations for pressure and mass and adopt the gas model
\begin{align}
    \varepsilon = n_Bm_N + \frac32 p,
    \label{eq:ideal gas eps}
\end{align}
where $m_N$ is the neutron rest mass taken to be 939~MeV, and
\begin{align}
    n_B = Ap/T,
    \label{eq:ideal gas nB}.
\end{align}
The constant $A$ is, in principle, related to the number of baryons per effective particle, but in practice is determined from the values of $n_B$, $p$, and $T$ at the crust--atmosphere to keep the density profile continuous.

For the ideal gas extension, we assume $s/n_B=\rm constant$ and use the first law,
\begin{align}
de &= Td(s/n_B) - p d(1/n_B),\\
&=  - p d(1/n_B)
\label{eq:de}
\end{align}
where $e=\varepsilon/n_B$ is the energy per baryon and the first term vanishes.
Using Eqs.~\eqref{eq:ideal gas eps}, ~\eqref{eq:de}, we obtain
\begin{align}
    \frac{1}{A} \left( \frac{3}{2} d \ln T - d \ln n_B \right) = 0.
\end{align}
Combining this with the weak-field limit of the TOV expression for $dp/dr$ and the ideal gas relationship between $n_B$ and $p$ given in Eq. ~\eqref{eq:ideal gas nB}, we find the lapse rate
\begin{align}
    \frac{dT}{dr} = -\frac25 A m_N g.
    \label{eq:ideal gas dTdr}
\end{align}
Here $g$ is gravitational acceleration in units of inverse length,
\begin{align}
    g = \frac{m + 4 \pi r^3 p}{r^2(1-2m/r)}.
\end{align}
During numerical integration, $r$ is dimensionless and scaled with respect to the solar mass, $M_\odot$, so $dT/dr$ with respect to this numerical coordinate is expressed in MeV.

We define the stellar surface using a common baryon number-density cutoff for all configurations.
For isentropic configurations and the $T=0$ models, this cutoff is applied directly to the crust EoS, whereas for nonzero-temperature globally thermally equilibrated configurations, it is applied after the transition to the ideal-gas atmosphere.
To assess the sensitivity of the stellar solutions to this choice, we vary the stopping density over $n_B/n_{\rm sat}=10^{-8}$--$10^{-12}$, as detailed in Appendix~\ref{sec:error-quantification}.
Based on these tests, we adopt $n_{B, \rm surf}=10^{-9} n_{\rm sat}$ for all configurations, including $T=0$, to balance numerical stability with computational efficiency.

\section{\label{sec:Stellar Structure}Stellar Structure}
We here calculated the properties of non-rotating NSs at finite temperature. We begin by presenting the two thermodynamic profiles we use (the isentropic one and the thermally-equilibrated one). Then, we proceed with the microscopic structure, focusing on number density, pressure and energy density profiles. 

\subsection{Thermodynamic Profiles}

Let us begin by investigating how different thermal prescriptions, namely isentropy ($s/n_B=\rm constant$) and global thermal equilibrium ($T/\mu_B= \rm constant$), modify the microscopic thermodynamic profiles of an individual NS.
These underlying differences in the thermodynamic profile can also lead to quantitative macroscopic differences in the properties of a NS.

\subsubsection{Isentropic Configuration} 
\label{subsec: microscopic isentropic}
The isentropic configuration assumes that the entropy per baryon  remains constant ($s/n_B=\rm constant$) throughout the NS interior.  Such an approximation is valid when the system cools adiabatically or, in other words, when the system does not experience any dissipation, such as in the case of an ideal fluid. 
The $s/n_B=\rm const.$ approximation is commonly used to model newly-born PNSs shortly after thermalization, when the entropy deposited during the supernova is approximately conserved throughout the stellar interior. 
Under this approximation, the local temperature is not prescribed directly, but instead it follows implicitly from the EoS through isentropic trajectories.

Normally, crust-to-core EoS are provided along grids of constant $T,\mu_B$ such that finding a trajectory of $s/n_B=\rm const.$ requires interpolation and root-finding. 
To solve for the isentropic stellar structure of the neutron star, we assume that $s/n_B=\rm const$ throughout the star and equal to its central value, $(s/n_B)_c$, which is fixed by the central temperature $T_c$ and baryon chemical potential $\mu_B^c$. 
The core EoS is grided in terms of $T,\mu_B$ and for each point in the grid it provides  the pressure $p(T,\mu_B)$, entropy density $s=(\partial p/\partial T)_{\mu_B}$, and baryon number density $n_B=(\partial p/\partial\mu_B)_T$.

We integrate the TOV equations using a logarithmic enthalpy variable.
At each integration step $i$, the enthalpy per baryon,
\begin{align}
    h_i = \frac{\varepsilon_i+p_i}{n_{B,i}}\,,
\end{align}
is therefore known. 
Here we have two unknowns:  temperature $T_i$ and baryon chemical potential $\mu_{B,i}$ at each step, but then we also have 2 constraints:
\begin{align}
    h_i&= \mu_{B,i}+T_i\left(\frac{s}{n_B}\right)_c\,,
    \label{eq:conditions-1}\\
     \left(\frac{s}{n_B}\right)_c&=\frac{s(T_i,\mu_{B,i})}{n_B(T_i,\mu_{B,i})}\,,
    \label{eq:conditions-2}
\end{align}
such that we can extract $T_i,\mu_{B,i}$ from the EoS using a  root-finder. 

At vanishing entropy (i.e. $T=0$) this is trivial because the EoS is 1-dimensional such that $\mu_{B,i}$ is single-valued for each point in $n_{B,i}$. 
However, at finite $T$, we first use
Eq.~\eqref{eq:conditions-1} to eliminate $T_i$,
\begin{align}
    \label{eq:T-elimination}
    T_i =
    \frac{h_i-\mu_{B,i}}{\sigma}\,
\end{align}
where we define $\sigma\equiv(s/n_B)_c$.
We therefore need only rootfind on a 1--dimensional function of $\mu_{B,i}$  given by Eq.~\eqref{eq:conditions-2} 
\begin{align}
    \label{eq:master-function}
    F(\mu_{B,i})
    =
    \frac{s\bigl((h_i-\mu_{B,i})/\sigma,\mu_{B, i}\bigr)}
         {n_{B}\bigl((h_i-\mu_{B,i})/\sigma,\mu_{B,i}\bigr)}
    -\sigma = 0\,.
\end{align}
Such an approach reduces our problem to a 1-dimensional root search in $\mu_{B,i}$, restricted to  chemical potentials within the domain of the EoS. Once  $(T_i,\mu_{B,i})$ is obtained, we can determine the remaining thermodynamic properties from the EoS. We repeat this procedure at each step, which keeps the stellar profile isentropic. 
Details of the numerical implementation are provided in Appendix~\ref{sec:isentropic-integration}.

Let us provide an illustrative example of this procedure for pedagogical reasons. Consider the toy EoS
\begin{align*}
    p(T,\mu_B)
    =
    \frac{K}{2}\left[(\mu_B-\mu_0)^2+T^2\right],
\end{align*}
where $K>0$ has units of pressure divided by energy squared and $\mu_0$ is a constant reference chemical potential, which we take here to be $\mu_0=939$~MeV. The thermodynamic derivatives of the EoS give
\begin{align*}
    s=KT,
    \qquad
    n_B=K(\mu_B-\mu_0),
    \qquad
    \frac{s}{n_B}=\frac{T}{\mu_B-\mu_0}.
\end{align*}
Using Eq.~\eqref{eq:conditions-1}, we again obtain $T_i=(h_i-\mu_{B,i})/\sigma$ for nonzero $\sigma \equiv(s/n_B)_c$.
Substituting this expression into the entropy-per-baryon constraint, Eq.~\eqref{eq:conditions-2}, for the toy EoS gives
\begin{align}
\sigma = \frac{T_i}{\mu_{B,i}-\mu_0}
&=\frac{h_i-\mu_{B,i}}
         {\sigma (\mu_{B,i}-\mu_0)}\\
\mu_{B,i}&=\frac{h_i + \sigma^2 \mu_0}{1+\sigma^2}
\end{align}
which in our toy model can be solved directly (in the last line). For a required entropy per baryon $(s/n_B)_c=1$ and a local enthalpy
$h_i=949$~MeV, the solution is $\mu_{B,i}=944$~MeV, which then yields
$T_i=5$~MeV.
For the EoSs considered in this work, an analytic solution, so we must perform a rootfind on the function $F(\mu_{B,i})$ defined in Eq.~\eqref{eq:master-function} to find $\mu_{B,i}$, and then compute $T_i$ using Eq.~\eqref{eq:T-elimination}.

\begin{figure}[htbp]
    \centering
    \includegraphics[width=1\linewidth]{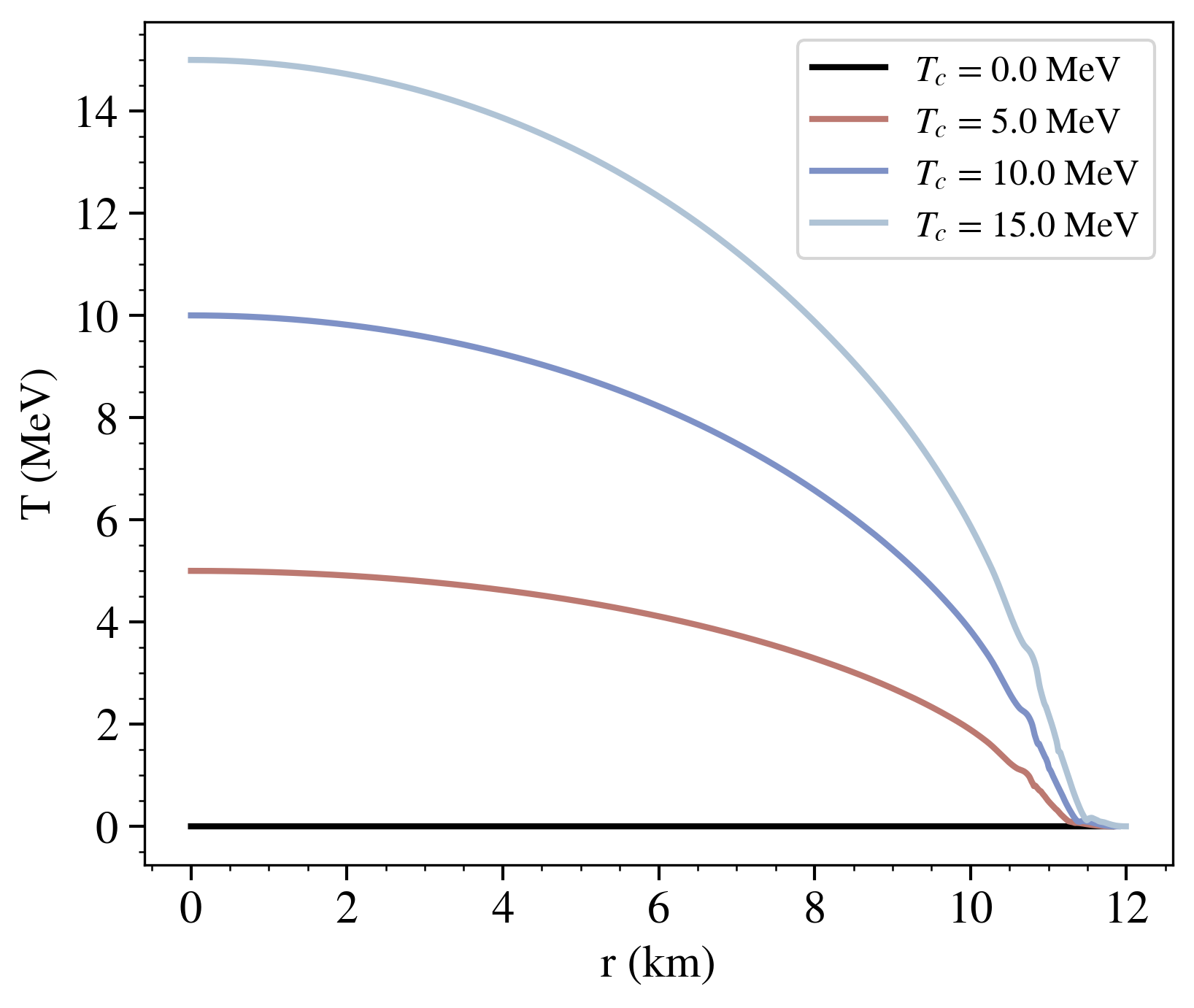}
    \caption{Radial temperature profile for the isentropic configuration with central temperatures $T_c=0,5,10$, and 15 MeV, shown from red to blue in order of increasing temperature. All configurations are given the same central energy density, $\varepsilon_c = 500 $ MeV/fm$^3$. The stellar masses of these configurations are $\sim 1.270, 1.273, 1.282,$ and 1.298 M$_\odot$ respectively. In all cases, the temperature decreases rapidly with radius, approaching approximately zero at the stellar surface. The small feature near $r\approx 11$ km corresponds to the center of the core-crust transition region and arises from the smooth matching procedure. 
}
    \label{fig:Isen_TvR}
\end{figure}

Let us now leave this pedagogical example and return to our isentropic configuration. Figure \ref{fig:Isen_TvR} shows the radial temperature profiles for central temperatures $T_c = 0, 5, 10,$ and 15 MeV at a representative central energy density, $\varepsilon_c = 500$ MeV/fm$^3$.
In all cases, the temperature decreases monotonically with radius.
The decline is particularly steep in the outer core and crust, approaching zero in the exterior parts of the NS.
Because of this, the outer crust remains comparatively cold and not capable of substantially modifying the macroscopic structure of the NSs.
Consequently, thermal effects are largely confined to the stellar interior.

Small oscillations are visible near the stellar surface and arise from the one-dimensional root-finding procedure used to recover the thermodynamic variables from the constant-entropy condition.
As the $n+B\rightarrow 0$ and the core-crust transition is encountered, the inversion becomes increasingly ill-conditioned and the temperature grid in the crust EoS becomes insufficiently sparse, leading to modest numerical fluctuations in the constructed $T$ profile.
These fluctuations do not affect the global stellar properties discussed in this work.

\begin{figure}[htbp]
    \centering
    \includegraphics[width=1\linewidth]{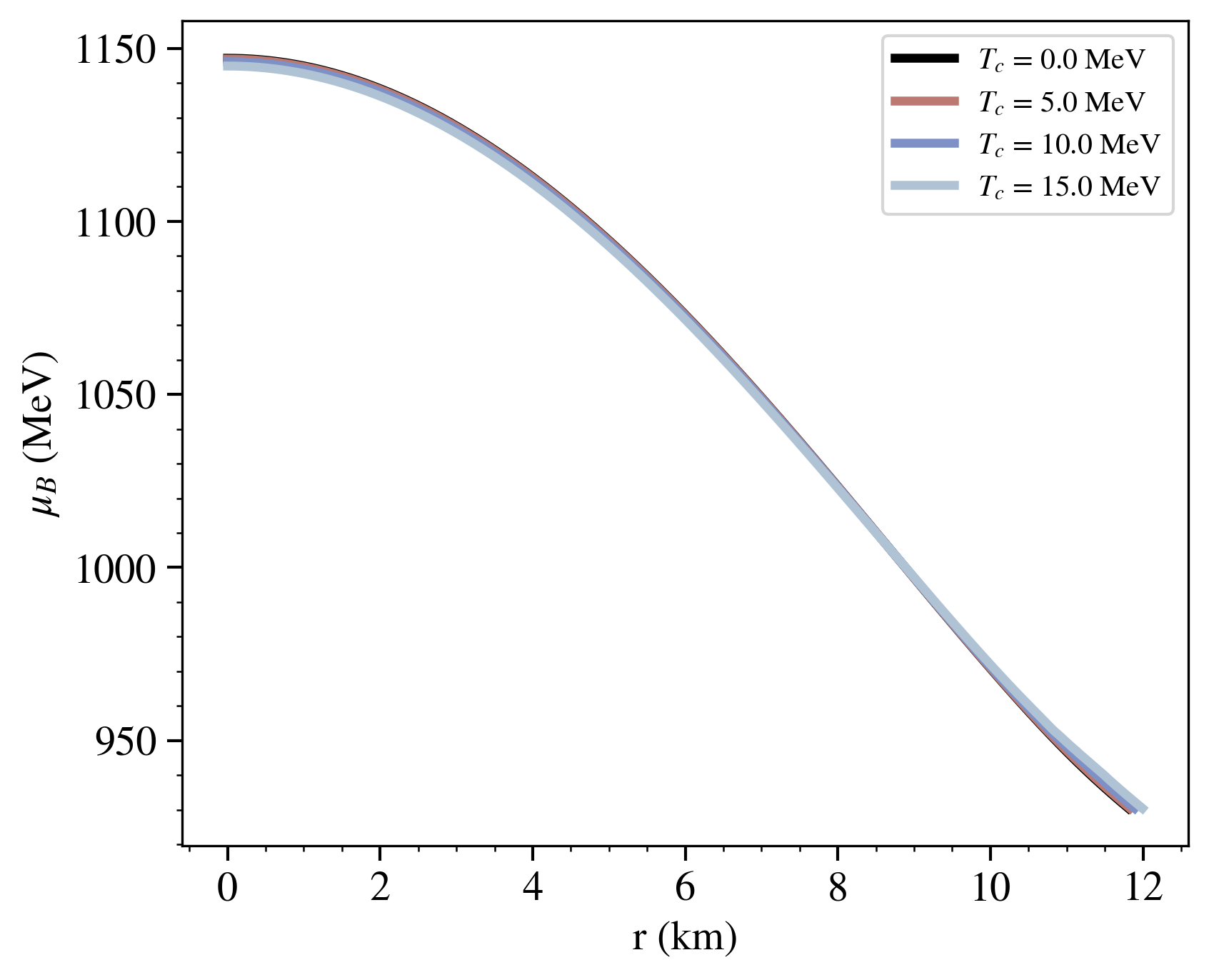}
    \caption{Radial baryon chemical potential profile for the isentropic configuration with central temperatures $T_c=0,5,10$, and 15 MeV, shown from red to blue in order of increasing temperature. All models have the same central energy density, 500 MeV/fm$^3$. }
\label{fig:Isen_muBvR}
\end{figure}

The corresponding $\mu_B$ profiles are shown in Fig.~\ref{fig:Isen_muBvR}, which present very little sensitivity to the core temperature. Unlike the temperature profile, the chemical potential profile decreases smoothly and monotonically from the stellar center to the surface, with little numerical noise. 
This behavior reflects its close relation with the baryon density and demonstrates that the inversion procedure remains well-conditioned for $\mu_B$, even in the low-density regime.

Throughout the isentropic calculations, we ensure that from our numerical algorithm that the entropy per baryon is conserved radially throughout the NS. We have checked this fact carefully for central temperature $T_c=0, 5, 10$, and 15 MeV and central energy density $\varepsilon_c=500$ MeV/fm$^3$. We find the $s/n_B$ is conserved to within $\sim$3\% throughout the star, with largest variations near the surface of the near, due to temperature quickly approaching zero there.

\subsubsection{Globally Thermally-Equilibrated Configuration}
\label{subsec: microscopic GTE}

Global thermal equilibrium provides an alternative thermal configuration in which heat transport is sufficiently efficient to eliminate net heat flux. 
This approximation is expected to be most applicable to mature NSs whose interiors have had sufficient time to thermally equilibrate.
In realistic NSs, this approximation is expected to apply only at relatively low $T$.
Nevertheless, we also consider somewhat larger $T$'s here in order to explore the behavior of the finite-$T$ EoS outside its most astrophysical relevant regime, and to facilitate comparison with the isentropic model.

In general relativity, thermal equilibrium requires a uniform redshifted $T$ rather than a uniform local $T$. For the static metric in Eq.~\eqref{eq:line}, this requirement is expressed by the Tolman--Ehrenfest relation \cite{Tolman:1930ona},
\begin{align}\label{eqn:Tolman–Ehrenfest}
    T e^{\nu/2}=\mathrm{constant}.
\end{align}
Here $\nu$ is the metric function appearing in the time–time component of the static, spherically symmetric line element, $g_{tt} = -e^{\nu(r)}$. 
The factor $e^{\nu/2}$ relates the proper time of a static local observer to the coordinate time t, $d\tau = e^{\nu/2}dt$, and therefore encodes the gravitational redshift.
Differentiating this relation and using the hydrostatic equilibrium equation, $dp/dr=-(p+\varepsilon)(d\nu/dr)/2$, gives
\begin{align}
    \frac{dT}{dr}
    =-\frac{T}{2}\frac{d\nu}{dr}
    =\frac{T}{p+\varepsilon}\frac{dp}{dr}.
    \label{eq:dTdr-main}
\end{align}
Thus, the local $T$ decreases outward even though the star is in thermal equilibrium.

The chemical-potential gradient follows from the Gibbs--Duhem relation and the Euler identity for the charge-neutral, $\beta$-equilibrated, neutrino-free matter considered here,
\begin{align}
    dp &= s\,dT+n_B\,d\mu_B,
    \\
    \varepsilon+p &= Ts+\mu_B n_B.
\end{align}
Combining these identities with Eq.~\eqref{eq:dTdr-main} gives
\begin{align}
    \frac{d\mu_B}{dr}
    &=\frac{1}{n_B}\left(
        \frac{dp}{dr}-s\frac{dT}{dr}
    \right)
    =\frac{1}{n_B}\left(
        1-\frac{Ts}{p+\varepsilon}
    \right)\frac{dp}{dr}
    \nonumber\\
    &=\frac{\mu_B}{p+\varepsilon}\frac{dp}{dr},
    \label{eq:dmudr-main}
\end{align}
where the last equality follows from $\varepsilon+p=Ts+\mu_B n_B$. Equation \ref{eq:dmudr-main} is the differential form of Klein's condition for diffusive equilibrium, $\mu_B e^{\nu/2}=\mathrm{cont.}$ \cite{Klein:1949fbf}, where $\mu_B$ is the baryon chemical potential including the baryon rest energy.
At $T\neq 0$, the Klein conditions together with the Tolman–Ehrenfest relation Eq.\ (\ref{eqn:Tolman–Ehrenfest}) imply that $\mu_B/T$ is constant throughout the interior. Further details, including the numerical integration procedure, are provided in Appendix~\ref{sec:gte-integration}.
Unlike in isentropic case, it is straightforward to hold $\mu_B/T=\rm const. $ throughout the star, such that no special root-finding procedure is required.

\begin{figure}[htbp]
    \centering
    \includegraphics[width=1\linewidth]{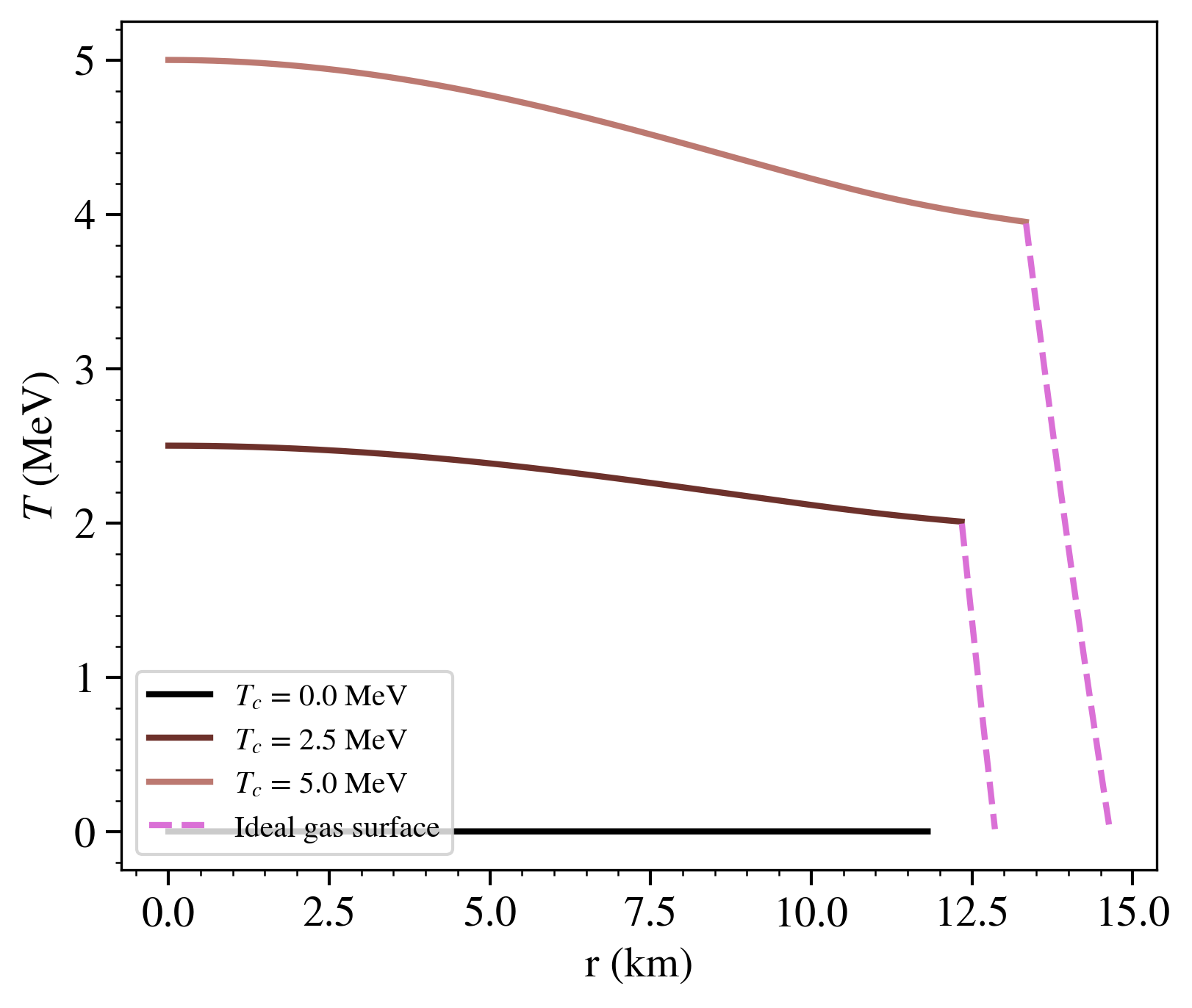}
    \caption{Radial temperature profile for the globally thermally-equilibrated configuration with central temperatures $T_c=0,2.5$, and 5 MeV, shown from red to blue in order of increasing temperature. All configurations are given the same central energy density -- 500 MeV/fm$^3$. The stellar masses of these configurations are $\sim 1.270, 1.272,$ and 1.276 M$_\odot$ respectively. 
}
    \label{fig:GTE_TvR}
\end{figure}

Figure \ref{fig:GTE_TvR} shows the resulting $T$ profiles for $T_c=0,2.5,$ and 5 MeV at $\varepsilon_c = 500$ MeV/fm$^3$.
Unlike the isentropic configuration, $T$ decreases only gradually throughout the stellar interior as required by the global thermal equilibrium condition and the Tolman-Ehrenfest theorem. 
Consequently, $T
$ remains appreciable throughout nearly the entire stellar interior, making the low-density extension essential for consistently defining the stellar surface.
A pronounced change in slope occurs within the ideal gas extension, where the thermal gradient is no longer governed by thermal equilibrium and the dense-matter EoS, but rather by the atmospheric approximation and isentropy.

\begin{figure}[htbp]
    \centering
    \includegraphics[width=1\linewidth]{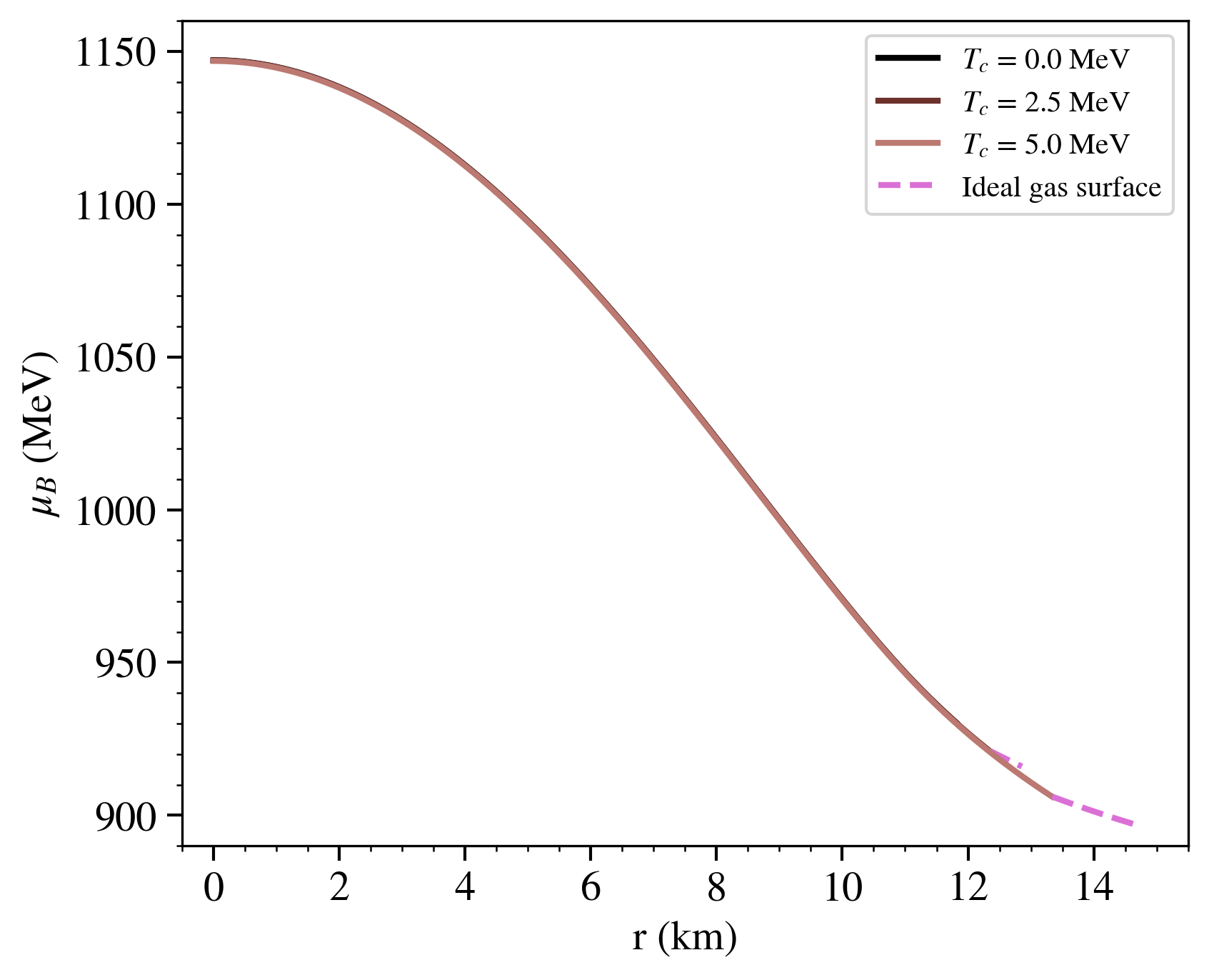}
    \caption{Radial baryon chemical potential profile for the globally thermally-equilibrated configuration with central temperatures $T_c=0,2.5$, and 5 MeV, shown from red to blue in order of increasing temperature. All models have the same central energy density, 500 MeV/fm$^3$. 
}
    \label{fig:GTE_MuBvR}
\end{figure} 

\begin{figure}[htbp]
    \centering
    \includegraphics[width=1\linewidth]{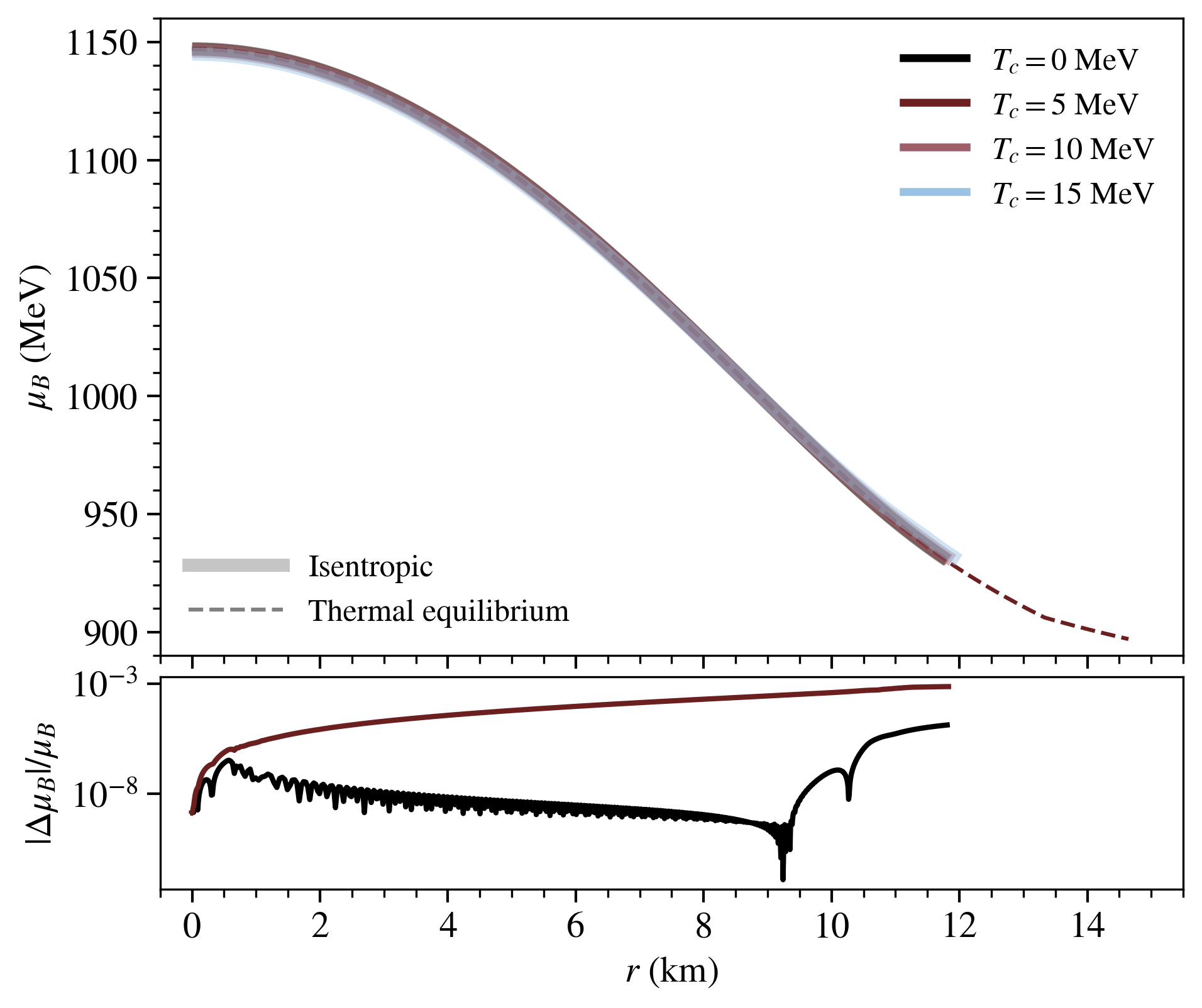}
    \caption{Radial baryon chemical potential profile for the isentropic and thermally equilibrated configurations, plotted together with the fractional difference, $|\delta \mu_B|/\mu_B = |\mu_{B, \rm T.E.} - \mu_{B, iso}|/\mu_{B,iso}$. Residuals show the differences between the two configurations remains at a sub-percent level.}
\label{fig:MuBvR_comparison}
\end{figure}

The $\mu_B$ profiles, shown in Fig.~\ref{fig:GTE_MuBvR}, remain qualitatively similar to those obtained for the isentropic configuration. This comparison is further probed in Fig. \ref{fig:MuBvR_comparison}, which shows that the fractional difference in $\mu_B$ between the two configurations remains below $\sim 0.1\%$. 
In particular, we observe that the $\mu_B$ profile is highly insensitive to the core temperature. 
This is because $\mu_B$ is primarily determined by the density profile rather than the thermal prescription. 
Additionally, because the temperatures evaluated within this work are well below the Fermi temperature (i.e. $T\ll T_F$), the temperature effects are only relevant in $p$, but not in $\mu_B$.
Although both thermal prescriptions produce similar $\mu_B$ profiles, they predict substantially different $T$ distributions.

As in the isentropic case, we verified that the imposed thermal condition is maintained during the integration. For the globally thermally-equilibrated configurations, this requires $\mu_B/T$ to remain constant throughout the NS interior. Excluding the ideal-gas atmosphere, where the equilibrium conditions are not imposed, the ratio remains constant to floating-point precision for the $T_c=2.5$ and $5$~MeV configurations at $\varepsilon_c=500$~MeV/fm$^3$.

\begin{figure*}[t]
    \centering
    \includegraphics[width=.49\textwidth]{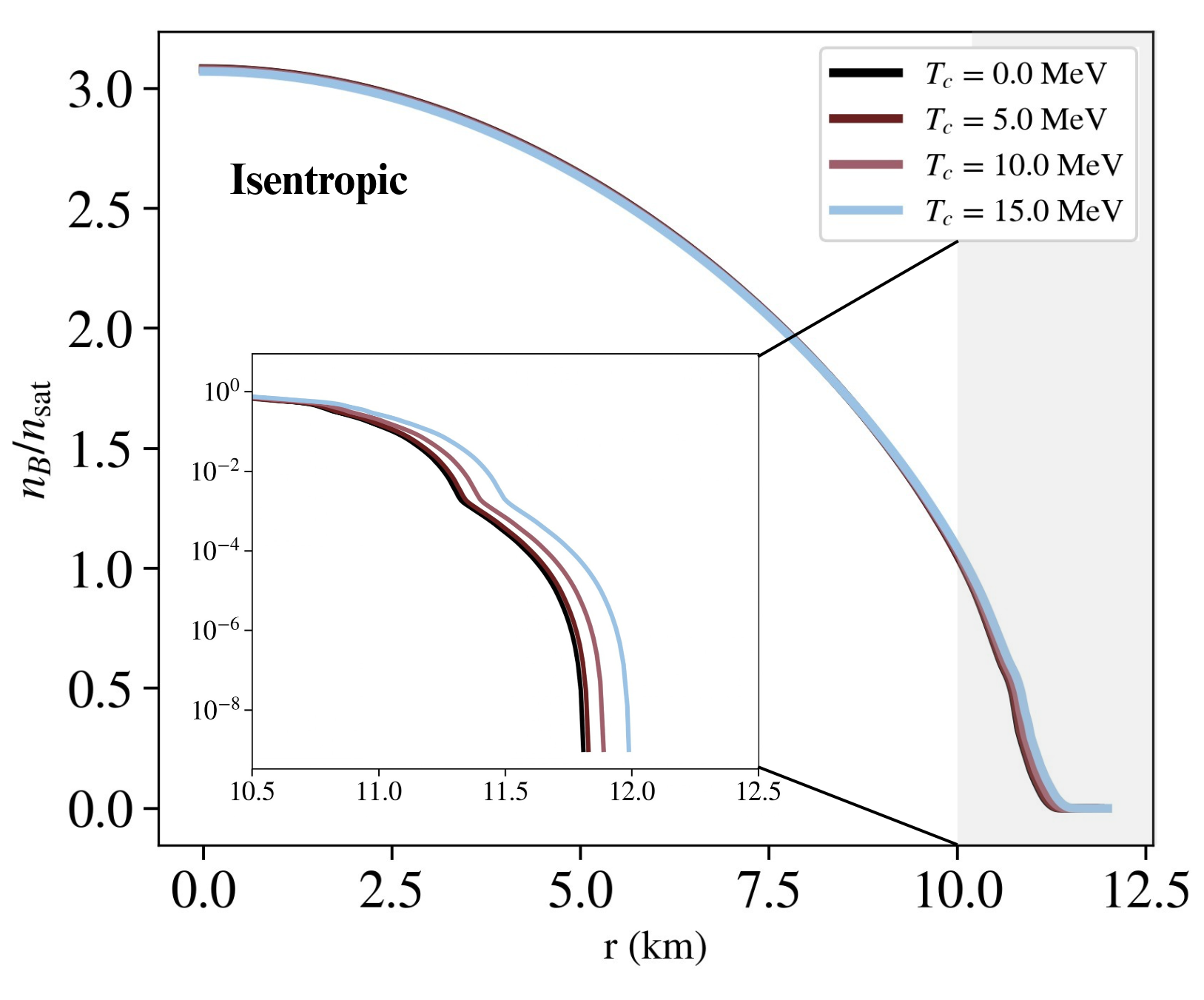}
    \includegraphics[width=.49\textwidth]{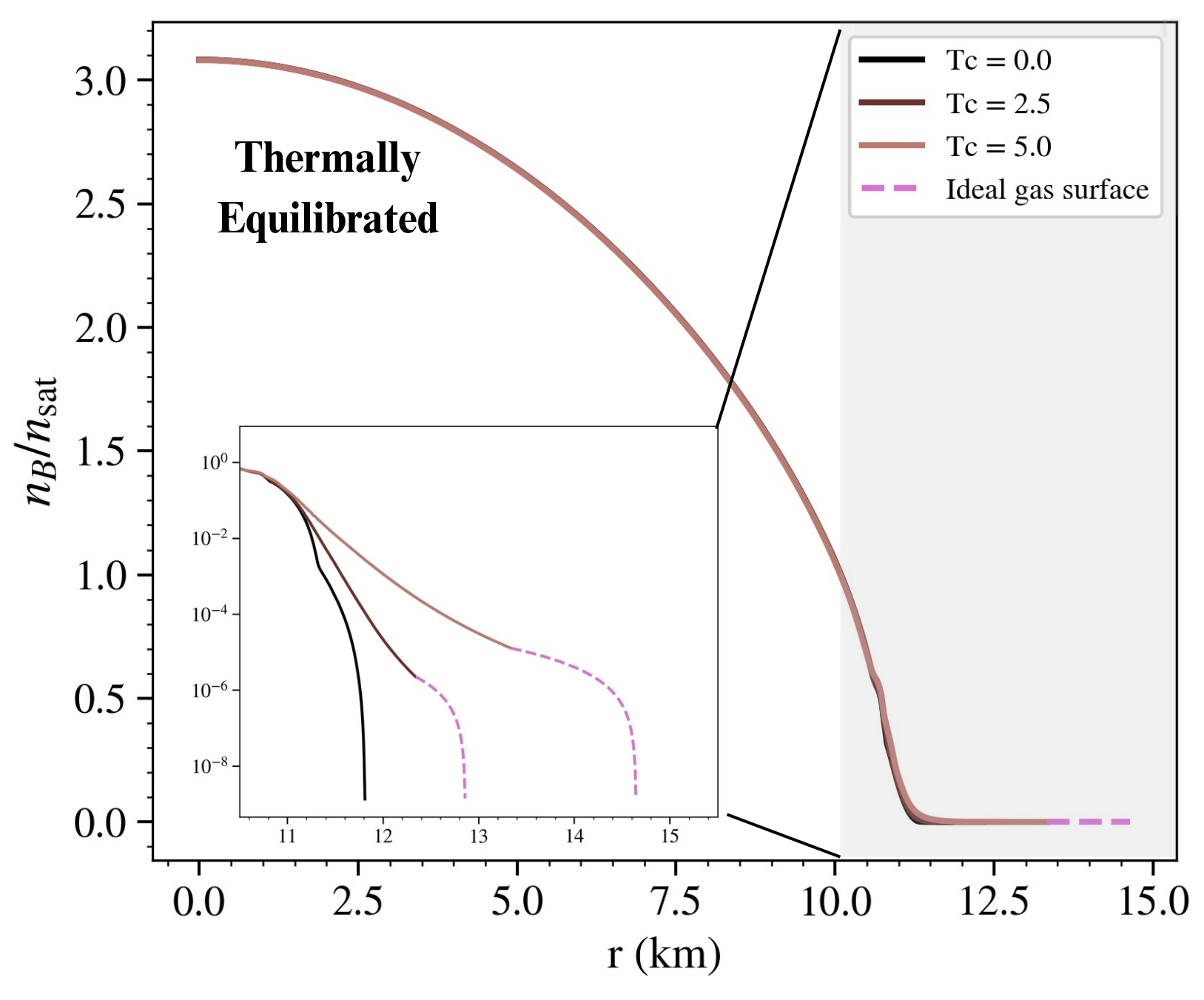}
    \caption{Baryon number density profile $n_B/n_{\rm sat}$ vs. radial coordinate $r$, comparing \emph{(left)} isentropic with central temperatures $T_c = 0,5,10$, and 15 MeV and \emph{(right)} global thermal equilibrium configurations with central temperatures $T_c = 0, 2.5,$ and 5 MeV. 
}
    \label{fig:nB_comparison}
\end{figure*}

\subsection{Microscopic Structure}

Let us now present the impact of thermal effects on the microscopic properties of the individual NS configurations, focusing on the baryon density, pressure and energy density, so as to better inform the thermal effects on the macroscopic properties. 
The microscopic analysis will reveal a consistent distinction between the two thermal prescriptions.
Under the isentropic assumption ($s/n_B=\rm const.$), thermal effects remain concentrated toward the stellar interior, producing only modest modifications to the local thermodynamic quantities. 
In contrast, global thermal equilibrium  ($\mu_B/T=\rm const.$) maintains elevated temperatures over a much larger fraction of the star, resulting in significant changes to the pressure and density structure of the low-density outer layers.
These differences suggest that the globally thermally-equilibrated models should exhibit substantially larger changes in macroscopic observables, including the stellar radius and tidal deformability, than the isentropic models.

\subsubsection{Number Density Profile}
To identify the microscopic origin of the changes in macroscopic stellar properties, we first examine the radial distribution of $n_B$ in Fig.\ \ref{fig:nB_comparison}. 
Since the radius of a NS is determined primarily by its lower-density regions, changes in the density profile provide insight into how thermal effects modify the stellar structure. 
The left panel of Fig.\ \ref{fig:nB_comparison} shows the radial dependence of $n_B$ normalized by the nuclear saturation density ($n_{\rm sat}=0.16$/fm$^3$) for the isentropic configurations with $T_c=0,5,10,$ and 15 MeV.
We focus on the models with the lowest central energy density examined in this work, $\varepsilon_c=500$ MeV/fm$^3$ corresponding to $M \approx 1.27 \rm M_\odot$, where the largest temperature-induced changes in the radius are observed. Within the central core, the number density profiles remain similar across the temperature range considered, with slightly lower densities for the higher-$T$ configurations.
The $n_B/n_{\rm sat}$ profiles cross near $r\simeq 8.2$~km, beyond which the hotter configurations have higher baryon densities at the same radius. 
This enhancement in baryon density with higher $T$ is not surprising, given that $\mu_B(r)$ is very similar across $T$. What that implies is that you have approximately the same $\mu_B$ at a give $r$, but different underlying $T$. Since $n_B(T,\mu_B)$ increases with $T$ at a fixed $\mu_B$ for thermodynamic stability, then this must be the case. 
This crossing is not associated with the crust-core transition region, which occurs around 10.75 km.

For the globally thermally-equilibrated configurations, the right panel of Fig.~\ref{fig:nB_comparison} presents the corresponding number density profiles for $T_c=0,2.5,$ and 5~MeV.
While the differences appear modest on a linear scale, the logarithmic inset highlights the higher densities maintained at larger radii by the hotter configurations.
These differences are concentrated in the low-density outer layers and modify the stellar envelope more strongly than in the isentropic case.
The additional thermal support in these layers produces the changes in stellar radius, while the dense core remains largely governed by the zero-temperature EoS.
While one might initially think that the isentropic case has a slightly larger $T$ dependence on $n_B/n_{\rm sat}$ that is not really the case due to the larger range in $T_c$ that is explored in the isentropic case.

\begin{figure*}[t]
    \centering
    \includegraphics[width=.49\textwidth]{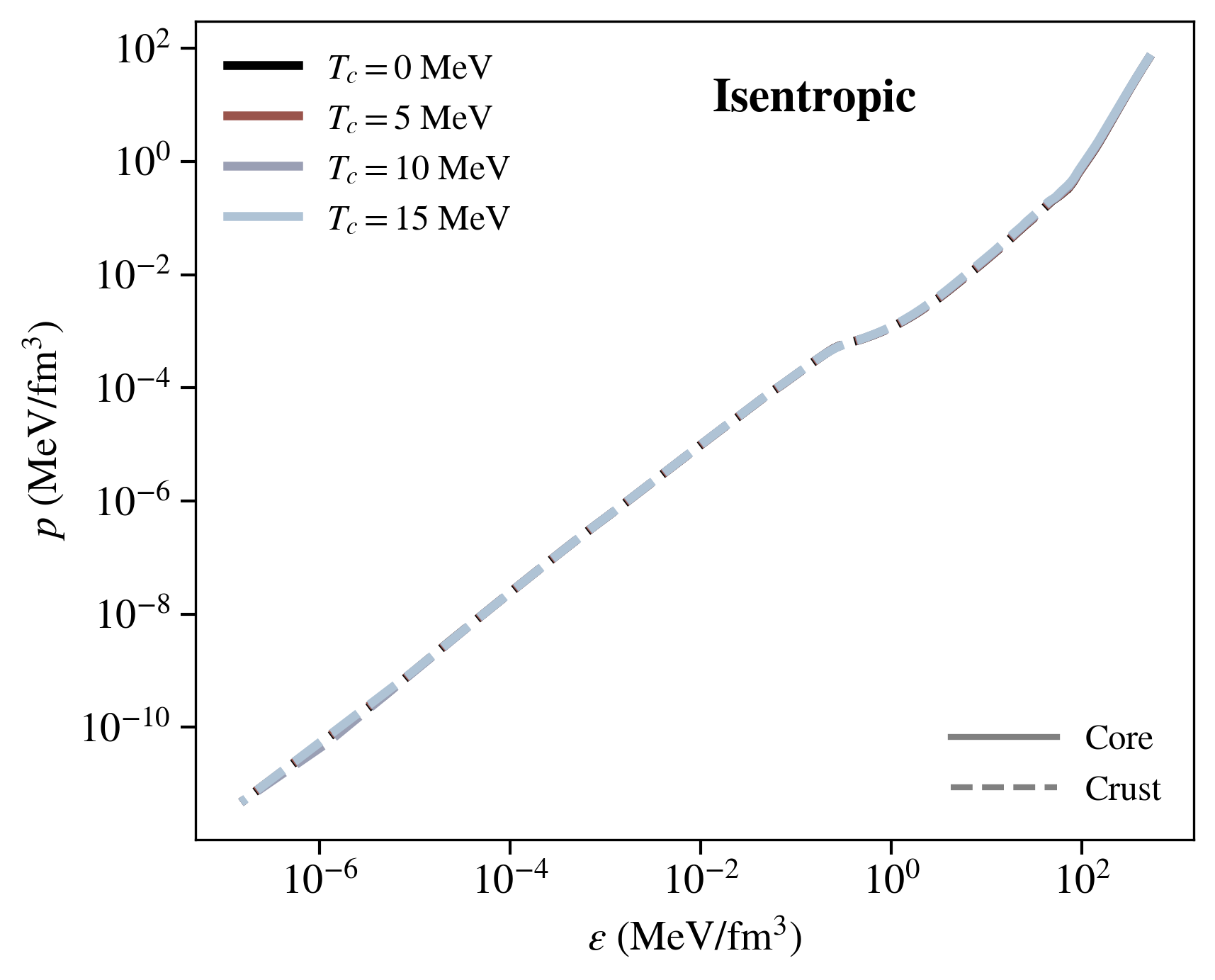}
    \includegraphics[width=.49\textwidth]{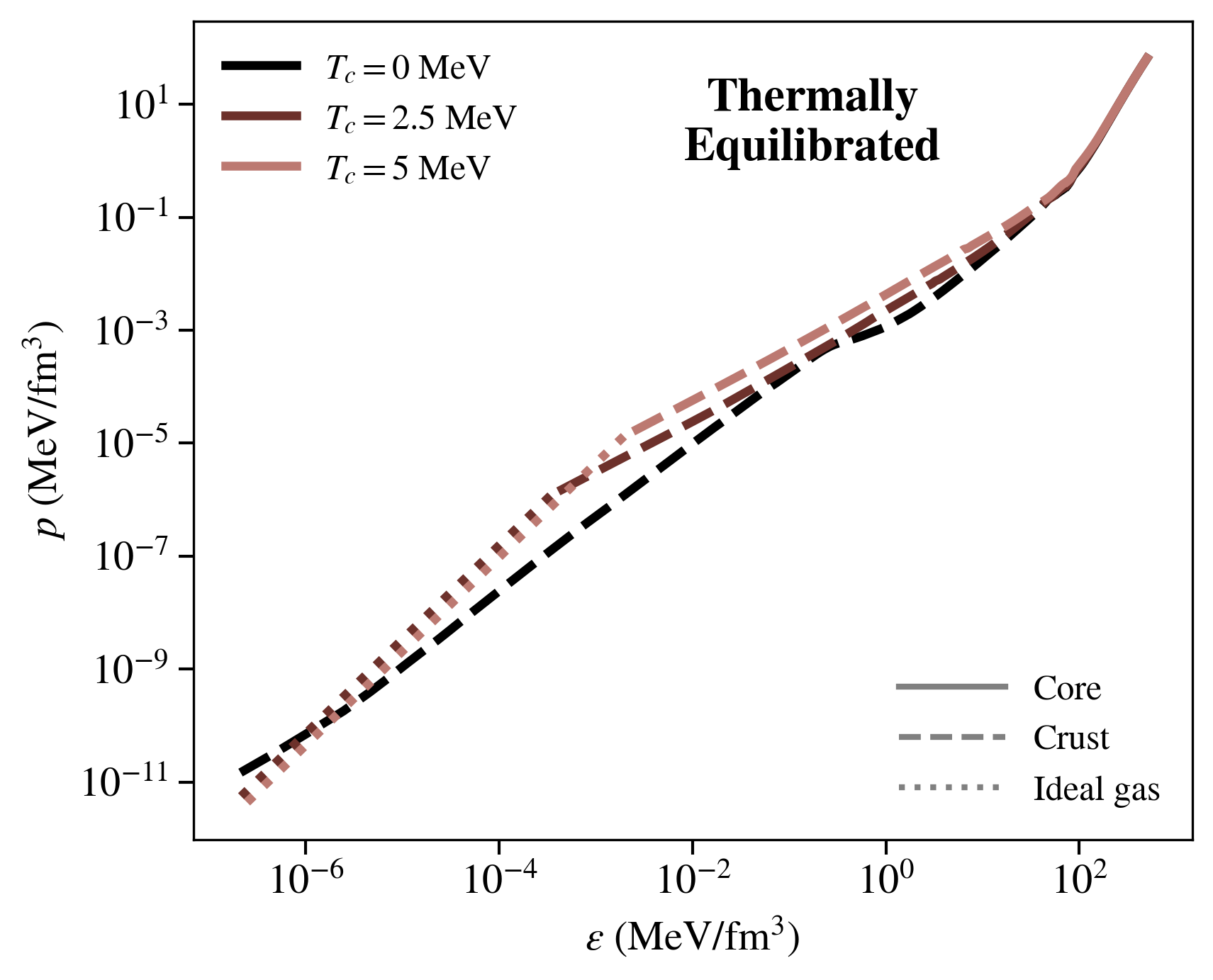}
    \caption{Pressure as a function of energy density as integrated throughout the NSs, comparing \emph{(left)} isentropic with central temperatures $T_c = 0,5,10$, and 15 MeV and \emph{(right)} global thermal equilibrium configurations with central temperatures $T_c = 0, 2.5,$ and 5 MeV. 
}
    \label{fig:PvEps_comparison}
\end{figure*}
\subsubsection{Pressure and Energy Density}
The relation between pressure and energy density provides a useful probe of how finite-$T$ effects modify the thermodynamic state throughout the NS. 
By examining the pressure--energy density trajectories sampled during the stellar integration, we can identify how the different thermal prescriptions alter the local pressure support before considering their impact on the global stellar properties.

We first consider the isentropic configuration through the left panel of Fig.~\ref{fig:PvEps_comparison}, which shows the pressure--energy density relation for central temperatures of $T_c=0, 5, 10,$ and 15 MeV.
The $p(\varepsilon)$ relations across different $T$ trajectories in the isentropic configuration, end up being nearly identical. 
This occurs because for the isentropic configuration the $T$ is hottest at the core where  $T_F$ is the highest, but then it rapidly drops as one approaches the crust (where the $T_F$ is lower).

The right panel of Fig.\ \ref{fig:PvEps_comparison} shows the corresponding $p(\varepsilon)$ relation for the globally thermally-equilibrated configuration.
In contrast to the isentropic models, the $T$-dependent deviations extend over a much broader range of energy densities.
Because elevated temperatures persist throughout much of the stellar interior, thermal pressure contributes over a substantially larger fraction of the NS, producing more significant modifications to the local thermodynamic structure than in the isentropic case.

These results demonstrate the influence of the thermal component of $p$ and how the $p(\varepsilon)$ relation depends strongly on the assumed thermal profile.
When $T(r)$ decreases rapidly, as in the isentropic configuration, the $p(\varepsilon)$ relation remains close to its cold counterpart throughout most of the star.
In contrast, global thermal equilibrium allows thermal pressure to modify the thermodynamic state over a much larger range of densities.
As will be shown in the following sections, these microscopic differences translate into markedly different changes in the macroscopic structure and observable properties of NSs.

\section{\label{sec:Properties-of-Hot-NSs}Properties of hot neutron star sequences}
Having established the thermodynamic structure of individual NSs, we now examine how the two thermal prescriptions affect stellar sequences and tidal observables.
We first study the mass--radius, $M(R)$, relation and the dependence of mass and radius on $\varepsilon_c$.
We then examine departures from the cold $\Lambda(C)$ and binary Love relations, followed by the effective binary tidal deformability as a function of chirp mass.
These comparisons allow us to determine whether thermal changes in individual stellar properties produce comparable changes in the tidal combinations relevant to GW observations.

\subsection{Mass vs. Radius}

\begin{figure*}[thbp]
    \centering
    \includegraphics[width=0.475\linewidth]{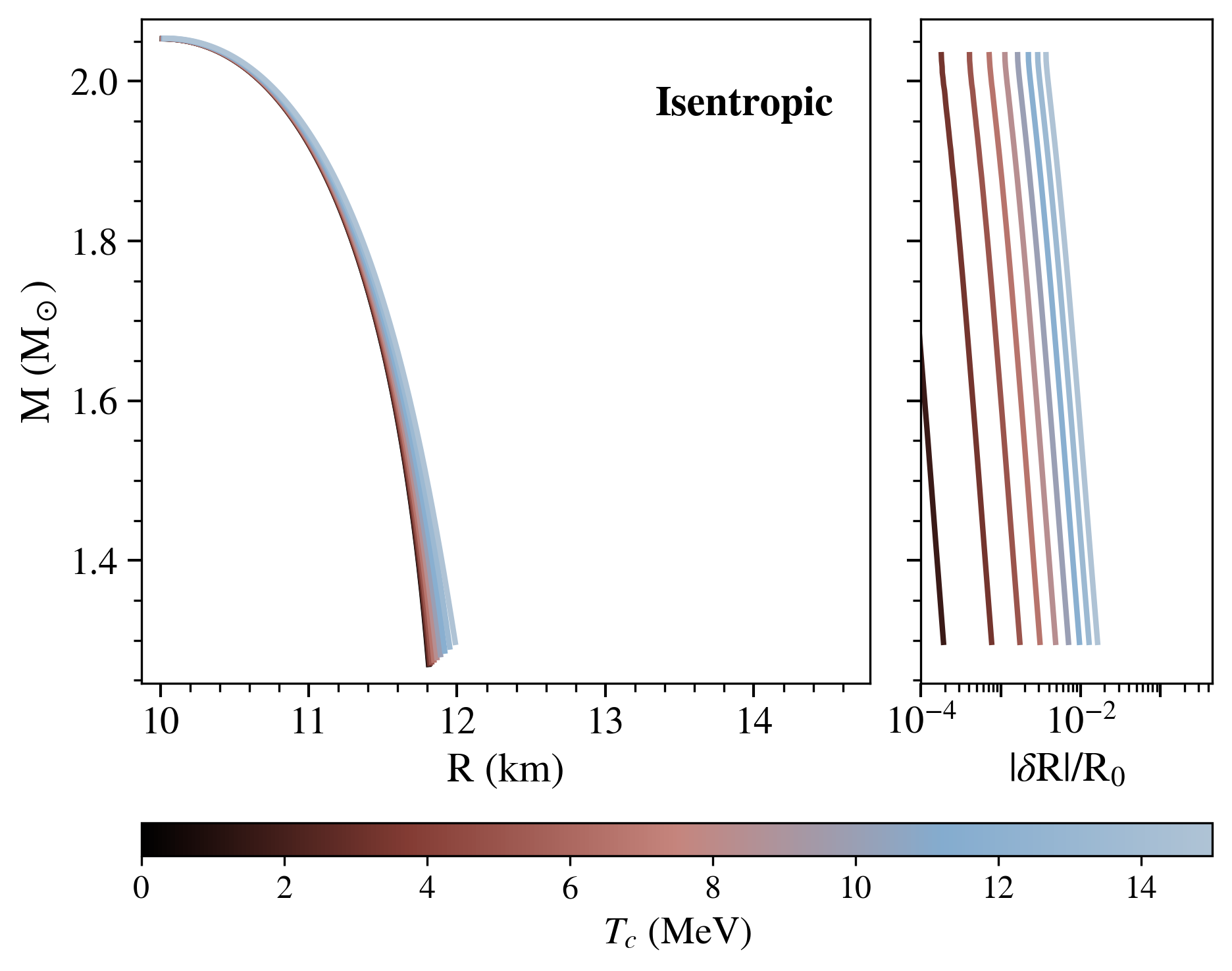}
    \includegraphics[width=0.475\linewidth]{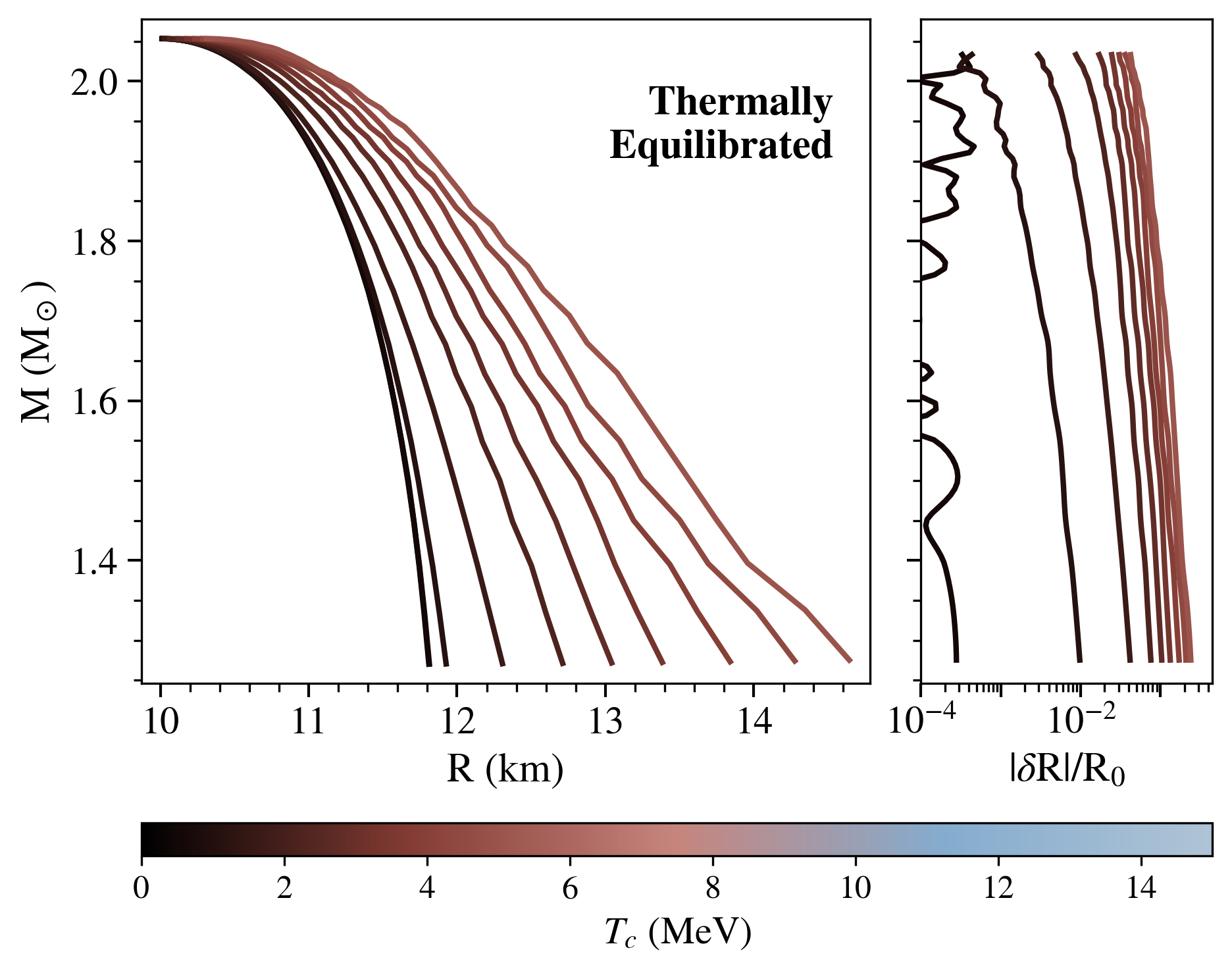}
    \caption{$M(R)$ relation for the isentropic (left) and thermally-equilibrated (right) NS configuration (top panel), with central temperature ranging from 0 to 15 MeV and 0 to 5 MeV respectively, as indicated by the color bar. The bottom panels shows the fractional mass difference relative to the $T_c=0$ MeV configuration, $\delta M$/M$_{0}$, plotted as a function of radius. 
}
    \label{fig:Isen_MvR}
\end{figure*} 

Let us begin by considering how the different thermal prescriptions modify the $M(R)$ relation before studying finite-$T$ effects on tidal observables.
Because the $M(R)$ relation provides one of the primary observational diagnostics of NSs, it offers a direct measure of the structural impact of finite-$T$ effects.

The left panel of Fig.~\ref{fig:Isen_MvR} shows the $M(R)$ relations for isentropic NS configurations with central temperatures ranging from $T_c=0-15$ MeV.
The corresponding stellar models span central $\varepsilon_c= 500-1690$ MeV/fm$^3$, with configurations beyond the maximum-mass point excluded from each sequence. 
Consequently, the upper limit of the retained sequence varies with central temperature.
The parameter range considered remains within the regime of validity of the finite-$T$ expansion and the underlying cold EoS.

As shown in the upper, left panel, the $M(R)$ curves exhibit $T$-dependent deviations from the zero-$T$ configuration. 
Although the curves nearly overlap at maximum $M$, the differences in radii become increasingly pronounced at smaller $M$.
The right sub-panel quantifies these deviations through the fractional stellar radius relative to the $T=0$ configuration, $|\delta R|/R_0$, as a function of $M$.
At the minimum $M$ considered which is shared by all thermal configurations, $M \sim 1.30 $ $M_{\odot}$, $R$ differs by approximately $1.6 \%$ between the $T_c=0$ and 15 MeV configurations.
This trend reflects the influence of the radial $T$ profile associated with the isentropic assumption, under which the temperature decreases toward the stellar surface and vanishes at the boundary, resulting in only a modest affect on $R$.

The right panel of Fig.~\ref{fig:Isen_MvR} shows the $M(R)$ relation for the  globally thermally-equilibrated configurations.
The central temperature ranges from $T_c=0-5$ MeV, and the corresponding stellar models span $\varepsilon_c=\left[500,1690\right]$ MeV/fm$^3$.
As in the isentropic case, configurations beyond the maximum-mass point are excluded from each sequence, so the upper limit of the retained sequence varies with $T_c$.

In contrast with the isentropic results, the right primary-panel of Fig. \ref{fig:Isen_MvR} reveals substantially more pronounced $T$-dependent changes in the $M(R)$ relation.
In particular, increasing $T_c$ produces a significant increase in $R$ at a fixed $M$.
The lower, right panel further illustrates the enhances sensitivity to $T$ through  $|\delta R|/R_0$.
At $M\sim 1.28$ km, the maximum $|\delta R|/R_0$ reaches approximately $24 \%$, compared with approximately $1.6\%$ in the isentropic case at a similar $M$.
Thus, despite the smaller $T_c$ range considered, the global thermal equilibrium prescription produces substantially larger deviations from the zero-$T$ $M(R)$ relation. 

This contrast in the impact of finite-$T$ effects on the $M(R)$ relation is associated with the different radial $T$ profiles of the two thermal prescriptions.
Whereas the isentropic $T$ profile decreases toward zero at the stellar surface, global thermal equilibrium allows thermal contributions to extend farther into the outer stellar layers.
The resulting changes in the thermal structure lead to a more pronounced modification of the $M(R)$ relation. These differences motivate examining how $M$ and $R$ are individually influenced with the introduction of thermal effects.

 \subsection{Mass and Radius vs. Central Energy Density}
\begin{figure*}[t]
    \centering
    \includegraphics[width=.49\textwidth]{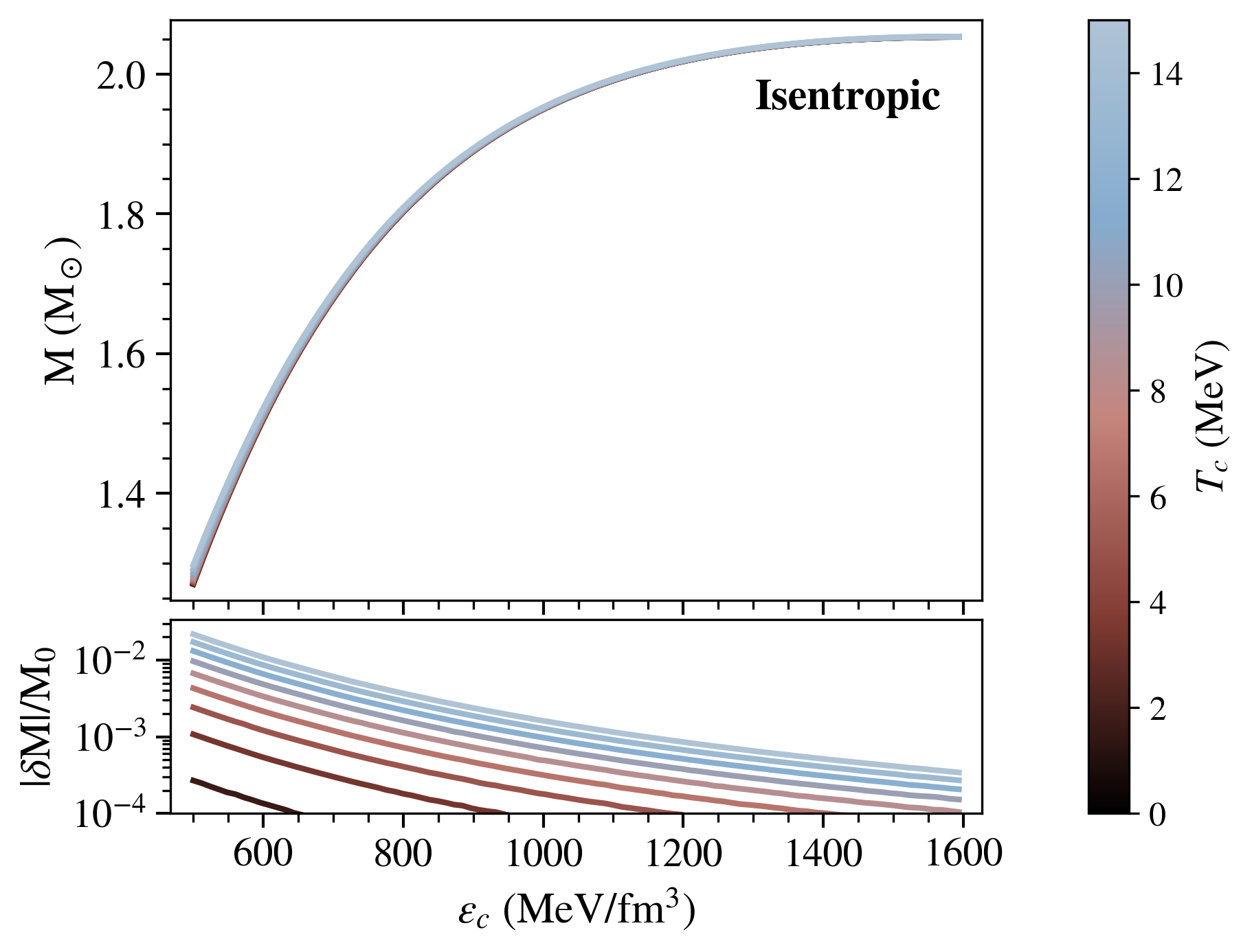}
    \includegraphics[width=.49\textwidth]{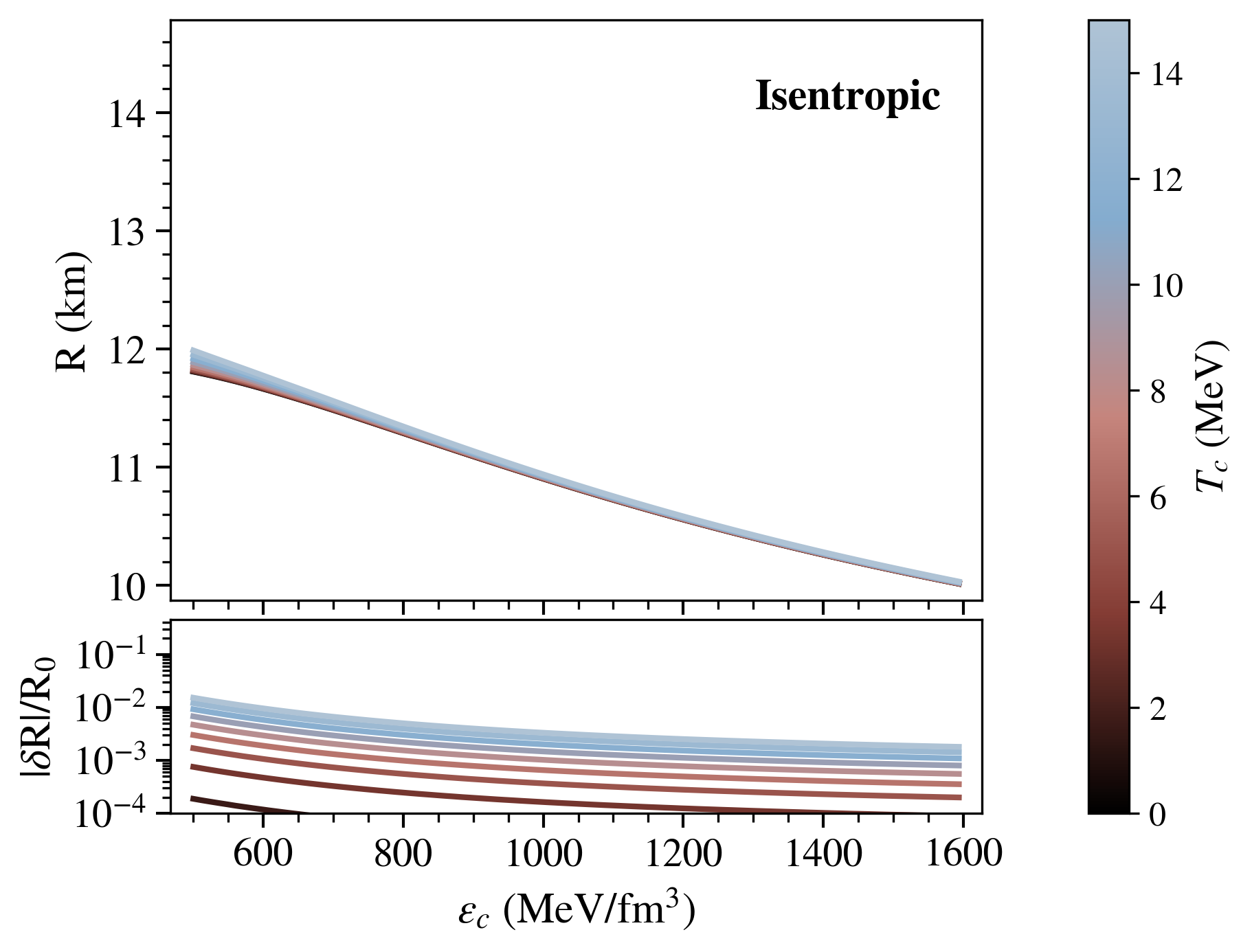} \\
    \includegraphics[width=.49\textwidth]{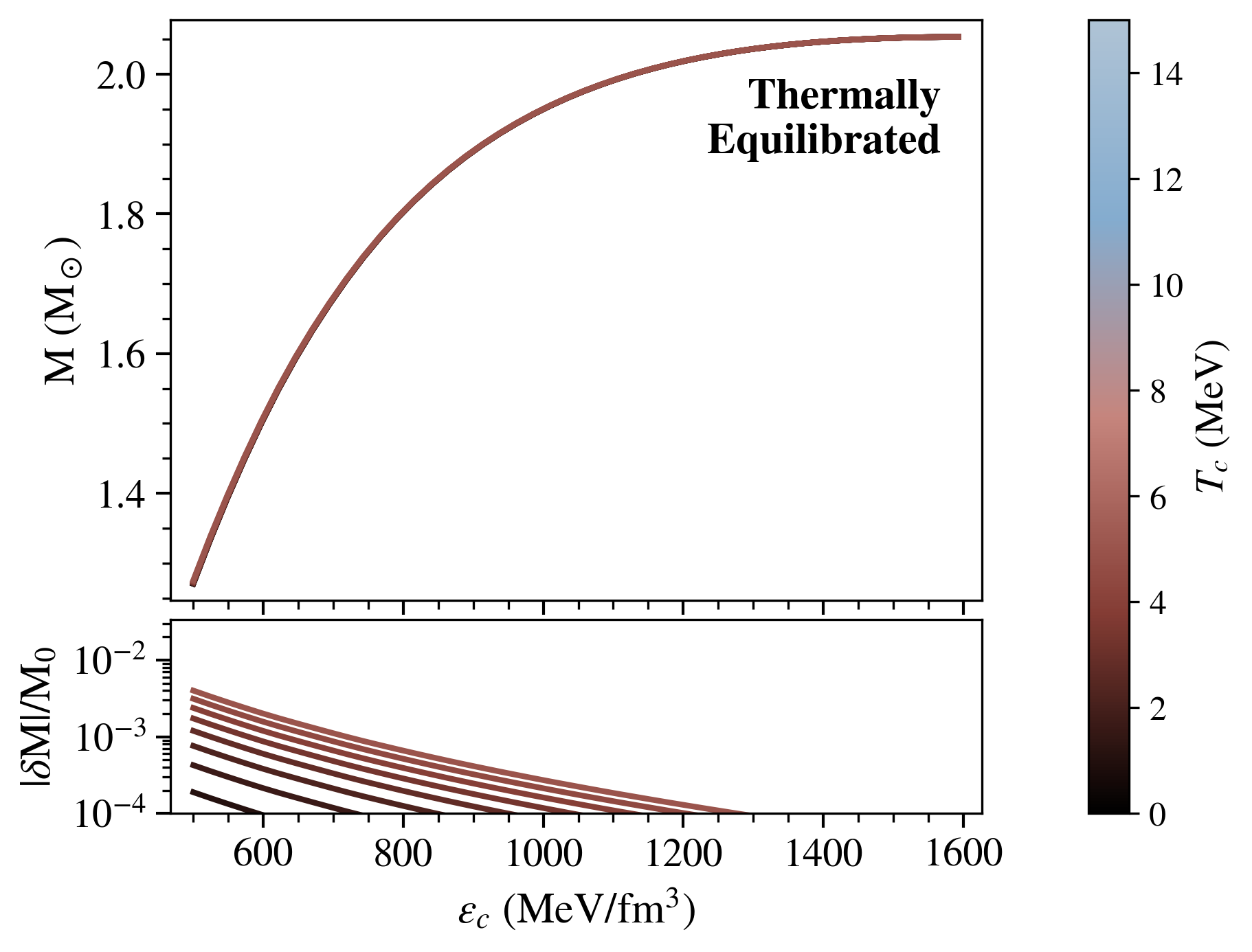}
    \includegraphics[width=.49\textwidth]{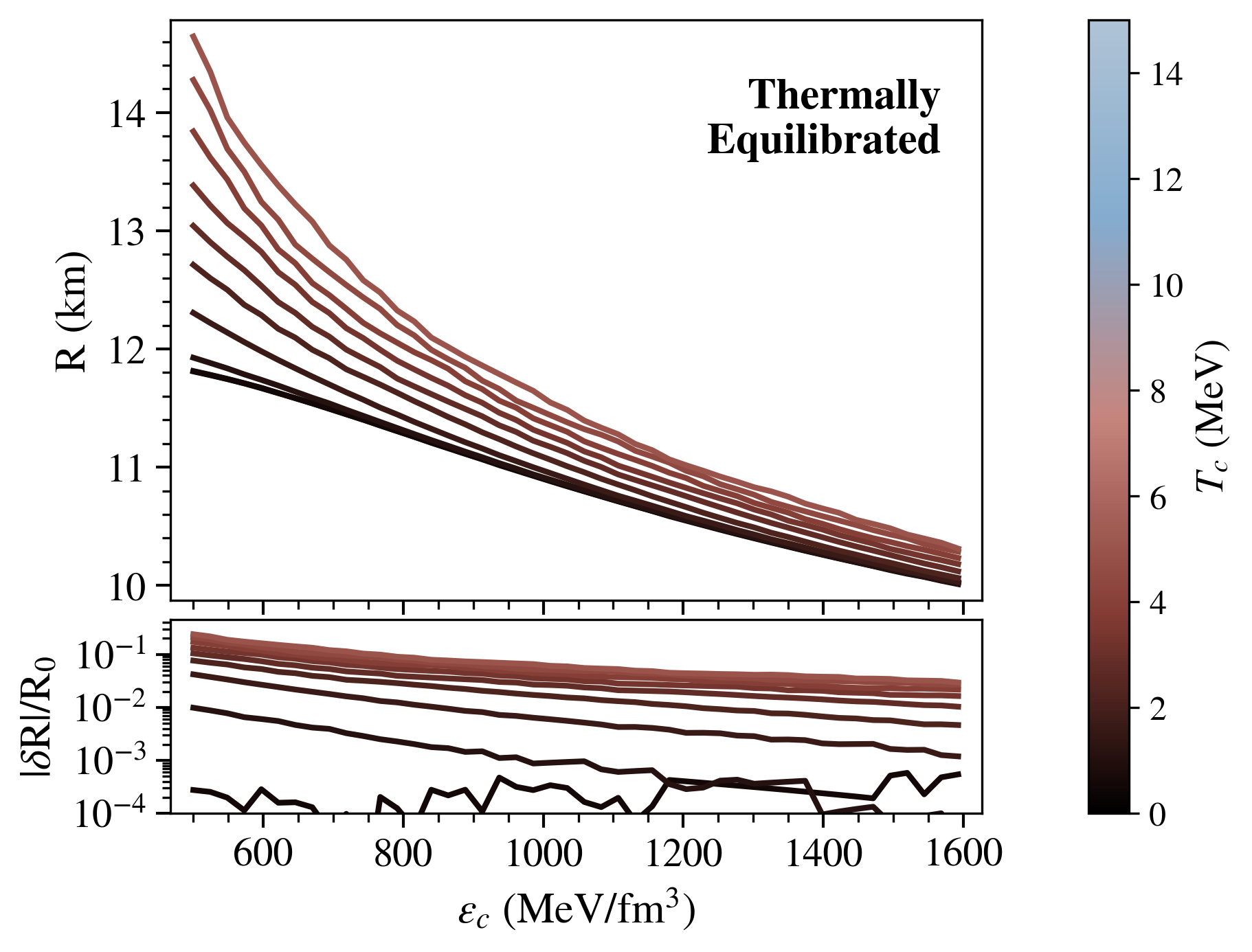}
    \caption{Gravitational mass $M$ (left) and radius $R$ (right) as functions of $\varepsilon_c$ for the isentropic (top) and the globally thermally-equilibrated configurations (bottom), with various $T_c$, as indicated by the color bar. The bottom subpanels show the corresponding differences $\delta M$/M$_{0}$ and $\delta R$/R$_{0}$, M$_{0}$ and R$_{0}$ representing the values for the low $T$ configuration, decreasing monotonically with increasing $\varepsilon_c$. 
}
    \label{fig:Isen_epsc_comparison}
\end{figure*}

To further characterize the influence of finite $T$ on NS structure, we also examine the dependence of $M$ and $R$ on $\varepsilon_c$. 
Unlike the $M(R)$ relations presented above, these comparisons isolate the response of stellar properties to the thermal prescription at fixed $\varepsilon_c$.
This provides a more direct measure of the structural effects of thermal support.

The top row of Fig.~\ref{fig:Isen_epsc_comparison} shows $M$ and $R$ as functions of $\varepsilon_c$ for the isentropic configuration, over the range $\varepsilon_c=500-1690$ MeV/fm$^3$ and $T_c$ between $T_c =0-15$ MeV.
The accompanying sub-panel displays the percentage difference in $M$ relative to the lowest $T$ model.
Observe that, at fixed $\varepsilon_c$, increasing $T_c$ produces a modest increase in the $M$ for lighter NSs.
This enhancement is largest at the lowest $\varepsilon_c$, where the thermal contribution to the pressure is proportionally the greatest, reaching up to approximately 2.2\% for  $T_c=15$ MeV. 
As $\varepsilon_c$ increases, the relative importance of thermal pressure diminishes and the mass difference decreases steadily, becoming negligible near the highest densities considered.
We can understand the nearly negligible influence of $T$ on $M$ for two reasons: 1. the mass is driven primarily from $\varepsilon(n_B)$ that is not strongly affected by $T$ (most changes go into $p(n_B)$ instead), and 2. at large $n_B$ the cold EoS dominates because the fermi $T$ is extremely large, such that  thermal corrections represent only a small perturbation.
Because of these effects, the influence of $T$ on the maximum mass is essentially negligible. 

In contrast, in the isentropic case the thermal effects on $R$ are somewhat smaller. 
However, its thermal effects have the same qualitative before as the mass in that low $\varepsilon_c$ are the most sensitive to thermal effects. We find that for our lowest considerd $\varepsilon_c$ and $T_c=15$ MeV that we get up to an  approximately 1.5\% increase in the radius due to thermal effects.
The relatively modest change in $R$ is consistent with the rapidly declining $T$ profile of the isentropic configuration, which confines thermal support primarily to the stellar interior.

The bottom row of Fig.~\ref{fig:Isen_epsc_comparison} shows the corresponding results for the globally thermally equilibrated models. 
For the $M(\varepsilon_c)$ relation, we find an even smaller influence of the temperature. However, this may be that higher $T_c$  are required to see the same influence as the isentropic case since we only consider up to $T_c=5$ MeV (and in the isentropic case we consider up to $T_c=15$ MeV) due to the challenges of handling surface effects in the thermally equilibrated case. 
The percentage differences even for our maximum $T_c=5$ MeV for the thermally equilibrated case remain below approximately 0.4\% for all $T$ considered. 

In contrast, $R$ responds much more strongly to increasing $T$ for the thermally equilibrated case.
At the lowest $\varepsilon_c$ considered, $R$ increases by approximately 24\% for our highest $T_c$ considered.
This pronounced dependence on $T_c$ reflects the $T(r)$ behavior of the thermally equilibrated model, in which  $T$ remains large throughout the stellar interior by the Tolman-Ehrenfest theorem. 
Consequently, thermal pressure contributes not just at the core, but reaches out to the outer layers of the NS than in the isentropic case. These outer layers have significancy lower $T_F$ such that they are more influenced by thermal effects and therefore expand significantly.  

Taken together, we can draw a few conclusions about thermal effects. Generally, lighter NSs or rather stars with a low $\varepsilon_c$ are significantly more affected by thermal effects. As $\varepsilon_c$ the thermal effects are smaller such that that the maximum mass appears to be a nearly universal feature, regardless of $T_c$ (at least for temperatures and npe matter, considered here). Additionally, the overall effects on $M(\varepsilon_c)$ are quite small and well below what is currently possible to be measurable from gravitational waves nor astrophysics. 
However, radial effects are more complicated such that they strongly depend on the thermal configuration and the $T_c$. Isentropic NSs have negligible thermal effects on the radius for the configurations considered here.  However, thermally equilibrated NSs are very sensitive to thermal effects in the outer layers of the NS such that because up to 2km larger for $T_c\leq 5$ MeV.

\subsection{Quasi-Universal Relations}
\subsubsection{Tidal Deformability vs. Compactness}
\begin{figure*}[t]
    \centering
    \includegraphics[width=.49\textwidth]{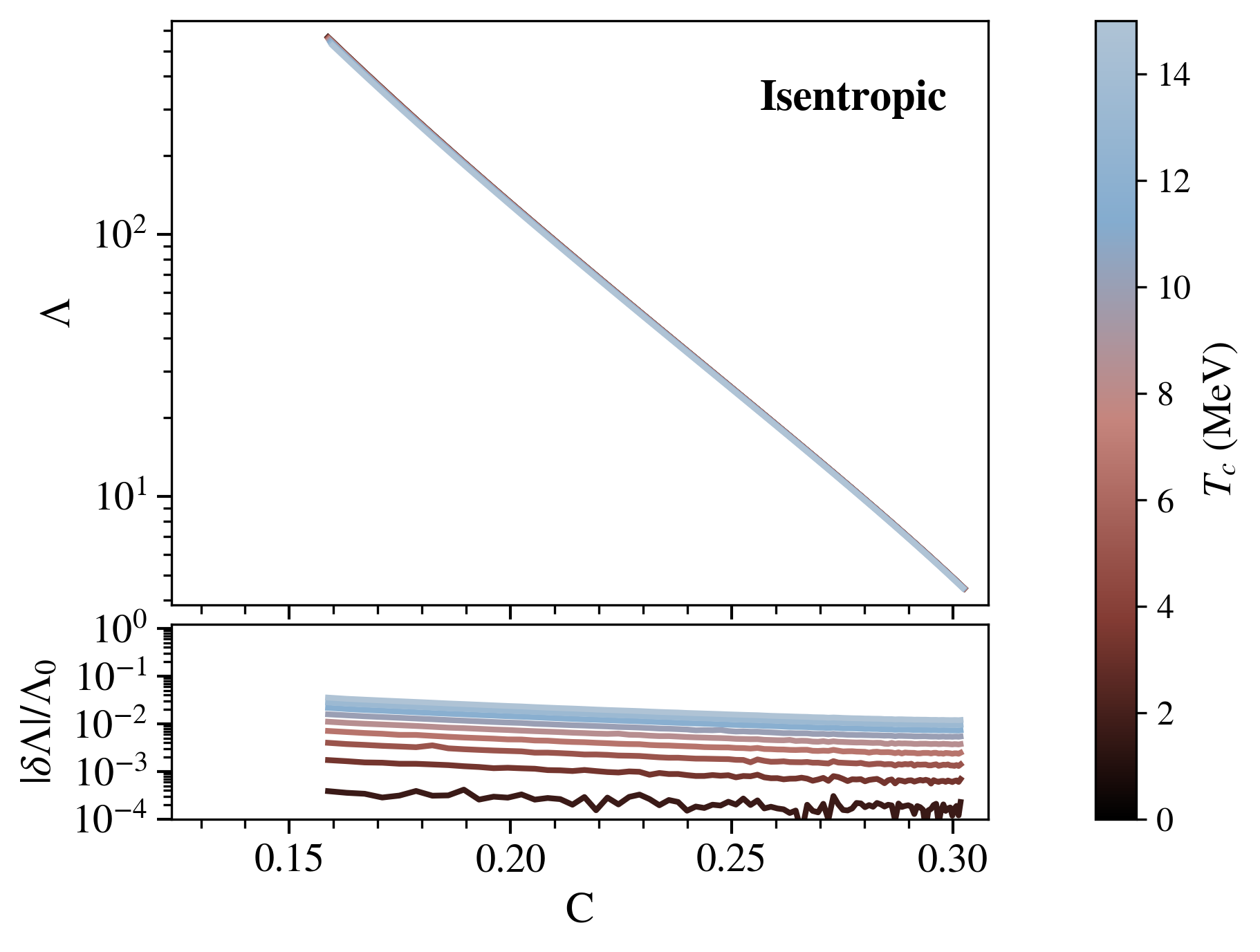}
    \includegraphics[width=.49\textwidth]{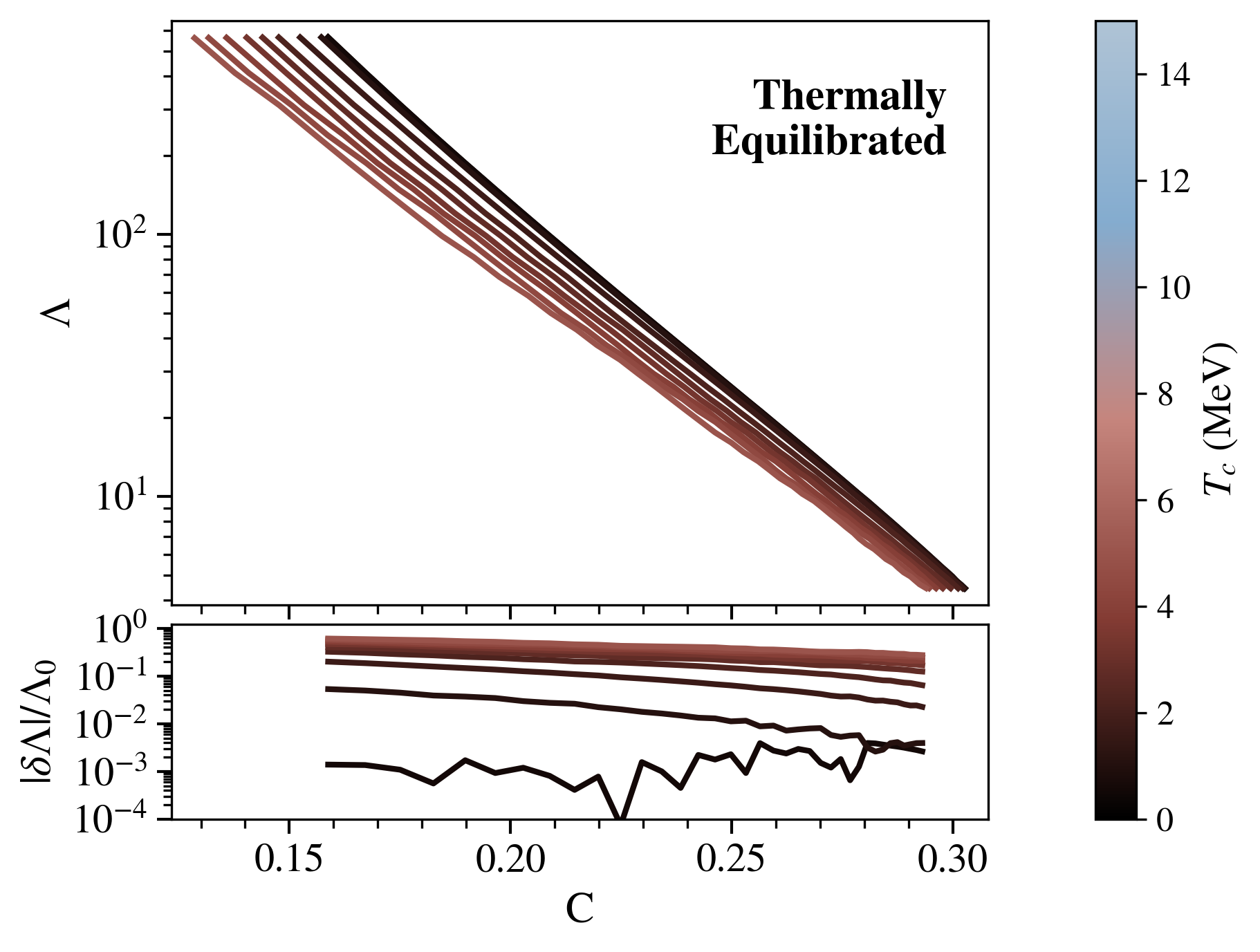}
    \caption{Dimensionless tidal deformability $\Lambda$ as a function of compactness $C$ for \emph{(left)} isentropic and \emph{(right)} global thermal equilibrium NS configurations, with central temperature $T_c$ ranging from 0 to 15 MeV (isentropic) and 0 to 5 MeV (global thermal equilibrium), as indicated by the color bars. The bottom panels show the corresponding fractional differences relative to the $T_c=0$ MeV configuration on a linear scale. 
}
    \label{fig:LambdavC}
\end{figure*}

The tidal deformability, $\Lambda$, characterizes the response of a NS to an external tidal field and plays a central role in the gravitational-wave signal from binary NS (BNS) inspirals.
Although $\Lambda$ of an isolated NS is not measured directly, it provides valuable insight into how finite-$T$ effects modify the stellar response to tidal perturbations.

Cold NSs obey a well-known quasi-universal relation,  commonly referred to as the $\Lambda$-C relation, which has been established across many different cold EoSs with an uncertainty of $\lesssim  10\%$ \cite{Maselli:2013mva}.
Here we investigate the influence of our thermal prescriptions on the $\Lambda$-C relation. 
The left panel of Fig. \ref{fig:LambdavC} presents the $\Lambda$-C relation for the isentropic models using the same $T_c$ range as before. 
We see that thermal effects for the isentropic configuration have a negligible affect on the $\Lambda$-C relation, even up to $T_c=15$ MeV with a maximum deviation of $3.5\%$ at low $C$. 
Additionally, we point out that the maximum $C$ is nearly identical across all $T_c$.

The right panel of Fig. \ref{fig:LambdavC} shows the $\Lambda$-C relation for the thermally equilibrated configuration. 
In contrast to the isentropic case, the globally thermally-equilibrated models exhibit a clear departure from the cold $\Lambda$-C curve for this EoS.
The deviations increase systematically with temperature reaching approximately 27\%-61\% between $T_c=0$ and 5 MeV configurations. 
What is particularly interesting for the $\Lambda$-C relation is the maximum $C$ also shifts with $T_c$ such that NSs with higher temperatures have a lower maximum $C$.

\subsubsection{Binary Tidal Deformability}
\begin{figure*}[t]
    \centering
    \includegraphics[width=.49\textwidth]{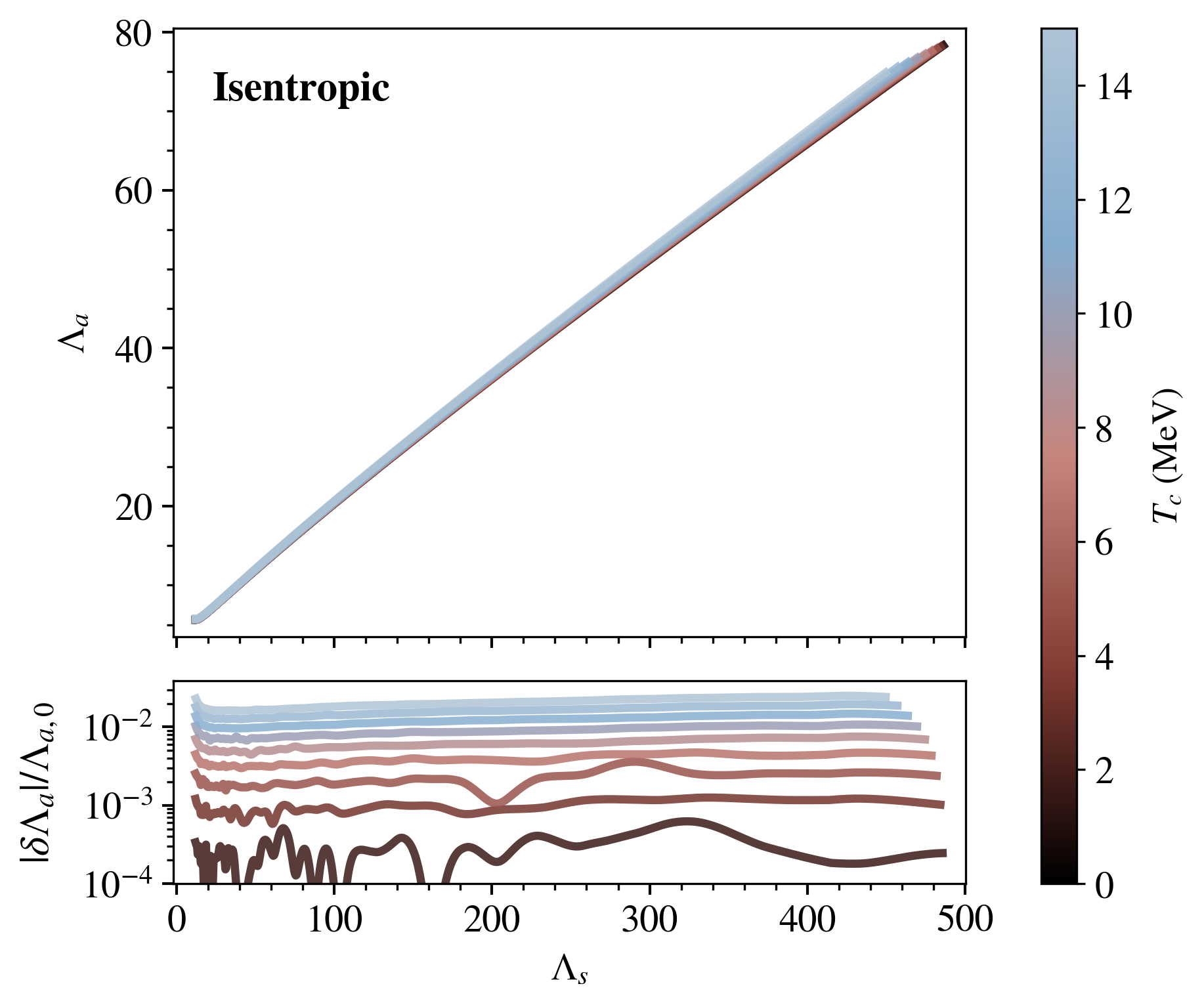}
    \includegraphics[width=.49\textwidth]{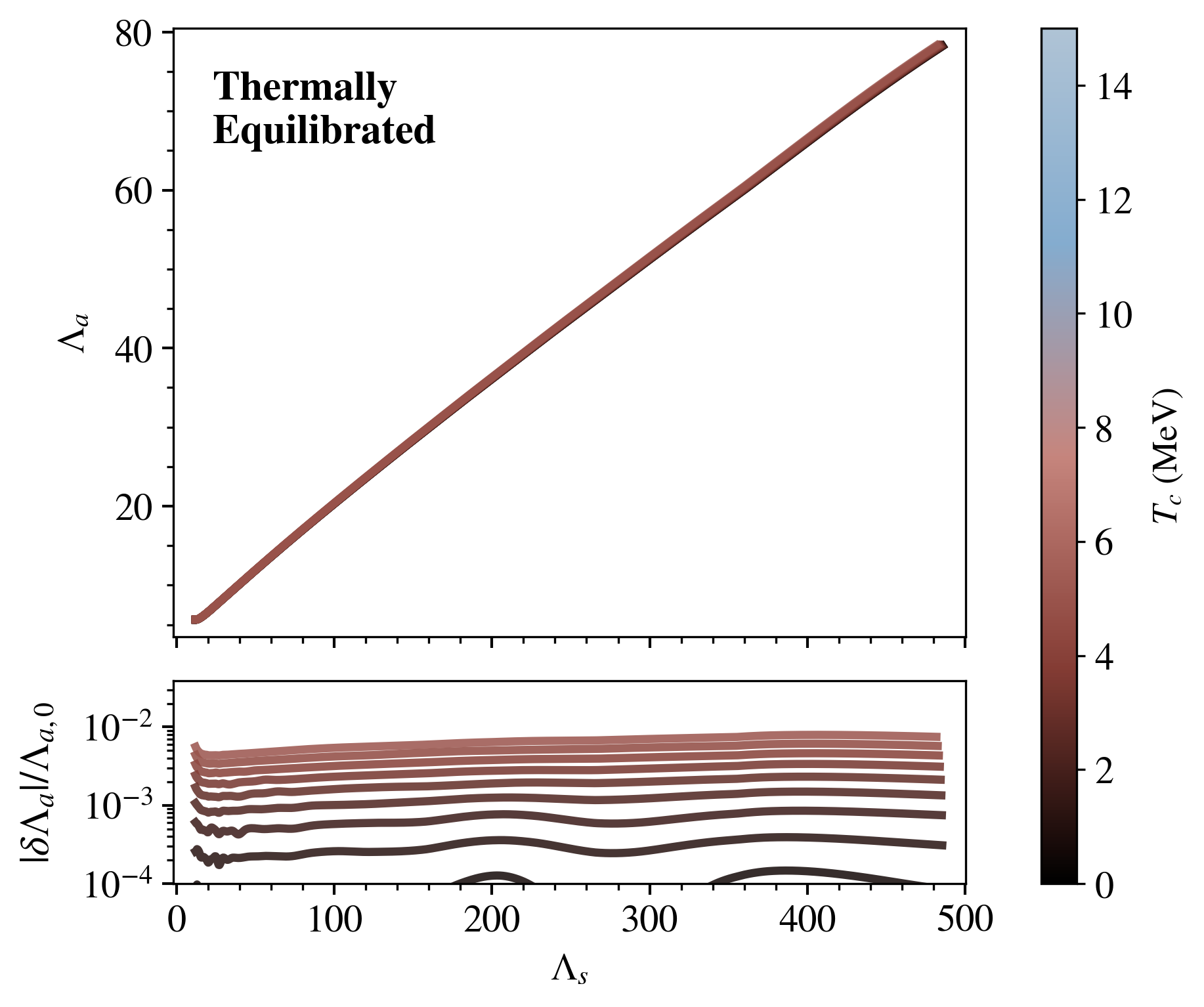}
    \caption{Antisymmetric tidal deformability $\Lambda_a$ as a function of symmetric tidal deformability $\Lambda_s$ for \emph{(left)} isentropic and \emph{(right)} global thermal equilibrium NS binaries with mass ratio. $T_c$ of the binary pair ranges from 0 to 15 MeV for the isentropic case and from 0 to 5 MeV for the thermally equilibrated case, as indicated by the respective color bars. For the isentropic case, difference in the range of $\Lambda_s$ and $\Lambda_a$ across temperatures arises from the different mass ranges available in the model outputs, which are constrained by the range of central densities considered. In contrast to the isentropic case, the thermal equilibrium range of $\Lambda_a$ and $\Lambda_s$ remains comparable across the different central-temperature configurations. This suggests that, unlike in the isentropic case, the range of $\Lambda$ accessible in thermal equilibrium is relatively insensitive to $T_c$.
    }
    \label{fig:LsvLa}
\end{figure*}

For BNS systems, additional quasi-universal relations exist between the symmetric and asymmetric combinations of the individual dimensionless tidal deformabilities $\Lambda_{1,2}$,
\begin{align}
    \Lambda_{s,a} = \frac{\Lambda_1 \pm \Lambda_2}{2}.
\end{align}
Previous studies have shown that the relation between $\Lambda_s$ and $\Lambda_a$ depend weakly on the underlying EoS for fixed binary mass ratio $q = m_1/m_2$ with $m_1 > m_2$ \cite{Yagi:2015pkc, Yagi:2016qmr}. However, exotic features in the EoS can break this relation \cite{Tan:2021nat} and lead to very different features (especially for phase transitions).
Because we have selected $m_1$ to be the heavier star, it is therefore expected that $\Lambda_1 < \Lambda_2$, and hence $\Lambda_a < 0$ (as long as there are no first-order phase transitions).
Since we only are considering npe matter we would, in principle, expect this relation to hold, but thermal effects may break it as well, which we test here. 

When considering BNSs, we need to choose the $T_c$ of each star in the binary. 
Here, we investigate the tidal deformability relations of BNS systems under two thermal configurations. In the first case, both NSs are described by the same underlying two-dimensional EoS in $(T,\mu_B)$ and share the same thermal configuration. 
We further assume that $T_c$ is the same for both stars, but there is no reason \textit{a priori} that this must be true. The individual thermal properties of each star may depend on their respective formation and evolution histories.
Therefore, in the second case, one star is described by a finite-$T$ EoS, while the companion is assumed to be at zero-$T$.

For the first scenario, we choose the same $T_c$ for each star, $T_{c,1}=T_{c,2}$.  However, we have two initial conditions at the core, $T_c$ and $\mu_{B,c}$. Thus,  choosing the same $T_c$ implies that  $\left(s/n_B\right)_1\neq \left(s/n_B\right)_2$ in the isentropic case, while $\left(\mu_B/T\right)_1\neq \left(\mu_B/T\right)_2$ in the thermally-equilibrated case. The only case where these quantities are equal to each other is for stars with equal masses (i.e.~$q=1$), assuming $T_{c,1}=T_{c,2}$. 

Let us first consider binaries in which both NSs have the same $T_c$. Figure \ref{fig:LsvLa} (left) presents the $\Lambda_s$--$\Lambda_a$ relation for the isentropic models with mass ratios $q=0.95$.
As in the single-star $\Lambda$--$C$ relation, the finite-$T$ sequences remain close to the cold relation for all mass ratios considered. 
When fixing $\Lambda_s$ for the two thermal NSs and comparing to the cold EoS, the $\Lambda_a$ has a maximum change up to approximately $1.6$--$4.4\%$ at $q=0.95$ (smaller $q$ ratios see less of an effect). Interestingly, there is a small spike in the fractional difference as $\Lambda_s\rightarrow 0$, which implies that very heavy NSs (that would lead to small $\Lambda$'s) may be more sensitive to $T_c$. 

Figure \ref{fig:LsvLa} (right) shows the corresponding results for the two NSs with finite-$T$ and globally thermally-equilibrated models.
In this case, the finite-$T$ sequences remain even closer to the cold binary-Love relation. 
For $q=0.95$, the difference between the $T_c=0$ and 5 MeV models ranges from approximately 0.4\% to 0.8 \% and all other $q$ see even less of an effect.
Thus, despite the substantially larger thermal effects on the relationship between individual $\Lambda(C)$ in the globally thermally-equilibrated models, the resulting displacement of the $\Lambda_s$--$\Lambda_a$ relation is smaller than in the isentropic case.

\begin{figure*}[t]
    \centering
    \includegraphics[width=.49\textwidth]{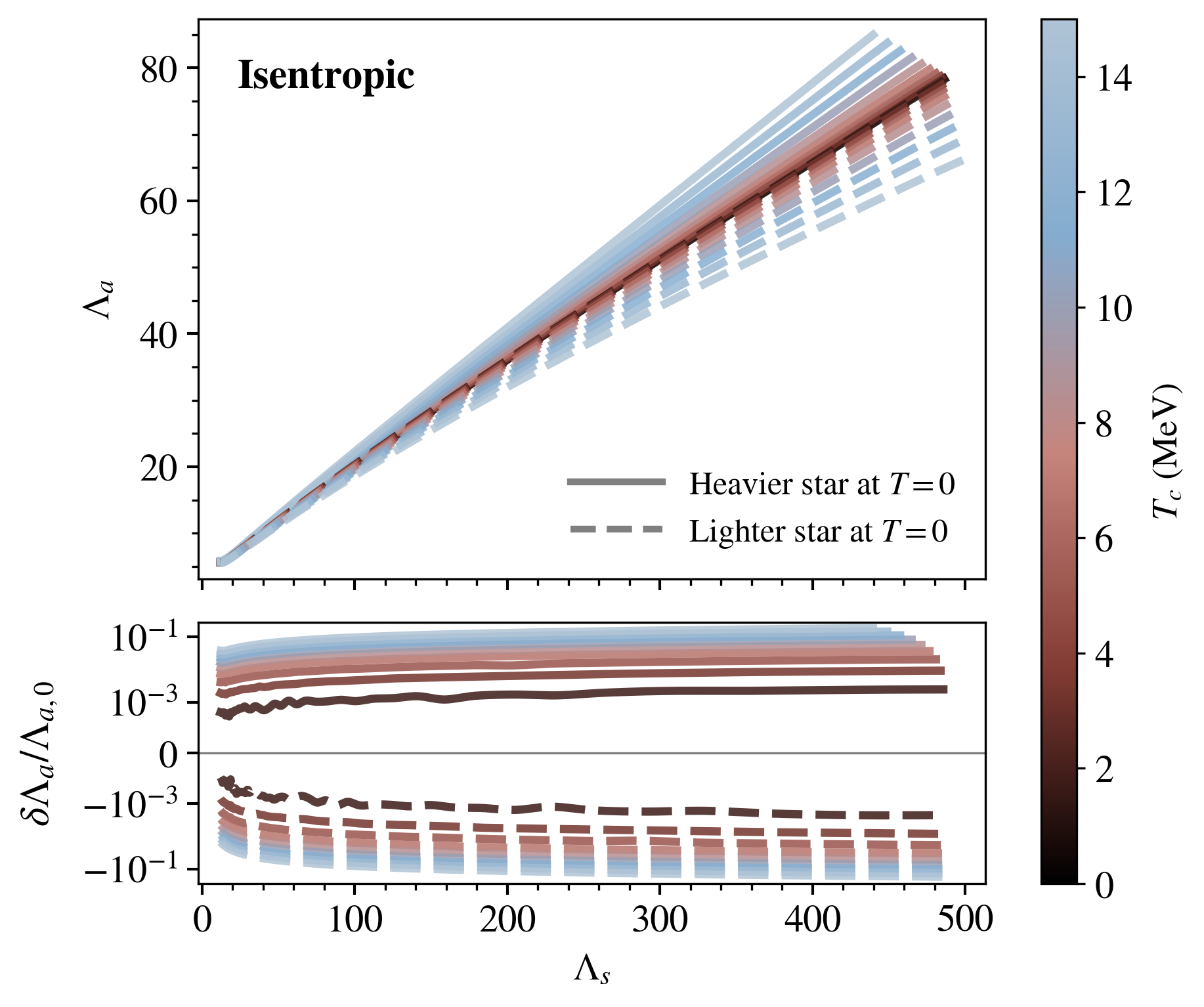}
    \includegraphics[width=.49\textwidth]{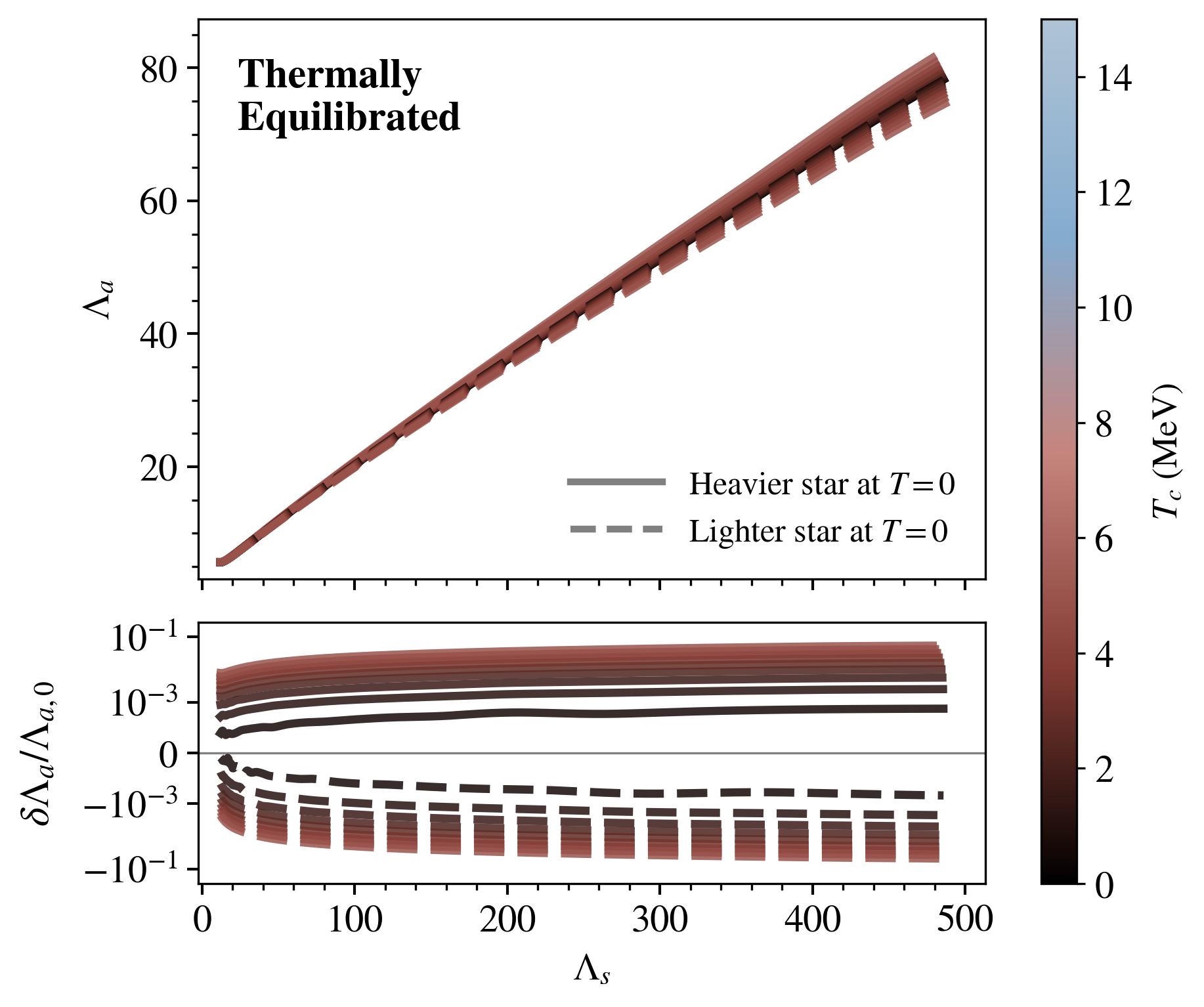}
    \caption{
    $\Lambda_a$ as a function of $\Lambda_s$ for BNS systems with $q=0.95$, both for binaries with a cold lighter NS (dashed) and cold heavier NS (solid). The left and right panels show the results for isentropic and globally thermally equilibrated configurations, respectively, with the central temperature $T_c$ of the finite-$T$ star indicated by the respective color bars.
    }
    \label{fig:LsvLa_T0both}
\end{figure*}

We next consider binaries in which only one of the two NSs is at finite-$T$, while the companion remains cold.
In practice, we set $T_{c,1}=0$, so that the higher-mass star is cold and the lower-mass star is at finite $T$.
Figure \ref{fig:LsvLa_T0both} (solid lines) shows the resulting $\Lambda_s$--$\Lambda_a$ relations for the isentropic and globally-thermally equilibrated configurations at $q=0.95$.
For the isentropic case, the fractional differences relative to the cold configuration range from approximately $0.2$--$19\%$, increasing with $T_c$.
For the thermally-equilibrated case, the corresponding differences are smaller, ranging from $0.06$--$5.4\%$.

We next consider the opposite case, in which $T_{c,2}=0$, such that the higher-mass star is now finite-$T$, while the lower-mass star is cold. 
The corresponding $\Lambda_s$--$\Lambda_a$ relations are shown in Fig. \ref{fig:LsvLa_T0both} (dashed lines).
For the isentropic case, the fractional differences relative to the cold case range from approximately $2.3$--$17 \%$, again increasing with $T_c$. 
For the thermally equilibrated model, the fractional differences range from approximately $0.05$--$4.8\%$.
Interestingly, for both configurations, the direction of the deviation also changes; when the lower mass star is hot, $\Lambda_a$ increases relative to the cold configuration at fixed $\Lambda_s$, whereas it decreases when the higher-mass star is hot.  

Overall, the $\Lambda_s$--$\Lambda_a$ relation depends not only on the thermal prescription but also on which component of the binary is at finite temperature.  We find the largest deviations when only a single neutron star has finite $T$ effects and its companion is at $T=0$. These deviations could scale up or down the binary love relation either $\pm 5\%$ in the thermal equilibrium case or $\pm 20\%$ in the isentropic case for $q=0.95$. 
Results for lower mass ratios (i.e. $q=0.75$ and $0.85$), which produce less significant deviations from the cold case, are presented in App. \ref{sec:extra-data}. 

\subsection{Effective Binary Tidal Deformability}

\begin{figure*}[t]
    \centering
    \includegraphics[width=.49\textwidth]{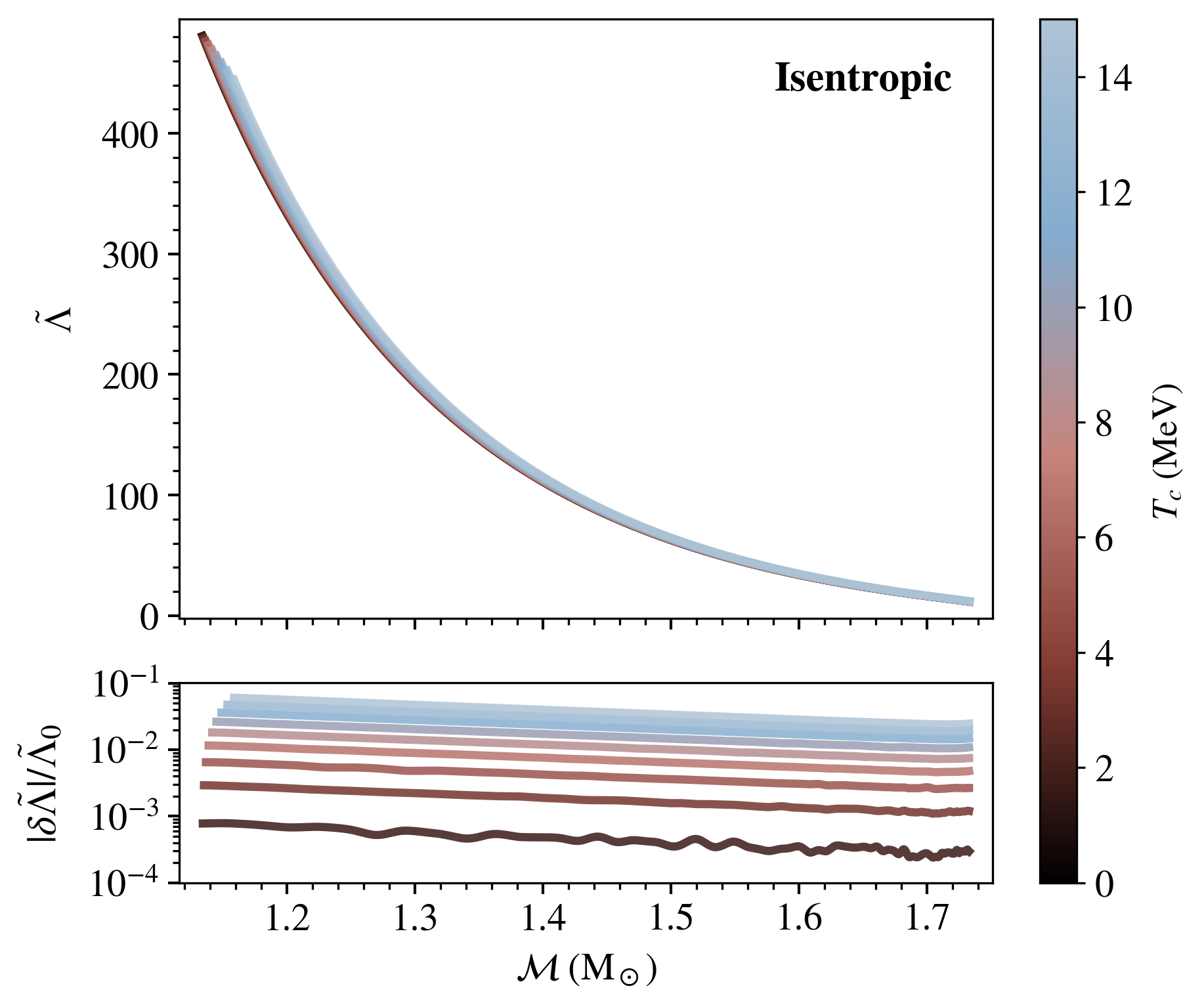}
    \includegraphics[width=.49\textwidth]{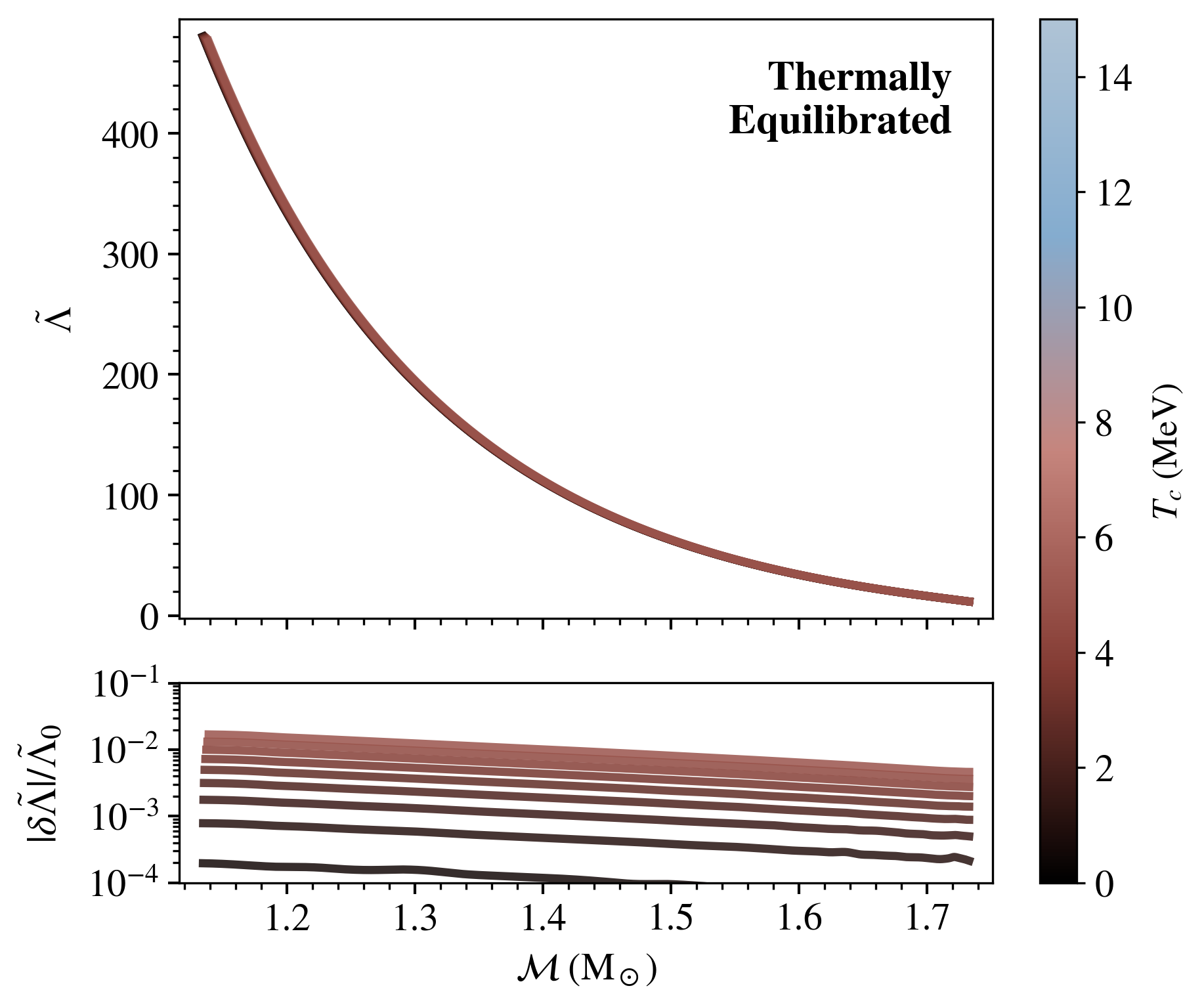}
    \caption{Effective tidal deformability $\tilde{\Lambda}$ as a function of chirp mass $\mathcal{M}$ for NS binaries with $q=0.95$, considering isentropic configurations (left) and globally thermally equilibrated configurations (right). $T_c$ of the binary pair ranges from 0 to 15 MeV for the isentropic case and from 0 to 5 MeV for the thermally equilibrated case, as indicated by the respective color bars. For the isentropic configurations, $\tilde{\Lambda}$ decreases monotonically with increasing $\mathcal{M}$, with little sensitivity to $T$. In contrast, the globally thermally equilibrated configurations exhibit a noticeable increase in $\tilde{\Lambda}$ with increasing $T_c$ at fixed $\mathcal{M}$, with the $T$ dependence being most pronounced at low chirp masses. The differences in the ranges of $\tilde{\Lambda}$ and $\mathcal{M}$ across $T$ in the isentropic case arise from the different mass ranges available in the model outputs, which are constrained by the range of $\varepsilon_c$ considered. In the thermally equilibrated case, the ranges of $\tilde{\Lambda}$ and $\mathcal{M}$ remain comparable across the different $T_c$ configurations.
    }
    \label{fig:EffLvChirpM}
\end{figure*}

While the previous sections examined quantities associated with individual NSs and binary tidal combinations, GW observations constrain a different combination of the component tidal deformabilities.
During the inspiral phase, the leading-order tidal contribution to the waveform is determined primarily by the effective tidal deformability, $\tilde{\Lambda}$, 
\begin{align}
\tilde{\Lambda} =
\frac{16}{13}
\frac{(m_1 + 12 m_2)m_1^4 \Lambda_1 +
      (m_2 + 12 m_1)m_2^4 \Lambda_2}
     {(m_1 + m_2)^5},
\end{align}
where $\Lambda_{1,2}$ are the dimensionless tidal deformabilities of the NSs of mass $m_{1,2}$ \cite{Flanagan:2007ix, Favata:2013rwa}. 
Additional, one can extract the binary chirp mass $\mathcal{M}$, 
\begin{align}
\mathcal{M} =
\left(
\frac{m_1^3 m_2^3}{m_1 + m_2}
\right)^{1/5}.
\end{align}
The $\tilde{\Lambda}$--$\mathcal{M}$ relation provides the most direct connection between the finite-$T$ effects and observable gravitational-wave signatures.
Similar to our analysis of the $\Lambda_a$--$\Lambda_s$, we examine BNS systems where both stars have finite $T$, and where one of stars is cold while the other has $T$

Figure \ref{fig:EffLvChirpM} presents the $\tilde{\Lambda}$--$\mathcal{M}$ relation for the isentropic configurations and the thermally equilibrated configurations.
Consistent with the previous binary love relation result, the finite-$T$ sequences remain close to the cold relation for all $q$ considered for both configurations.
For nearly equal mass binaries ($q=0.95$), the maximum deviation between $T_c=0$ and 15 MeV for the isentropic configuration ranges from approximately 2.4\% to 6.0\% whereas the thermally equilibrated configuration that goes up to $T_c=5$ MeV ranges from 0.5--$1.8\%$.
These modest differences indicate that finite-$T$ effects confined to the stellar core are unlikely to produce an observable signature in $\tilde{\Lambda}$ measured from gravitational-wave inspirals.

\begin{figure*}[t]
    \centering
    \includegraphics[width=.49\textwidth]{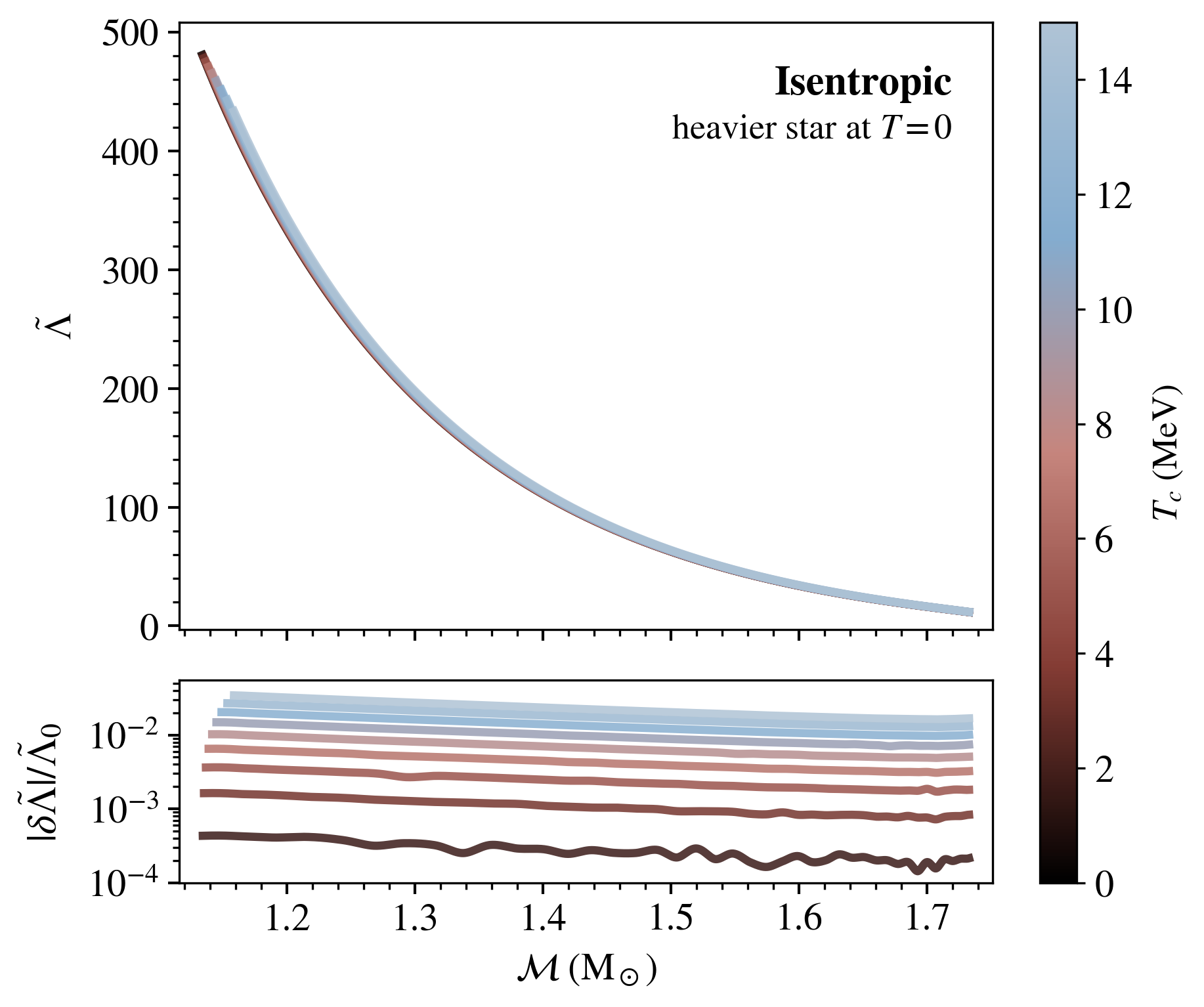}
    \includegraphics[width=.49\textwidth]{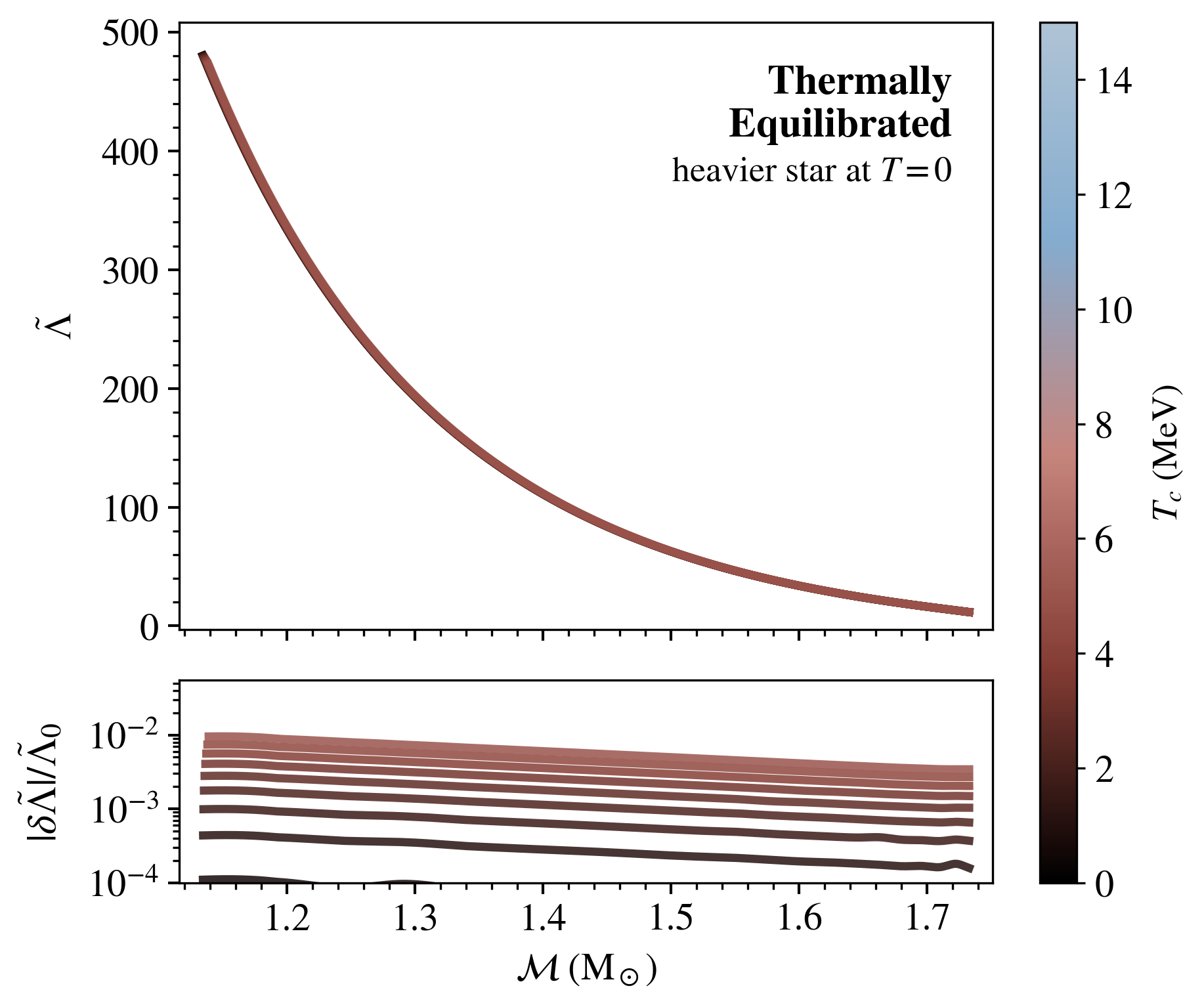}
    \caption{
    $\tilde{\Lambda}$ as a function of $\mathcal{M}$ for BNS systems with $q=0.95$, in which the more massive NS is at zero $T$ while the less massive companion is at finite $T$. The left and right panels show the results for isentropic and globally thermally equilibrated configurations, respectively, with the central temperature $T_c$ of the finite-$T$ star indicated by the respective color bars.
    }
    \label{fig:EffLvChirpM_T0hi}
\end{figure*}

\begin{figure*}[t]
    \centering
    \includegraphics[width=.49\textwidth]{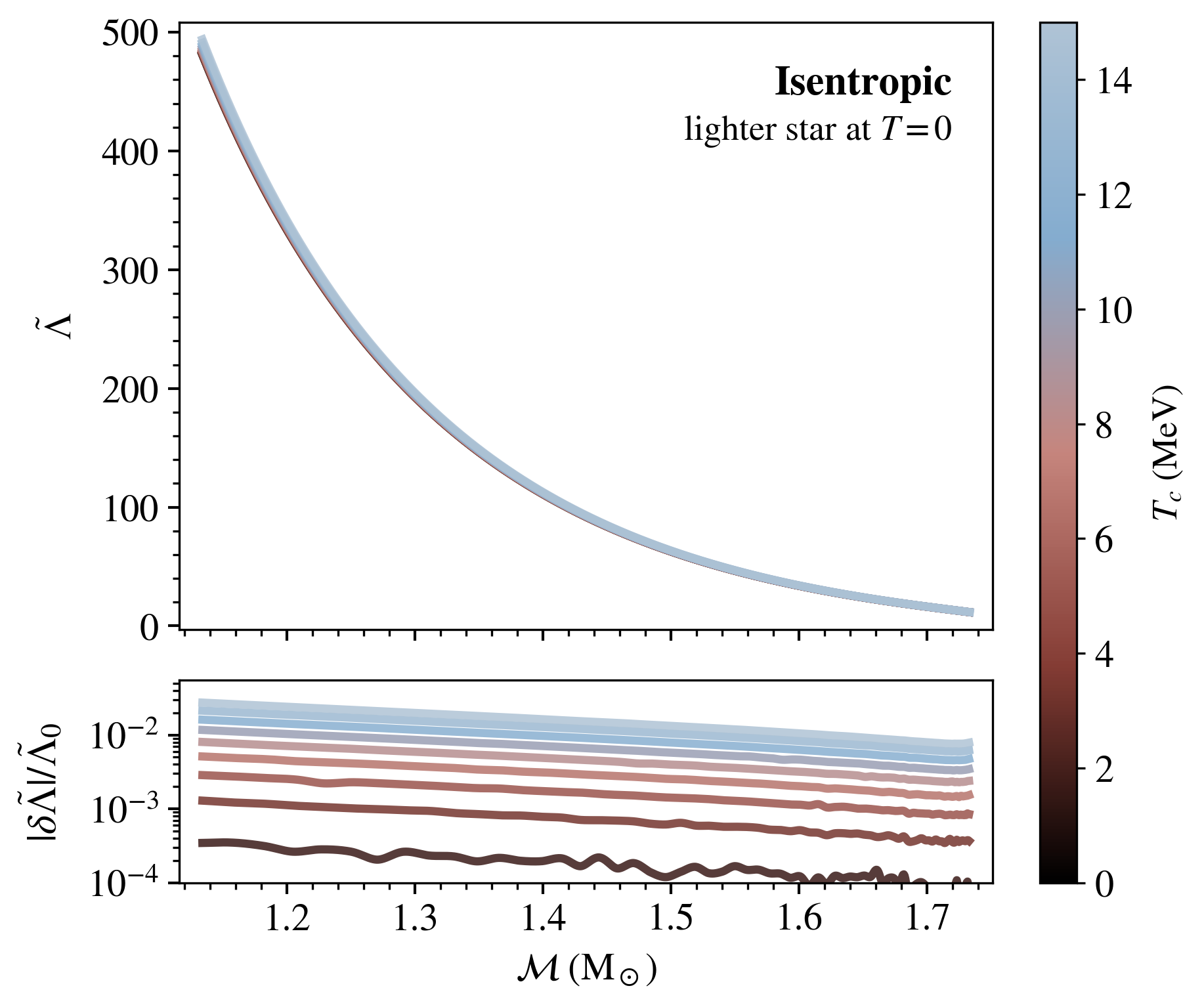}
    \includegraphics[width=.49\textwidth]{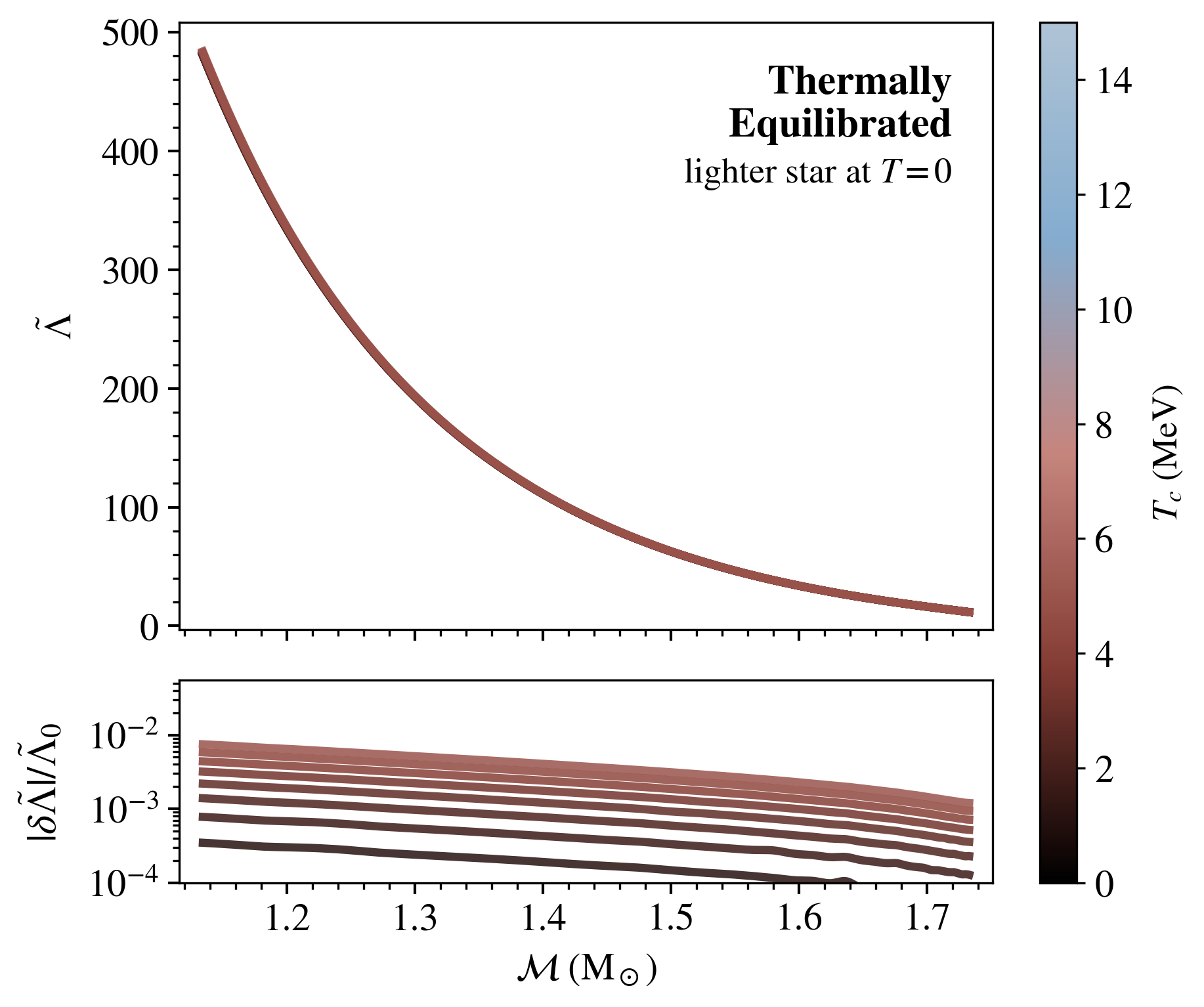}
    \caption{
    $\tilde{\Lambda}$ as a function of $\mathcal{M}$ for BNS systems with $q=0.95$, in which the less massive NS is at zero $T$ while the more massive companion is at finite $T$. The left and right panels show the results for isentropic and globally thermally equilibrated configurations, respectively, with the central temperature $T_c$ of the finite-$T$ star indicated by the respective color bars.
    }
    \label{fig:EffLvChirpM_T0lo}
\end{figure*}

We again consider binaries in which only one of the two NSs is at finite $T$, while its companion remains cold. 
First, we set $T_{c,1}=0$, such that the higher-mass star is cold, while the lower-mass star is at finite $T$.
Figure \ref{fig:EffLvChirpM_T0hi} shows the resulting $\tilde{\Lambda}$--$\mathcal{M}$ relations for the isentropic and globally thermally equilibrated configurations at $q=0.95$.
For the isentropic case, the fractional differences relative to the cold configuration is approximately $0.04$--$3.4\%$, increasing with increasing $T_c$.
For the thermally-equilibrated case, the corresponding differences are smaller, approximately $0.01$--$.97\%$.
We then consider the opposite configuration, in which $T_{c,2}=0$, so that the higher-mass star is at finite $T$, while the lower-mass star remains cold. 
The corresponding $\tilde{\Lambda}$--$\mathcal{M}$ relations are shown in Fig. \ref{fig:EffLvChirpM_T0lo}.
For the thermally-equilibrated model, the fractional differences is approximately $0.02$--$0.75$\%.
These results indicate that the effect of finite $T$ on $\tilde{\Lambda}$ remains relatively small for the configurations considered, regardless of whether one or both of the NSs is hot. 
Results for lower mass ratios (i.e. $q=0.75$ and 0.85), which produce less significant deviations from the cold case, are presented in App. \ref{sec:extra-data}.

\section{\label{sec:Discussion} Conclusions and Outlook}
\clearpage

This work presented an exploratory investigation into the impact of finite-$T$ effects on NS structure through solutions of the TOV and tidal deformability equations. 
For this first study we just consider a npe EoS at $\beta$-equilibrium that smoothly merges a crust EoS with the finite $T$ expansion at the core of the NS. 
We considered two prescriptions: an isentropic configuration and a globally thermally-equilibrated configuration, which do not represent a complete descriptions of realistic thermal NSs, but rather probe the extreme limits of possible behavior. 
Although the same EoS was used throughout this work, the choice in thermal configuration played a strong role in the  stellar properties due to their distinct radial temperature distributions. 
The isentropic configuration led to NS with hotter cores but the $T$ rapidly drops off with $r$, whereas thermally equilibrated NS have a nearly flat $T(r)$ behavior. 

Generally, we found that the isentropic case demonstrated significantly less sensitivity to finite-$T$ effects because the $T$ decreases rapidly toward the surface of the star. In contrast, the thermally equilibrated case retained a large $T$ even as the outer layers of the NS are reached such that thermally equilibrated stars at finite $T$ became quite a bit ``puffier'' i.e. the radii of lighter stars can grow a couple of km, depending on $T_c$. However, in all cases the maximum mass remains nearly identical, although the maximum compactness does slightly decrease with increasing $T_c$ for thermally equilibrated configurations. Even with some changes appearing in the $M(R)$ and $\Lambda-C$ curves (especially for thermally equilibrated NS), we found almost no difference in the observables possible to measure from gravitational waves i.e.  $\tilde{\Lambda}$--${\mathcal{M}}$ relations.

These results also have important implications for the inference of NS thermal properties and the EoS from GW observations. 
Without independent constraints on the underlying hadronic EoS, it is unlikely that the temperatures of the individual NSs can be reliably inferred from GW observations alone. 
This is because changes in the stellar structure and tidal deformability induced by finite-temperature effects can be degenerate with variations in the underlying EOS, making it difficult to disentangle the two contributions. 
On the other hand, if the hadronic EoS was independently and sufficiently constrained, for example through EM observations, such as those from NICER, or complementary nuclear physics experiments, sufficiently precise GW measurements could potentially provide constraints on the combination of temperatures of the binary system. 
However, our results suggest these effects would become most relevant for relatively larger central temperatures, $T_c \sim 5$ MeV, which is likely not representative of a typical NS configuration.

An additional implication concerns the systematic uncertainties associated with EoS inference. 
If NSs possess appreciable finite-temperature effects, but their GW signals are analyzed using models trained exclusively on zero-temperature EoSs, the inferred EoS could be systematically biased. 
In this scenario, thermal corrections to the stellar structure and tidal deformability may be incorrectly attributed to variations in the cold EoS. 
Although our results demonstrate that finite-temperature effects can produce appreciable changes in the $\Lambda$--$C$ and $\Lambda_a$--$\Lambda_s$ relations, the corresponding bias in the recovered EoS is not straightforward to quantify, owing to the nonlinear mapping between EoS parameters and GW observables. 
Determining the magnitude of this potential bias would require a dedicated inference study in which finite-temperature configurations are analyzed using zero-temperature EoS models.

For this initial study, we only included a single EoS with npe matter.  Through this study,  we built the framework that includes merging a core EoS with a crust, includes the very flexible finite $T$ expansion, and solves structure equations to obtain macroscopic properties. Thus, using this framework, future work could explore variations in the crust EoS, $T=0$ core EoS, or different $\left.\partial s/\partial T\right|_{\mu_B}$ prescriptions. 
Exotic phases of matter such as hyperons and/or quarks may affect our conclusions. In particular, hyperons are known to have rather non-trivial thermal effects \cite{Raduta:2020fdn,Sedrakian:2021qjw,Kochankovski:2022rid,Raduta:2022elz,Kochankovski:2023trc,Blacker:2023opp,Kochankovski:2025lqc,Tsiopelas:2024ksy,Jacobsen:2026yle} and would require an extension to the finite $T$-expansion due to the presence of strangeness \cite{Yang:2025wop,Danhoni:2025qpn}.  Additionally, color superconducting phases require other terms in the finite $T$ expansion \cite{Gholami:2025yqf}.

We found that the definition of the surface at finite $T$ presents a significantly challenge and introduces modeling uncertainty. Here we used the ideal gas approximation to circumvent this issue, but our study demonstrates it would be preferable for those working on crust and atmosphere EoS to provide either clear criteria for surface definitions at finite $T$ or EoS that extrapolate down to smaller $n_B$.

Future work could also relax the assumption of $\beta$-equilibrium. 
While this approximation is appropriate for the equilibrium configurations considered here, it need not hold during rapidly evolving astrophysical processes in which weak interactions cannot maintain chemical equilibrium on relevant timescales \cite{Alford:2021ogv,Most:2022yhe,Alford:2023gxq} such as PNSs or within binary NS mergers. 
One could even consider the connection of this work here to neutrino reaction networks (see e.g. \cite{Storbacka:2026ehf}), which may further change the macroscopic properties. 
However, work outside of $\beta$-equilibrium then requires choices about how the EoS varies with electric charge fraction and strangeness fraction, which leads to EoS that are 3 or 4 dimension such that further constraints must be considered.

It would be interesting to study thermal effects in a more self-consistent thermal evolution model that includes  realistic heating and cooling mechanisms, nuclear reactions, and transport processes. For NS mergers, then one would need to include effects such as rotation, magnetic fields, and additional particle species, would provide a more complete understanding of how finite-temperature physics influences gravitational wave observables.

\section{Acknowledgments}
We thank David Friedenberg for providing the crust model used in this work.
We also thank D\'ebora Mroczek for helpful conversations related to the finite-$T$ expansion.
We acknowledge the support of the Simons Foundation through Award No. 896696, the Simons Foundation International through Award No. SFI-MPS-black hole-00012593-01, and the National Science Foundation (NSF) through grant no. PHY-2512423 and within the framework of the MUSES collaboration, under grant number OAC2103680.
JNH acknowledges the US-DOE Nuclear Science Grant No. DE-SC0023861.

\bibliography{references/merged, references/not_inspire}

\appendix

\section{Isentropic Integration}
\label{sec:isentropic-integration}
To capture the PNS regime, we explore NS configurations with central temperatures corresponding to entropies per baryon spanning approximately $s/n_B \approx 0$--$2$. 
In our calculations, $s/n_B$ is determined from the thermodynamic state of each stellar model rather than imposed as a fixed sequence parameter.
We therefore construct our stellar sequences at fixed $T_c$, while the corresponding entropy per baryon varies along each sequence as the central density is varied.
Here we describe our integration methods.
We first derive the small-T expansion equations for the mass, temperature, and chemical potential that approximate their values at a small distance from $r=0$ within the NS core.
This requires expressions for $dT/dr$ and $d\mu_B/dr$ valid at the stellar center.

Because the expansion provides semi-analytical relations among the thermodynamic quantities $p$, $\varepsilon$, $n_B$, and $s$, the isentropic condition can be imposed directly by requiring 
\begin{align}
\frac{d}{dr}\left(\frac{s}{n_B}\right) = 0.
\end{align}
Expanding this condition gives 
\begin{align}
0 = \frac{1}{n_B}\frac{ds}{dr} - \frac{s}{n_B^2}\frac{dn_B}{dr},
\end{align}
and using that $s$ and $n_B$ are functions of $(\mu_B,T)$, the chain rule yields 
\begin{align}
0 = \frac{1}{n_B}\left(\frac{\partial s}{\partial \mu_B}\frac{d\mu_B}{dr} + \frac{\partial s}{\partial T}\frac{dT}{dr}\right) - \frac{s}{n_B^2}\left(\frac{\partial n_B}{\partial \mu_B}\frac{d\mu_B}{dr} + \frac{\partial n_B}{\partial T}\frac{dT}{dr}\right).
\end{align}
The pressure gradient can similarly be written as
\begin{align}
\frac{dp}{dr} = \frac{\partial p}{\partial \mu_B}\frac{d\mu_B}{dr} + \frac{\partial p}{\partial T}\frac{dT}{dr},
\end{align}
where $dp/dr$ is determined by the TOV equations.
Together, these relations form a coupled system that can be solved algebraically for the temperature and chemical potential gradients:
\begin{widetext}

\begin{align}
    \frac{dT}{dr} \!&=\! \frac{dp}{dr} \Bigg[\! \left. \frac{dn_{B}}{d\mu_B} \right|_{T=0}\!s \!-\!  \left. \frac{\partial^2 s}{\partial T \partial \mu_B } \right|_{T, \mu_B} \!\!n_B T  \Bigg] \!\!\times \!\! \Bigg[\! \left. \frac{\partial s}{\partial T } \right|_{T=0, \mu_B=1000} \!n_B^2 + s \left(\! \left. \frac{dn_{B}}{d\mu_B} \right|_{T=0}\!s - 2 \!\left. \frac{\partial^2 s}{\partial T \partial \mu_B } \right|_{T, \mu_B} \!\!n_B T \right) \!\!\Bigg]^{-1} \\
    \frac{d \mu_B}{dr} \!&=\! \frac{dp}{dr} \Bigg[ \!\!\left. \frac{\partial s}{\partial T } \right|_{T=0, \mu_B=1000} \!n_B -  \!\left. \frac{\partial^2 s}{\partial T \partial \mu_B } \right|_{T, \mu_B} \!\!n_B T  \Bigg] \!\!\times\!\!  \Bigg[ \!\!\left. \frac{\partial s}{\partial T } \right|_{T=0, \mu_B=1000} \!n_B^2 + s \!\left( \!\!\left. \frac{dn_{B}}{d\mu_B} \right|_{T=0}s - 2 \left. \frac{\partial^2 s}{\partial T \partial \mu_B } \right|_{T, \mu_B} \!\!n_B T \right) \!\!\Bigg]^{-1} 
\end{align}

\end{widetext}
where $dn_{B,0}/d\mu_B$ is obtained from the zero-temperature EoS, and the remaining derivatives are evaluated using the finite-temperature expansion.
Because these relations depend on the finite-temperature expansion, they cease to be reliable near the crust and stellar surface.
Rather, they are used only to construct regular asymptotic expansions near the stellar center, where the finite-temperature expansion remains valid. 

To integrate the stellar structure equations, we specify central values $(T_0, \mu_{B,0})$ consistent with the regime of validity of the finite-temperature expansion.
Using the expansion equations above, we compute the corresponding central pressure and energy density.
For a small initial radius $r_c$, the boundary conditions are

\begin{widetext}
\begin{align}
m_c &= \frac{4}{3}\pi \varepsilon_0 r_c^3, \\
\nonumber
T_c &= T_0 - \frac{2 \pi}{3} \Bigg[ \left( \left.\frac{\partial n_B(\mu_{B,0})}{\partial \mu_B} \right|_{T=0} s_0 - \left. \frac{\partial^2 s}{\partial T \partial \mu_B }\right|_{T} n_{B,0} T_0 \right) \left( p_0 + \varepsilon_0 \right) \left( 3 p_0 + \varepsilon_0 \right) \Bigg] \times \\
& \Bigg[ \left.\frac{\partial n_B(\mu_{B,0})}{\partial \mu_B} \right|_{T=0} s_0^2 - 2 \left. \frac{\partial^2 s}{\partial T \partial \mu_B }\right|_{T} n_{B,0}^2 s_{0} T_{0} + n_{B,0}^2   \left. \frac{\partial s}{\partial T} \right|_{T=0, \mu_B=1000}  \Bigg]^{-1} r_c^2, 
\\
\nonumber
\mu_{B,c} &= \mu_{B,0} - \frac{2 \pi}{3} \Bigg[ \left(- \left. \frac{\partial^2 s}{\partial T \partial \mu_B }\right|_{T} s_0 T_0 + n_{B,0}\left. \frac{\partial s}{\partial T} \right|_{T=0, \mu_B=1000} \right) \left(p_0 + \varepsilon_0 \right) (3p_0 + \varepsilon_0) \Bigg] \times \\ 
& \Bigg[ \left. \frac{\partial n_B(\mu_{B,0})}{\partial \mu_B} \right|_{T=0} s_0^2 - 2 \left. \frac{\partial s}{\partial T \partial \mu_B} \right|_{T} n_{B,0} s_{0} T_0 + n_{B,0} \left. \frac{\partial s}{\partial T} \right|_{T=0, \mu_B=1000}  \Bigg]^{-1} r_c^2 .
\label{eq:snb_asymp}
\end{align}
\end{widetext}
In these expressions, $T, \mu_B, s$ and $n_B$ are in terms of MeV while $p$ and $\varepsilon$ are dimensionless geometrized units, with the solar mass $(M_\odot)$ setting the reference scales for mass and length, as is common in the integration of the TOV expressions.

\subsection{Pseudo-Enthalpy Isentropic Integration Method}
When integrating the TOV equation, numerical stability motivates integration with respect to pseudo-enthalpy, as introduced by Lindblom~\cite{Lindblom1992}. Here, we re-derive the appropriate equations assuming isentropy, rather than the zero-temperature approximation.

We begin with the first law of thermodynamics, written in a per baryon basis as
\begin{align}
de = Td(s/n_B) - p d(1/n_B),
\end{align}
where 
\begin{align}
    e=\frac{\varepsilon}{n_B},
\end{align}
is the energy per baryon and $\bar{s}=s/n_B$ is the entropy per baryon.
Defining the enthalpy per baryon as 
\begin{align}
    h = e + \frac{p}{n_B} = \frac{\varepsilon+p}{n_B},
\end{align}
we obtain 
\begin{align}
    dh = de + d(p/n_B).
\end{align}
Substituting the first law gives 
\begin{align}
    dh = T d(s/n_B) + \frac{dp}{n_B}.
\end{align}
For an isentropic configuration, $d(s/n_B)=0$, while in the zero-temperature limit the thermal contribution vanishes.
In either case, 
\begin{align}
    dh = \frac{dp}{n_B},
\end{align}
which can be written as 
\begin{align}
    d \ln h = \frac{dp}{\varepsilon+p}.
\end{align}

For the finite-temperature configurations considered here, it is useful to introduce the logarithmic enthalpy variable
\begin{align}
    H \equiv \ln \left( \frac{h}{h_{\mathrm{ref}}}  \right),
\end{align}
where $h_{\mathrm{ref}}$ is a constant reference enthalpy.
Since the enthalpy per baryon satisfies the thermodynamic relation
\begin{align}
    h = \mu_B + T(s/n_B),
    \label{eq:h-muB}
\end{align}
the logarithmic enthalpy relation can be written as
\begin{align}
    \mu_B = h_{\mathrm{ref}}e^H - T(s/n_B),
    \label{eq:muB-from-H}
\end{align}
and for a specified entropy per baryon defined at the core, $\left. \left( s/n_B \right) \right|_{\mathrm{target}}$,
\begin{align}
    T=\frac{h_{\mathrm{ref}} e^H-\mu_B}{\left. \left( s/n_B \right) \right|_{\mathrm{target}}}.
\end{align}

Toward the surface of the NS, the finite-temperature expansion becomes unreliable as the chemical potential approaches the low-density regime near $\mu_n \approx 930$ MeV.
Consequently, although the thermodynamic relations can be used to determine $d\mu_B/dH$ and $dT/dH$, these expressions are no longer reliable sufficiently close to the surface. 
We therefore determine $\mu_B$ and $T$ numerically from the thermodynamic constraints above.
Specifically, this is resolved by employing a root finder that satisfies the expression in Eq.~\eqref{eq:h-muB}, along with
\begin{align}
    \left. \left( s/n_B \right) \right|_{\mathrm{transition}} = \left. \left( s/n_B \right) \right|_{\mathrm{target}}.
\end{align}

At $T=0$, determining $h_{\mathrm{ref}}$ is straightforward; it is given by the surface value of $\mu_B$, namely $\mu_N$, the neutron chemical potential.
This relation remains valid for finite-temperature configurations, for which $h_{\mathrm{ref}}=\mu_{B,\mathrm{surface}}$.
However, $\mu_{B,\mathrm{surface}}$ depends on the surface temperature and therefore cannot be determined a priori. 
For the integration and root-finding scheme, we instead define $h_{\mathrm{ref}}$ as the minimum $\mu_B$ available in the crust EoS data for a given a $T_c$.

The zero-entropy case is treated separately. 
When $s/n_B=0$, the temperature is set to $T=0$ and the chemical potential is obtained directly from
\begin{align}
    \mu_B=h_{\rm ref}e^H,
\end{align}
without invoking the root finder. 
This avoids attempting to determine a unique root from the entropy constraint when there is zero entropy.

The stellar surface is commonly identified by the point at which the pressure approaches zero in a radius-based integration, or the enthalpy approaches zero in an enthalpy-based integration. 
However, at finite temperature, the low-density matter does not provide an equally well-defined vacuum boundary, and the finite-temperature expansion is not valid arbitrarily close to the surface. 
We therefore adopt a density-based stopping condition.
Using the nuclear saturation density
\begin{align}
n_{\rm sat}=0.16~{\rm fm}^{-3},
\end{align}
the integration is terminated when
\begin{align}
\frac{n_B}{n_{\rm sat}}=10^{-9}.
\end{align}
The same density threshold is used for both the isentropic and globally thermally-equilibrated configurations, providing a common surface convention for the two thermal prescriptions.

\section{Global Thermal Equilibrium Integration Method}
\label{sec:gte-integration}
To obtain the equations used to determine the thermal and chemical potential gradients in a globally thermally-equilibrated NS, we adopt the thermodynamic assumptions described by \citet{Lima:2019brf}, most importantly global thermal equilibrium. 
Under these conditions, the heat and diffusive particle fluxes vanish, resulting in
\begin{align}
    \nabla_r(e^{\nu/2}T) = 0,
\end{align}
and
\begin{align}
    \nabla_r(e^{\nu/2}\mu_B) = 0.
\end{align}
Therefore, the relative redshifted temperature and chemical potential are redshifted throughout the star, and $\mu_B/T = \mathrm{constant}$ is maintained radially.
A more mathematical treatment of thermal equilibrium in general relativity is given in \cite[p.~261, Sec.~X.11.2]{Choquet-Bruhat:2014okh}, which shows that detailed balance in a perfect fluid — a sufficient condition for entropy conservation — similarly leads to the conclusion that $\mu_B/T = \mathrm{constant}$.

As in the isentropic case, we use the equations to compute the central pressure and energy density.
For a small initial radius $r_c$, the boundary conditions are 
\begin{align}
m_c &= \frac{4}{3}\pi\varepsilon_0 r_c^3, \label{eq:equil_m_asymp}\\
\mu_{B,c} &= \mu_{B,0} - \frac{2}{3}\pi\mu_{B,0}(3p_0+\varepsilon_0)r_c^2, \label{eq:equil_mu_asymp}\\
T_c &= T_0 - \frac{2}{3}\pi T_0(3p_0+\varepsilon_0)r_c^2. \label{eq:equil_T_asymp}
\end{align}

\subsection{Gibbs Free Energy Integration Method}
Numerical integration of the TOV equations is often performed using the pseudo-enthalpy formulation \cite{Lindblom1992} in order to improve numerical stability. 
This approach, however, becomes complicated once the finite-temperature effects are included.

Instead, we adopt an alternative formulation based on the Gibbs free energy per baryon, 
\begin{align}
g = h - T\bar{s} = \frac{\varepsilon+p}{n_B} - \bar{s}T,
\label{eq:g}
\end{align}
where $h$ is the enthalpy.
Differentiating gives
\begin{align}
dg = \frac{dp}{n_B} - (s/n_B)\,dT,
\end{align}
and taking the radial derivative, 
\begin{align}
\frac{dg}{dr} = \frac{1}{n_B}\frac{dp}{dr} - (s/n_B)\frac{dT}{dr}.
\end{align}

Using the stellar structure equations, one obtains 
\begin{align}
\frac{dr}{d\ln g} = -\frac{r(r-2m)}{m+4\pi r^3 p}.
\label{eq:drdx}
\end{align}
The equation has the same functional form as the pseudo-enthalpy integration variable used in the standard TOV solver.
Applying the chain rule then yields the reformulated structure equations
\begin{align}
\frac{dm}{d\ln g} = -\frac{4\pi\varepsilon r^3(r-2m)}{m+4\pi r^3 p},
\label{eq:dmdx}
\end{align}
\begin{align}
\frac{dT}{d\ln g} = T,
\label{eq:dTdx}
\end{align}
\begin{align}
\frac{d\mu_B}{d\ln g} = \mu_B.
\label{eq:dmudx}
\end{align}
Pressure may be obtained through solving for the EoS, or using the integrating equation for pressure,
\begin{align}
    \frac{dp}{d \ln g}=p+\varepsilon,
\end{align}
both recovering the same solution.

To initialize the integration, we define the central value 
\begin{align}
\ln g_c = \ln\left(\frac{\mu_{B,c}}{g_\mathrm{ref}}\right),
\end{align} 
as a constant reference Gibbs free energy, analogous to the reference enthalpy $h_\mathrm{ref}$.
This value can be interpreted as the reference scale of $\mu_B$ at the stellar surface, such that $\ln g = 0$ when $\mu_B=g_\mathrm{ref}$.
Because the inclusion of temperature lowers the minimum allowed chemical potential, the stellar surface generally cannot be predicted analytically through pressure stopping conditions, as is traditionally done in the zero-temperature regime.
Identical to the isentropic configuration, integration is stopped when $n_B/n_0=10^{-9}$.

An important caveat of the integration procedure outlined here is that the relation between enthalpy and chemical potential is not as straightforward as in the cold NS case. 
Consequently, the monotonic relationship between chemical potential and radius that holds for cold configurations is not generally guaranteed at finite temperature, particularly near the stellar surface where enthalpy and temperature decrease at different rates. 
We therefore do not assign a chemical potential within the ideal-gas atmosphere. 
Determining $\mu_B$ in this region would require specifying the appropriate surface chemical potential, $\mu_{\rm surface}$, which is not fixed by the atmospheric prescription adopted here.  
\section{Additional Results for Different Mass Ratios}
\label{sec:extra-data}
In this appendix, we present the corresponding results for binaries with mass ratios $q=0.75$ and $0.85$, complementing the $q=0.95$ results discussed in the main text. 
These additional cases provide a comparison of the $T$ dependence of the relationship between $\Lambda_s$ and $\Lambda_a$, as well as $\tilde{\Lambda}$ and $\mathcal{M}$ across different mass ratios, $q$. As in the main text, we consider both isentropic and globally thermally equilibrated configurations.

\begin{figure}[htbp]
    \centering
    \includegraphics[width=1\linewidth]{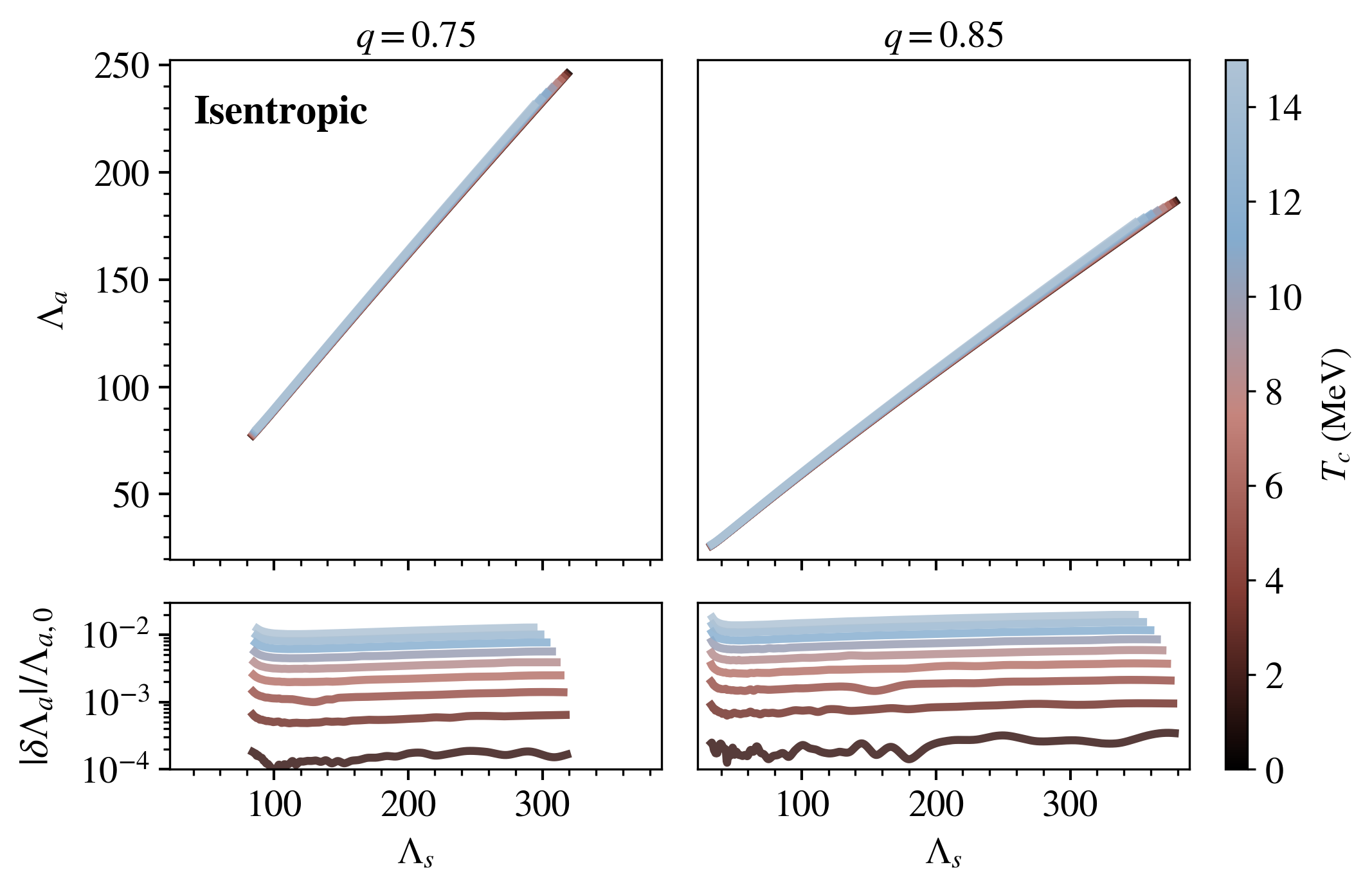}
    \caption{$\Lambda_s$ as a function of $\Lambda_a$ with $q=0.75$ and $0.85$ for the isentropic configuration, with $T_c$ of the pairs ranging from 0 to 5 MeV as indicated by the color bar.
    }
\end{figure}

\begin{figure}[htbp]
    \centering
    \includegraphics[width=1\linewidth]{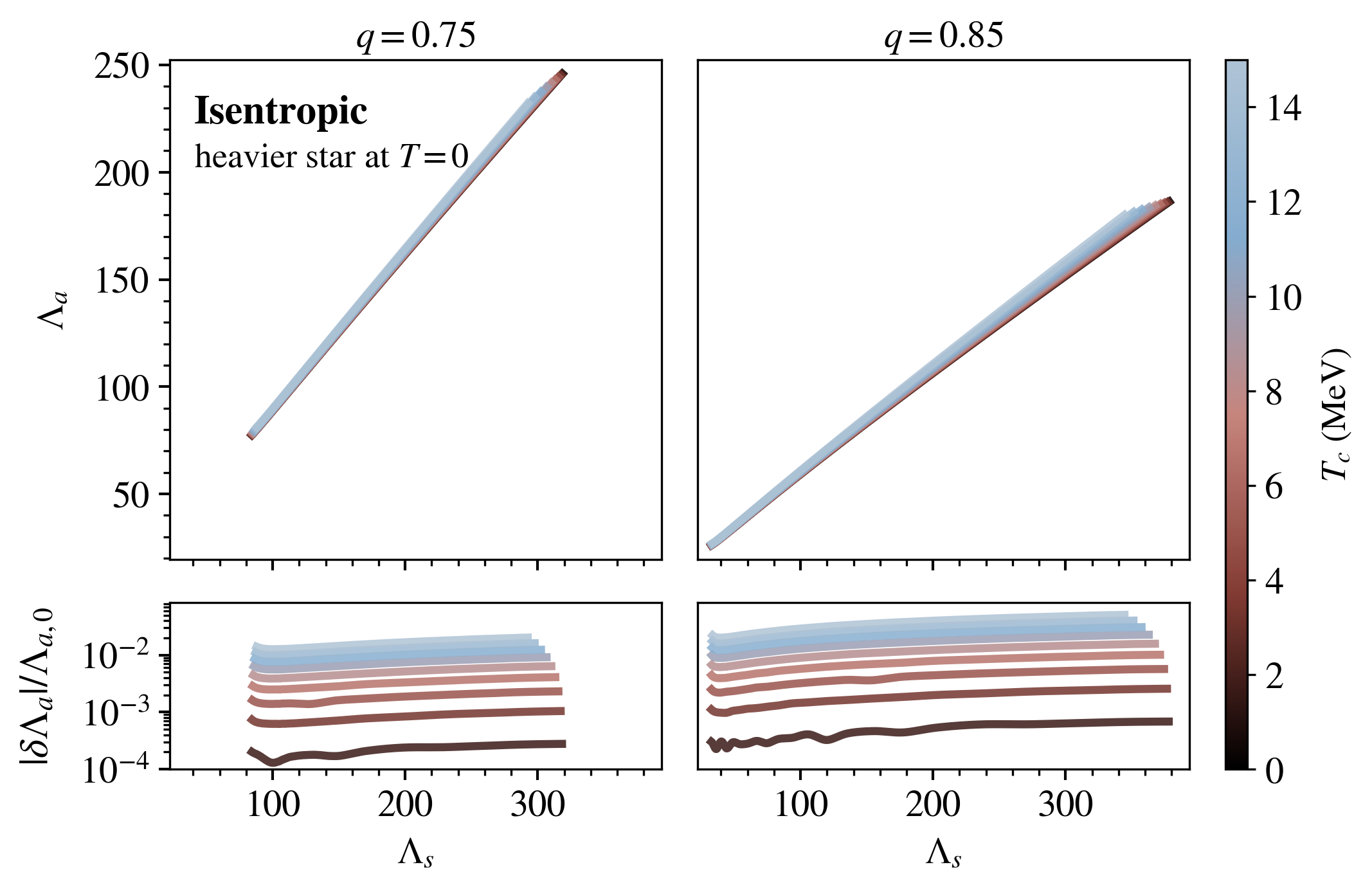}
    \caption{$\Lambda_s$ as a function of $\Lambda_a$ with $q=0.75$ and $0.85$ for the isentropic configuration, with $T_c$ of the pairs ranging from 0 to 5 MeV as indicated by the color bar.
    }
\end{figure}

\begin{figure}[htbp]
    \centering
    \includegraphics[width=1\linewidth]{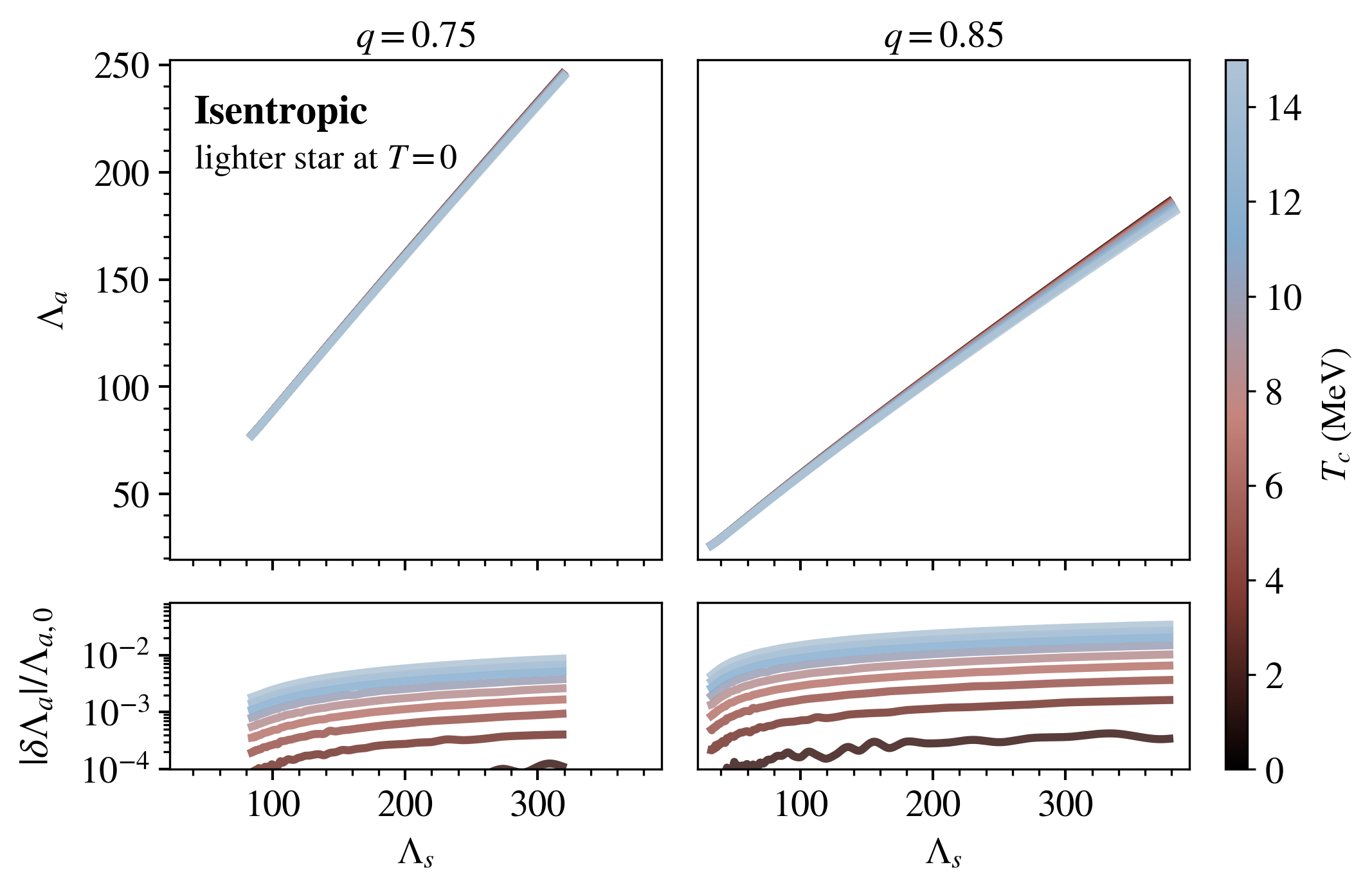}
    \caption{$\Lambda_s$ as a function of $\Lambda_a$ with $q=0.75$ and $0.85$ for the isentropic configuration, with $T_c$ of the pairs ranging from 0 to 5 MeV as indicated by the color bar.
    }
\end{figure}

\begin{figure}[htbp]
    \centering
    \includegraphics[width=1\linewidth]{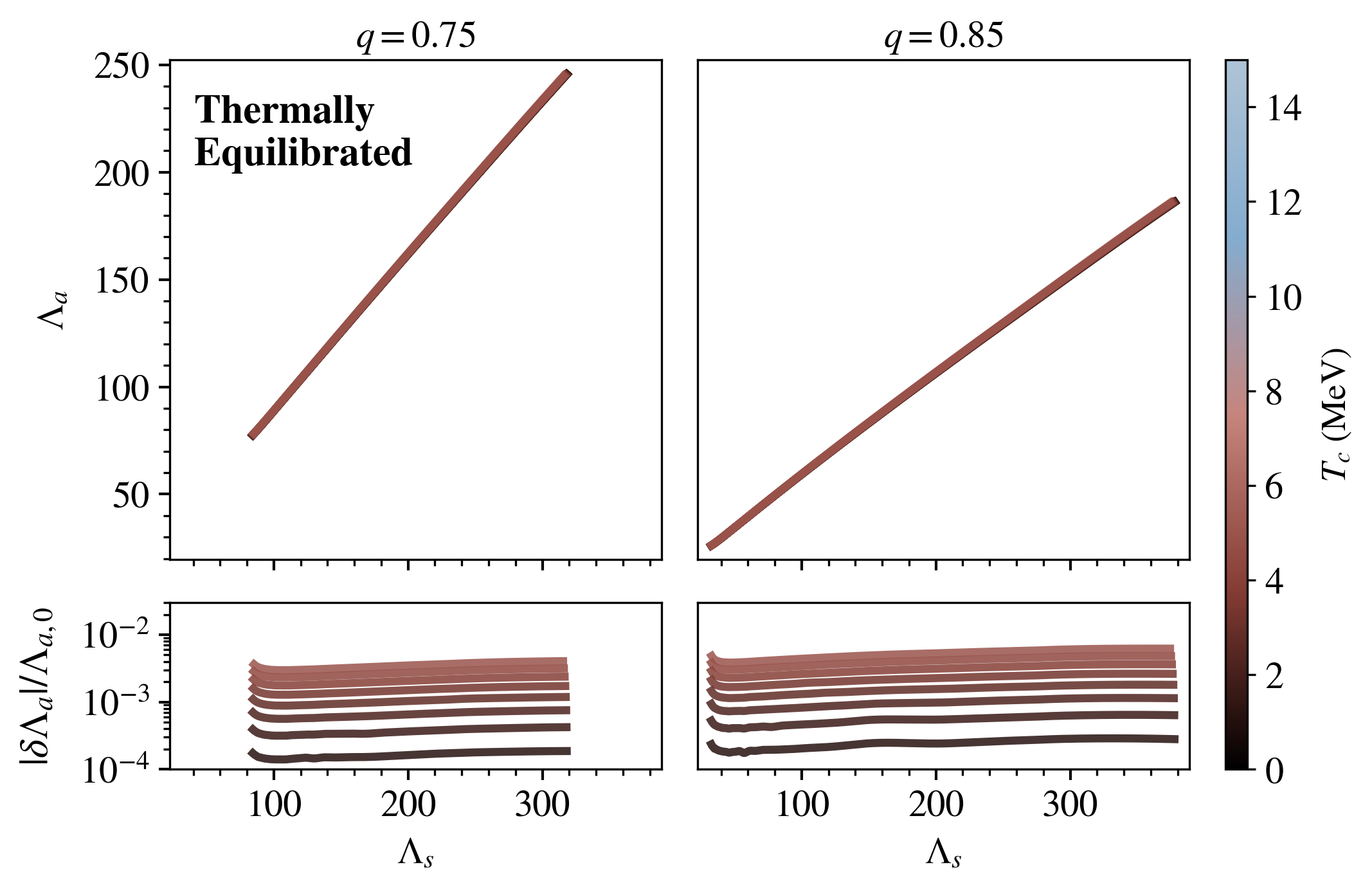}
    \caption{$\Lambda_s$ as a function of $\Lambda_a$ with $q=0.75$ and $0.85$ for the globally thermally equilibrated configuration, with $T_c$ of the pairs ranging from 0 to 5 MeV as indicated by the color bar.
    }
\end{figure}

\begin{figure}[htbp]
    \centering
    \includegraphics[width=1\linewidth]{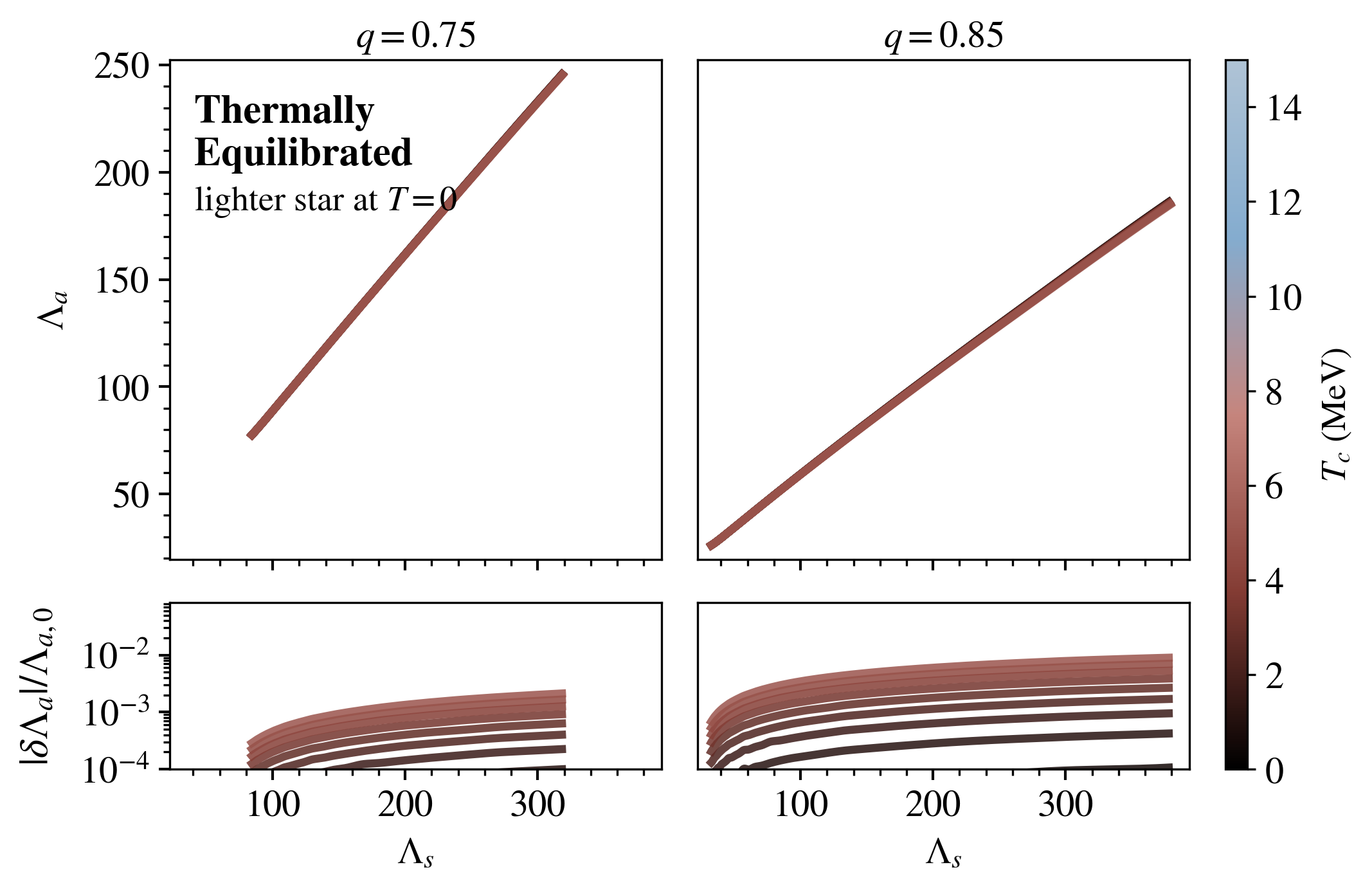}
    \caption{$\Lambda_s$ as a function of $\Lambda_a$ with $q=0.75$ and $0.85$ for the isentropic configuration, with $T_c$ of the pairs ranging from 0 to 5 MeV as indicated by the color bar.
    }
\end{figure}

\begin{figure}[htbp]
    \centering
    \includegraphics[width=1\linewidth]{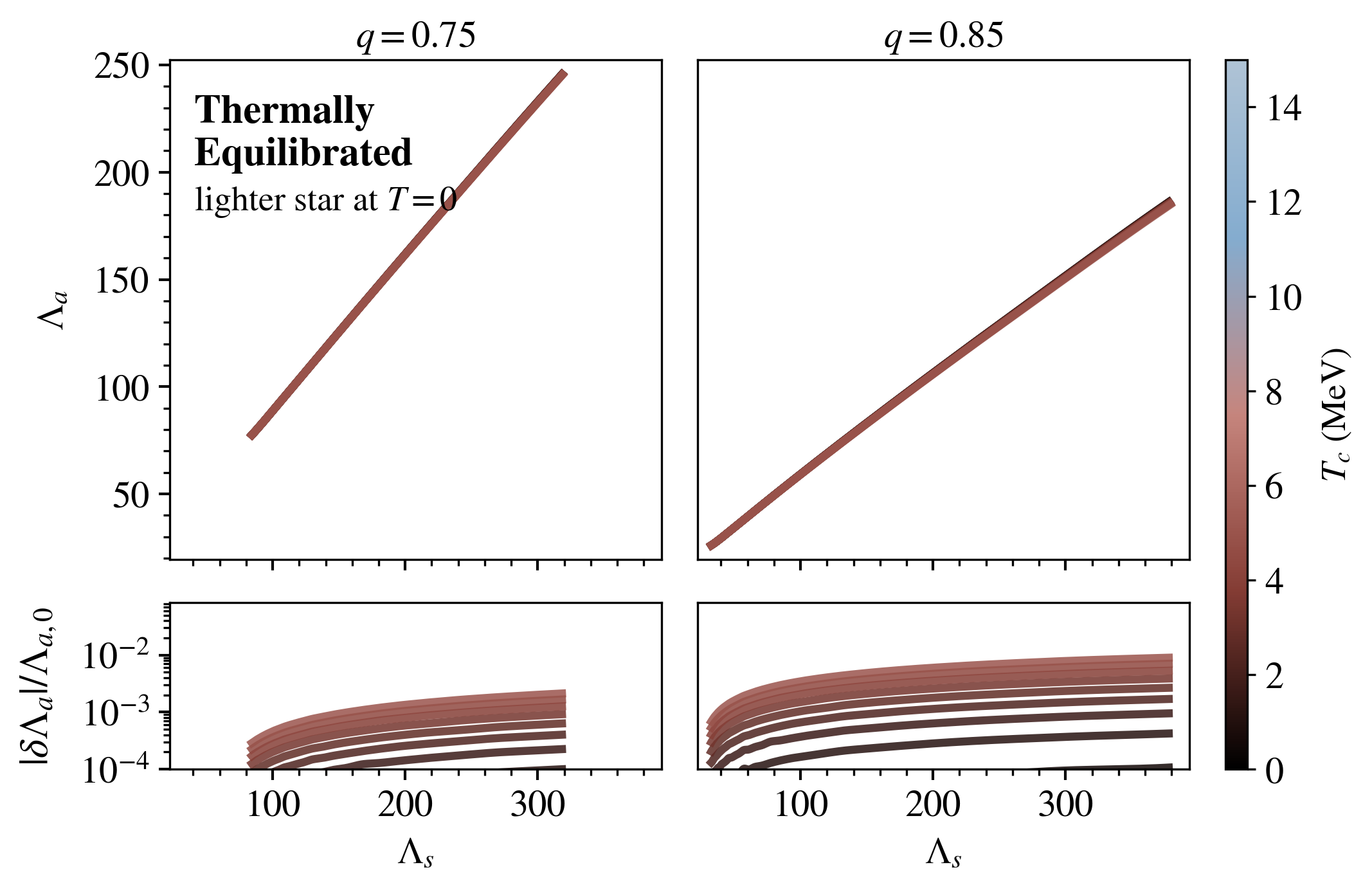}
    \caption{$\Lambda_s$ as a function of $\Lambda_a$ with $q=0.75$ and $0.85$ for the isentropic configuration, with $T_c$ of the pairs ranging from 0 to 5 MeV as indicated by the color bar.
    }
\end{figure}

\begin{figure}[htbp]
    \centering
    \includegraphics[width=1\linewidth]{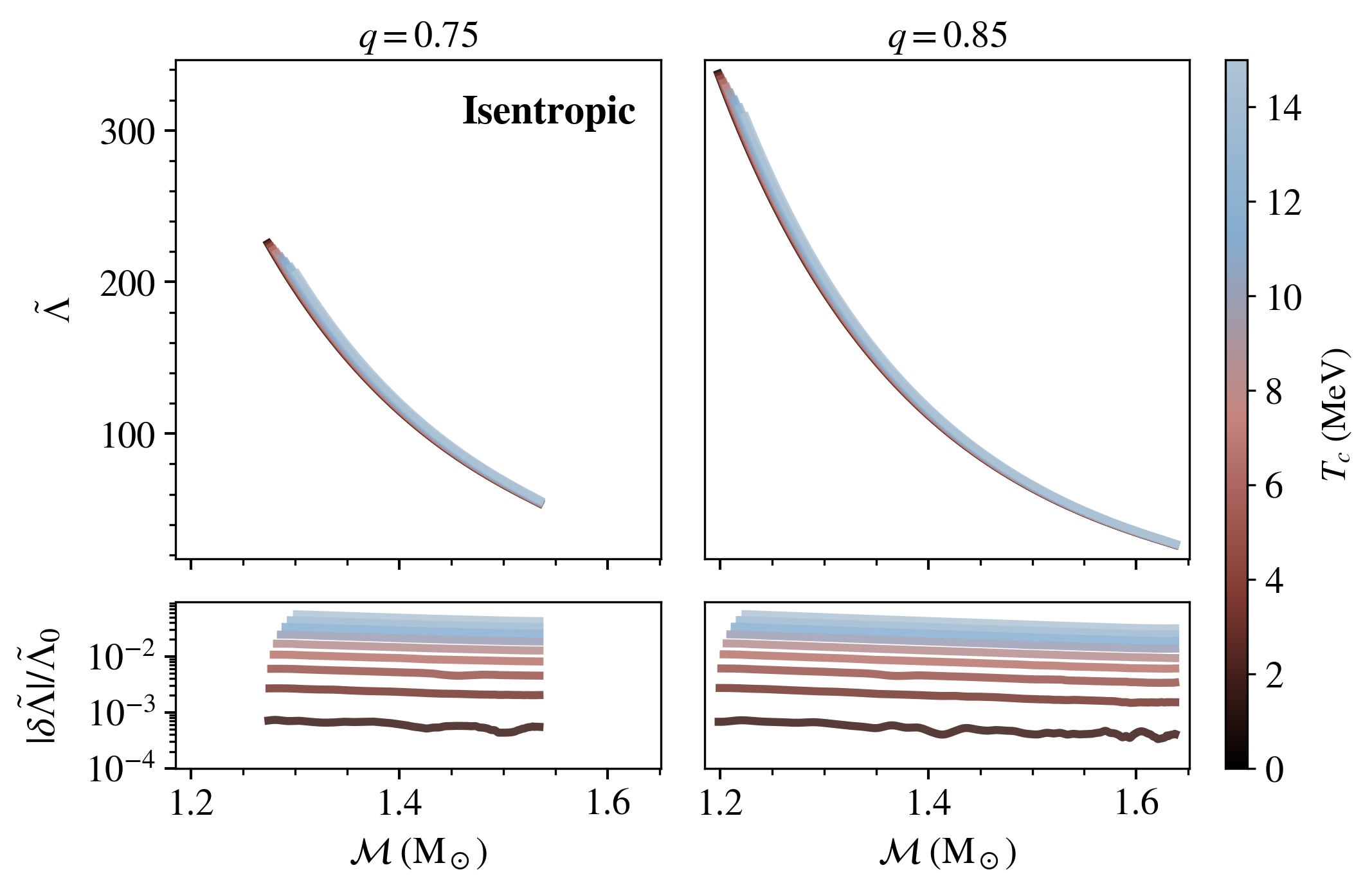}
    \caption{$\tilde{\Lambda}$ as a function of $\mathcal{M}$ with $q=0.75$ and $0.85$ for the isentropic configuration, with $T_c$ of the pairs ranging from 0 to 15 MeV as indicated by the color bar.
    }
    \label{fig:Isen_EffLvChirpM_extra}
\end{figure}

\begin{figure}[htbp]
    \centering
    \includegraphics[width=1\linewidth]{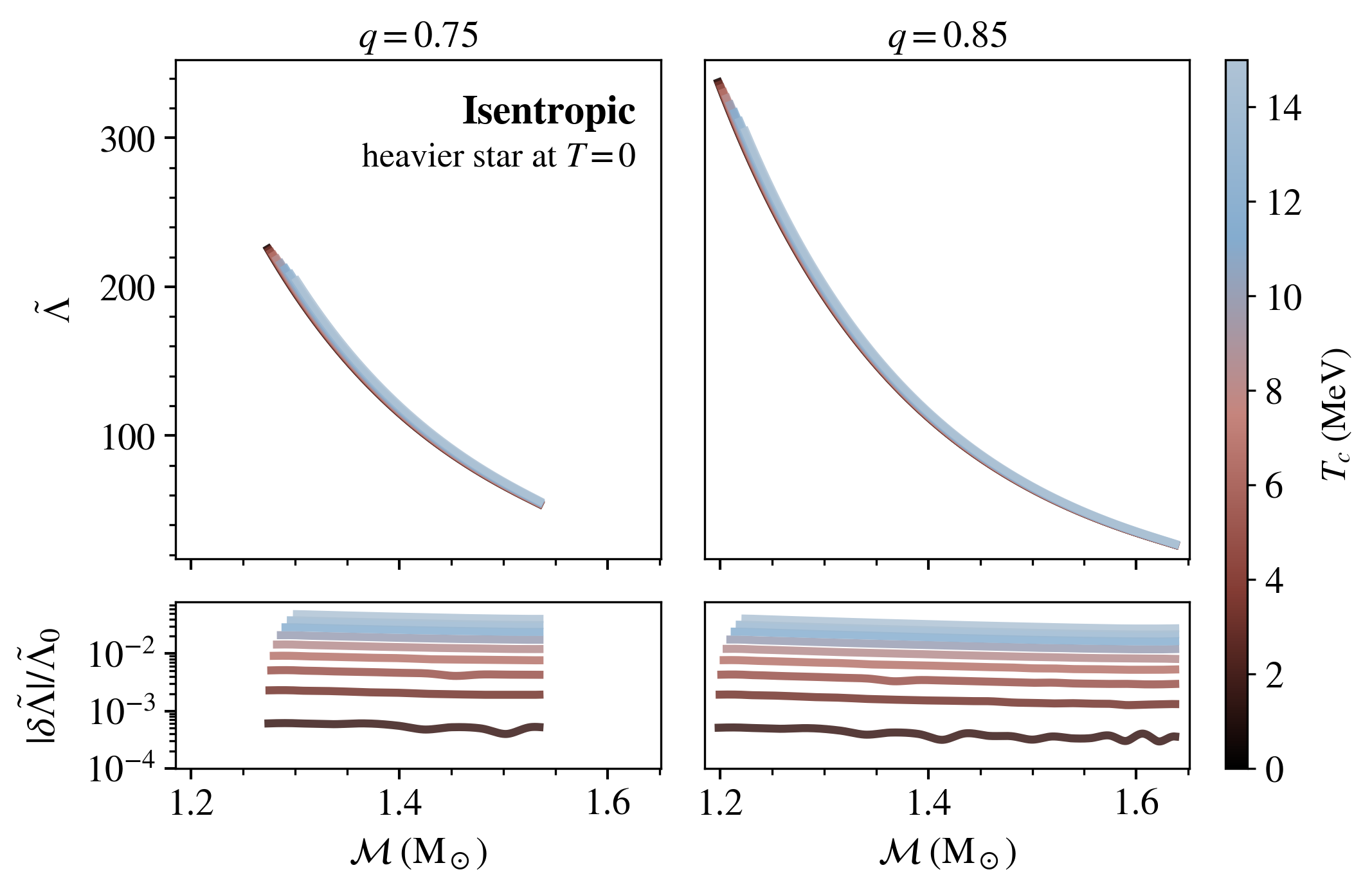}
    \caption{$\tilde{\Lambda}$ as a function of $\mathcal{M}$ with $q=0.75$ and $0.85$ for the isentropic configuration, with $T_c$ of the pairs ranging from 0 to 15 MeV as indicated by the color bar.
    }
\end{figure}

\begin{figure}[htbp]
    \centering
    \includegraphics[width=1\linewidth]{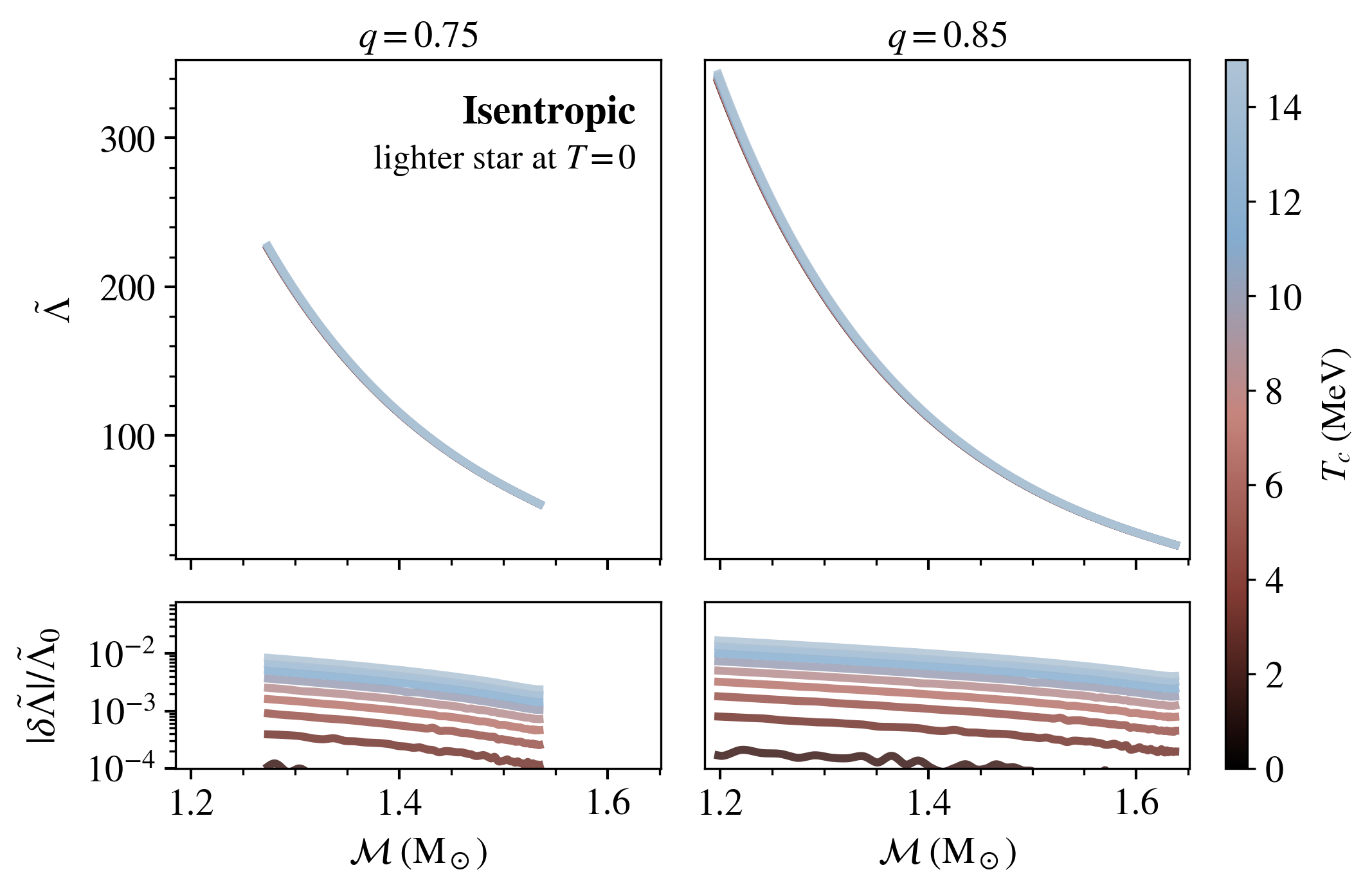}
    \caption{$\tilde{\Lambda}$ as a function of $\mathcal{M}$ with $q=0.75$ and $0.85$ for the isentropic configuration, with $T_c$ of the pairs ranging from 0 to 15 MeV as indicated by the color bar.
    }
\end{figure}

\begin{figure}[htbp]
    \centering
    \includegraphics[width=1\linewidth]{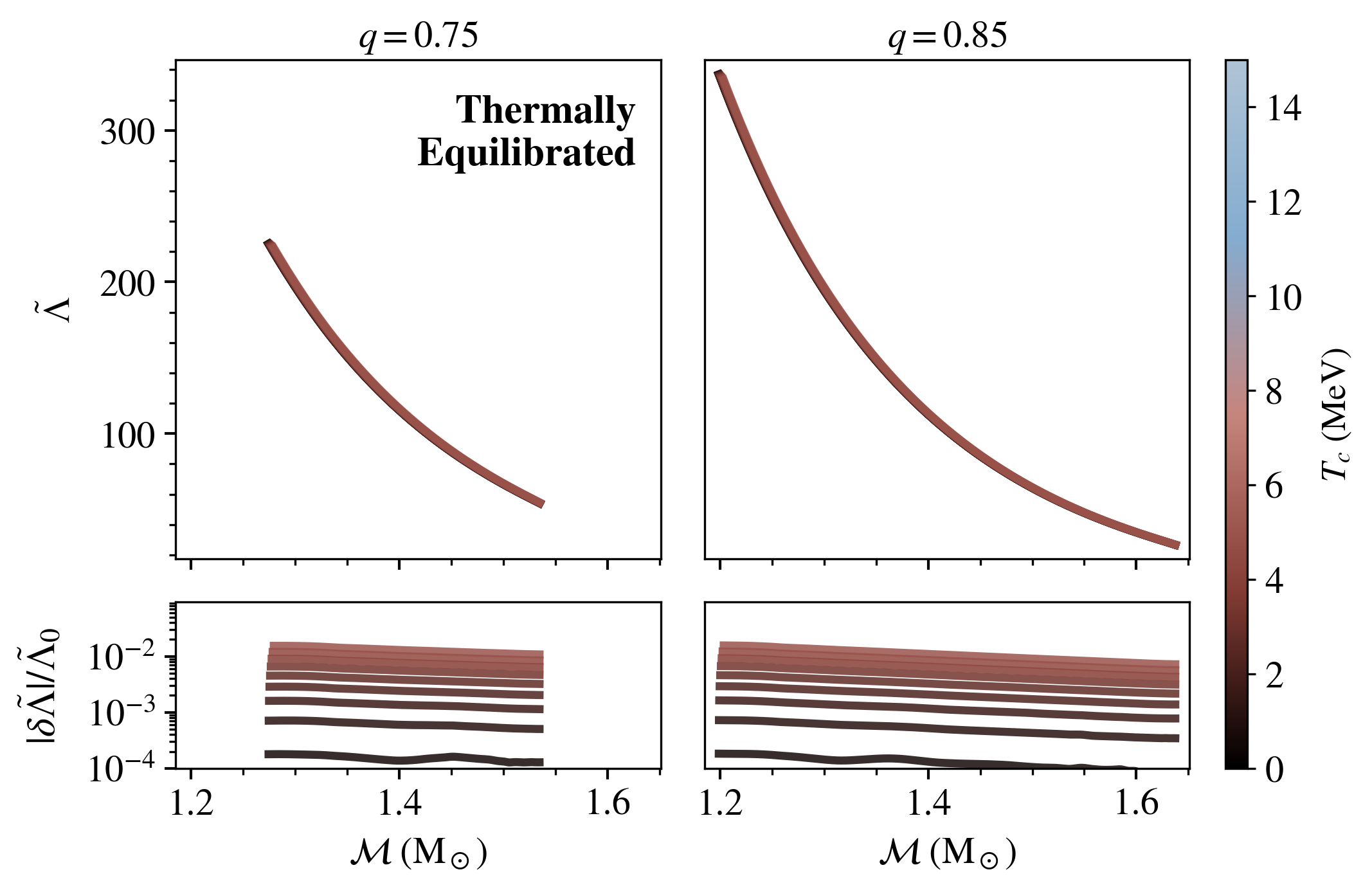}
    \caption{$\tilde{\Lambda}$ as a function of $\mathcal{M}$ with $q=0.75$ and $0.85$ for the globally thermally equilibrated configuration, with $T_c$ of the pairs ranging from 0 to 5 MeV as indicated by the color bar.
    }
    \label{fig:GTE_EffLvChirpM_extra}
\end{figure}

\begin{figure}[htbp]
    \centering
    \includegraphics[width=1\linewidth]{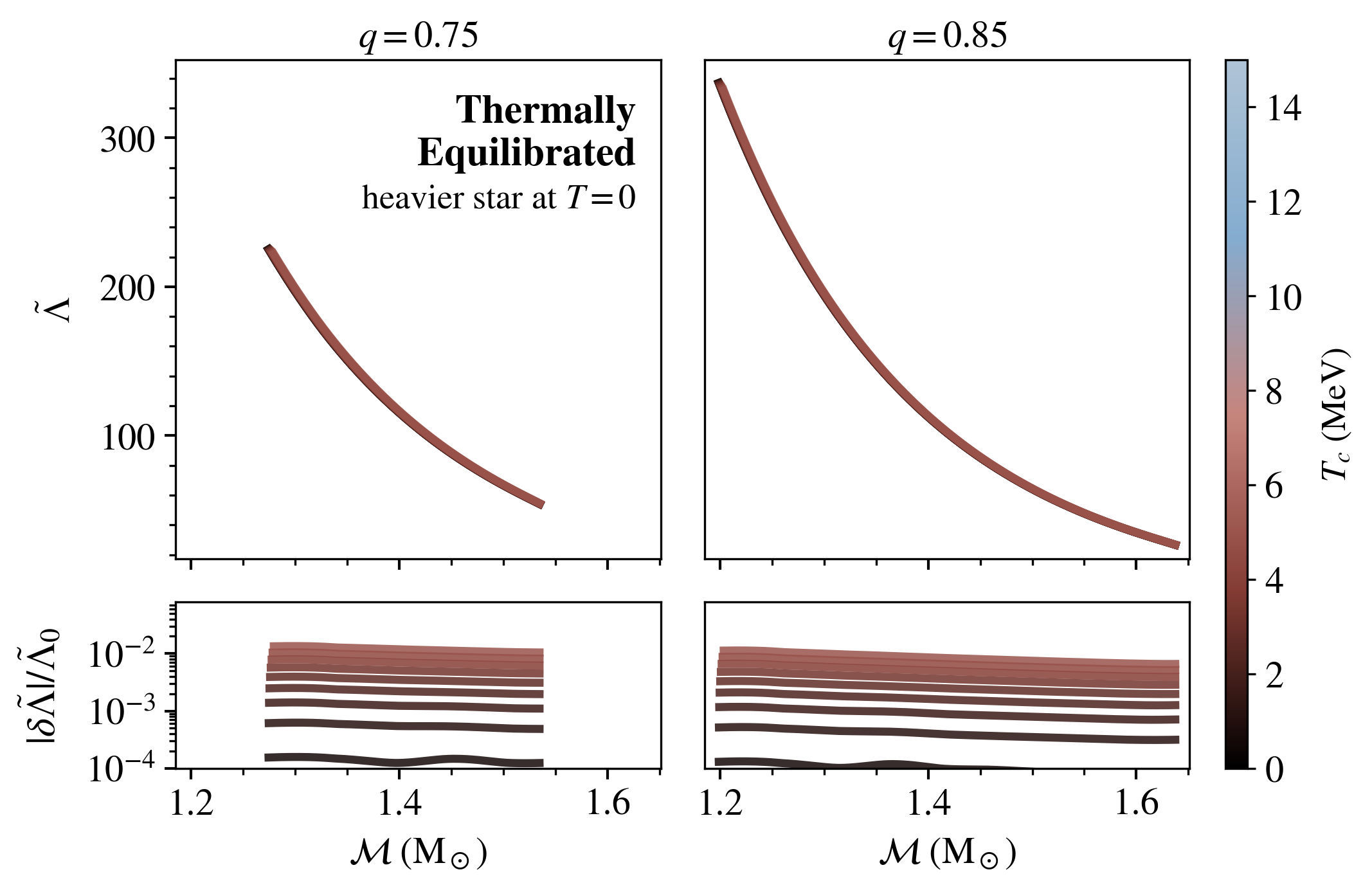}
    \caption{$\tilde{\Lambda}$ as a function of $\mathcal{M}$ with $q=0.75$ and $0.85$ for the isentropic configuration, with $T_c$ of the pairs ranging from 0 to 15 MeV as indicated by the color bar.
    }
\end{figure}

\begin{figure}[htbp]
    \centering
    \includegraphics[width=1\linewidth]{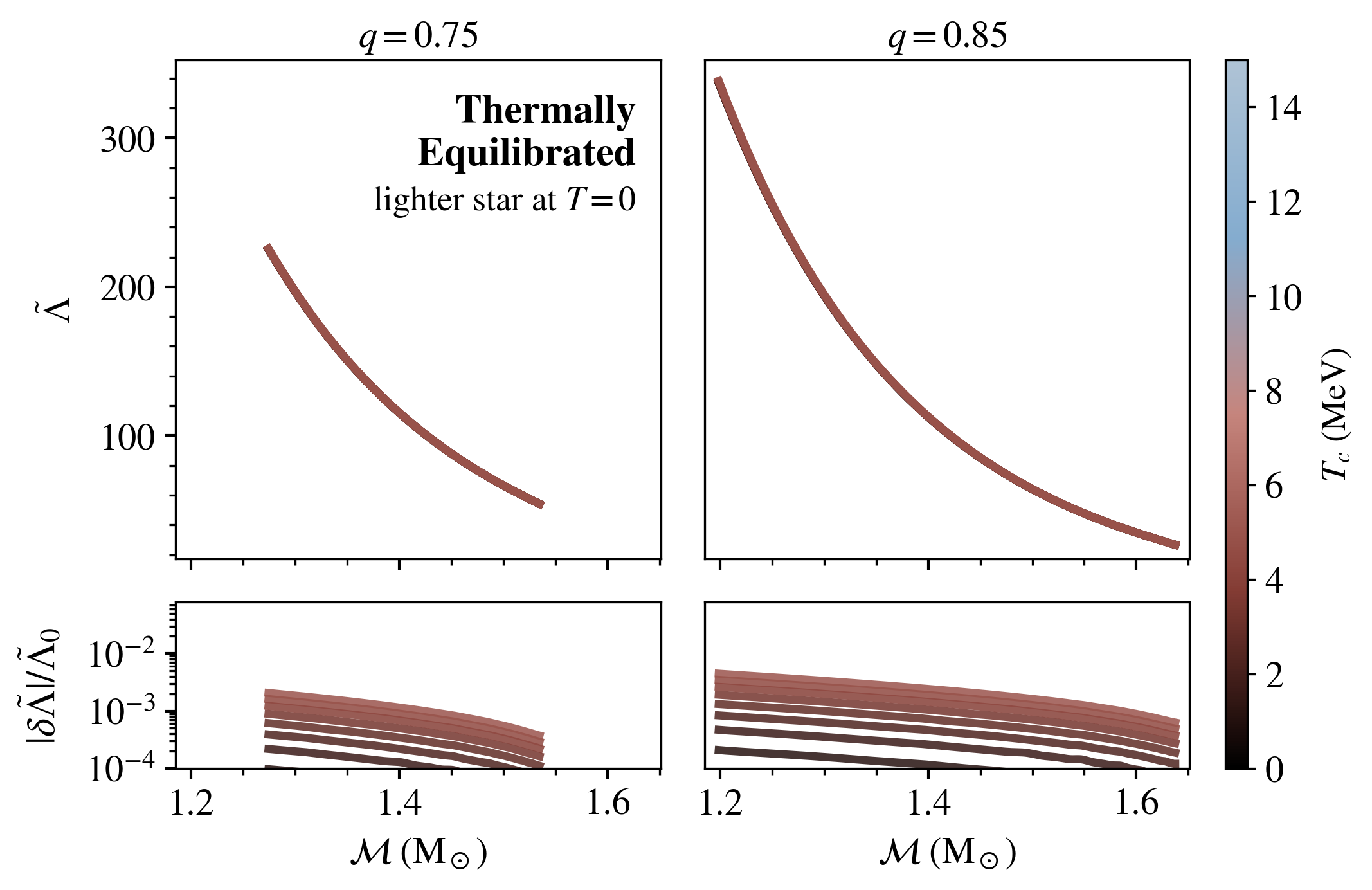}
    \caption{$\tilde{\Lambda}$ as a function of $\mathcal{M}$ with $q=0.75$ and $0.85$ for the isentropic configuration, with $T_c$ of the pairs ranging from 0 to 15 MeV as indicated by the color bar.
    }
\end{figure} 
\section{Error Quantification}
\label{sec:error-quantification}
This body of work is intended to be exploratory and, in many respects, approximate, owing to the inherent difficulty of modeling finite-temperature NSs. 
It is therefore important to assess the sensitivity of the results to numerical choices and to the ranges of model parameters employed throughout this work. 
Here we quantify the impact of these choices on the macroscopic NS observables considered in this work, namely the mass, radius, and tidal deformability. 

\subsection{Stopping Conditions}
As described above, integration of the TOV equations is terminated once the baryon number density reaches a sufficiently small value, indicating that the surface of the NS has been reached.
The stopping condition adopted throughout this work is $n_B/n_{\rm sat}=10^{-9}$, where $n_{\rm sat}$ is the nuclear saturation density. 
We first investigate how varying this stopping condition affects the macroscopic properties of the resulting NS configurations. 

\begin{figure*}[t]
    \centering

    \includegraphics[width=0.49\textwidth]{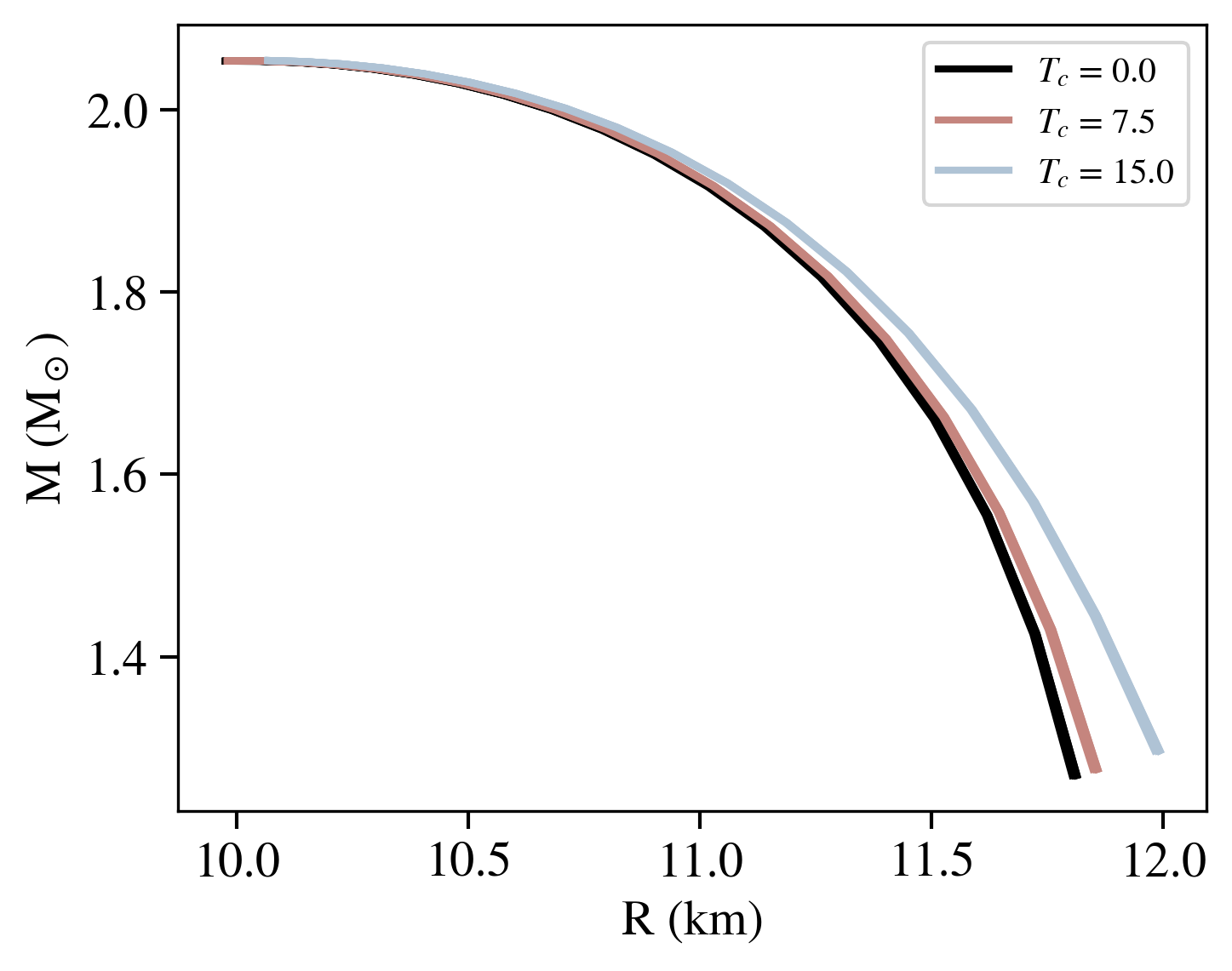}
    \includegraphics[width=0.49\textwidth]{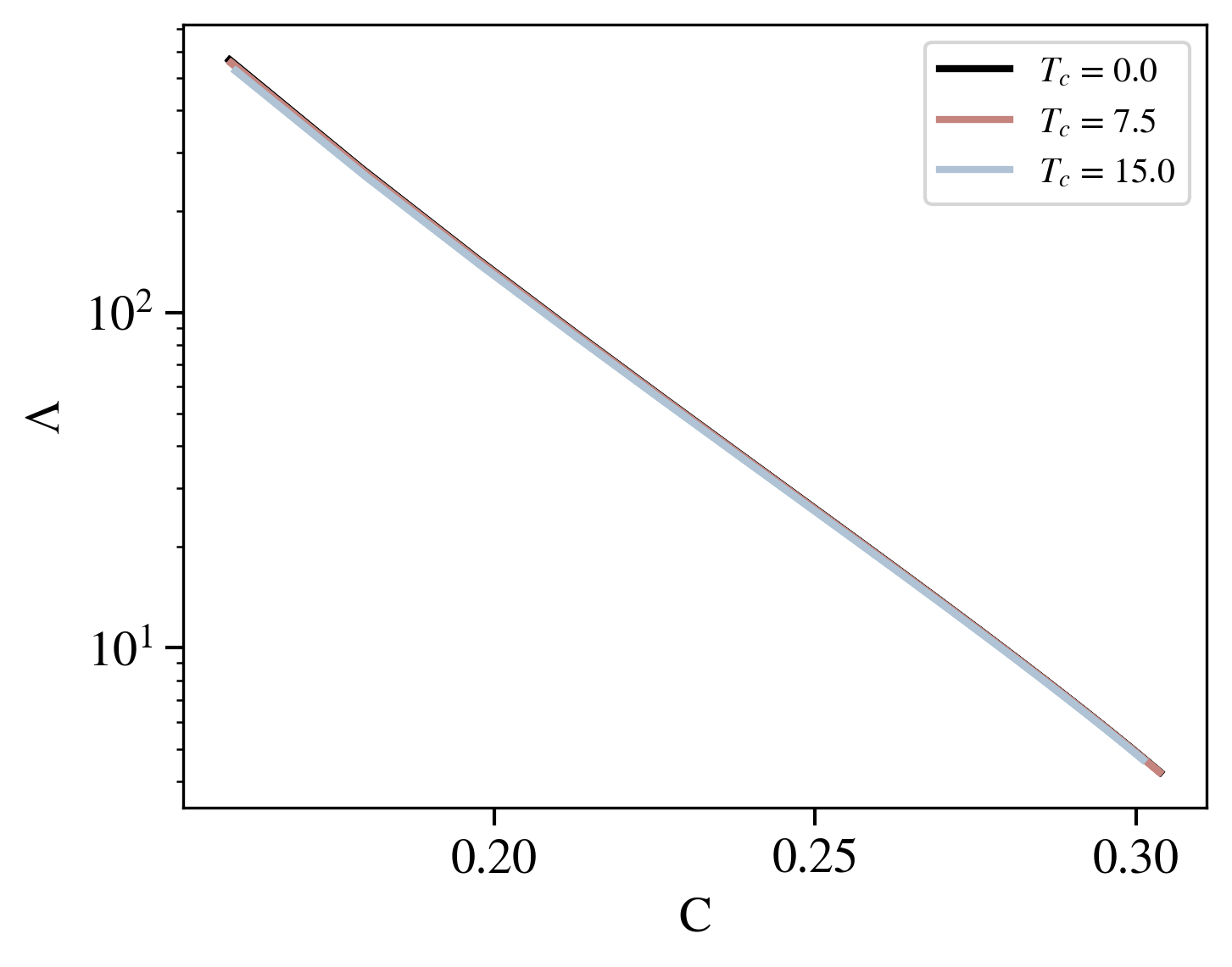}

    \includegraphics[width=0.49\textwidth]{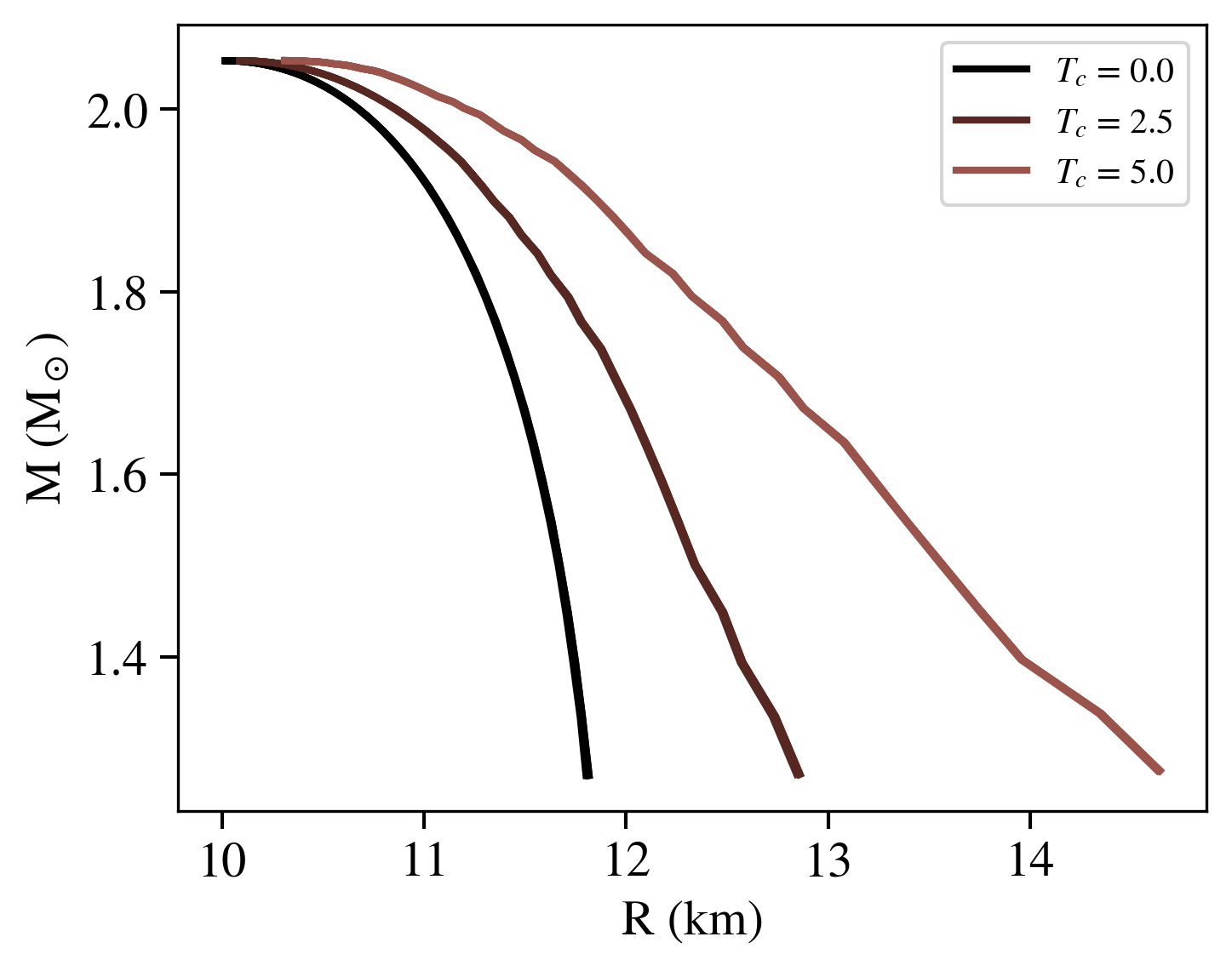}
    \includegraphics[width=0.49\textwidth]{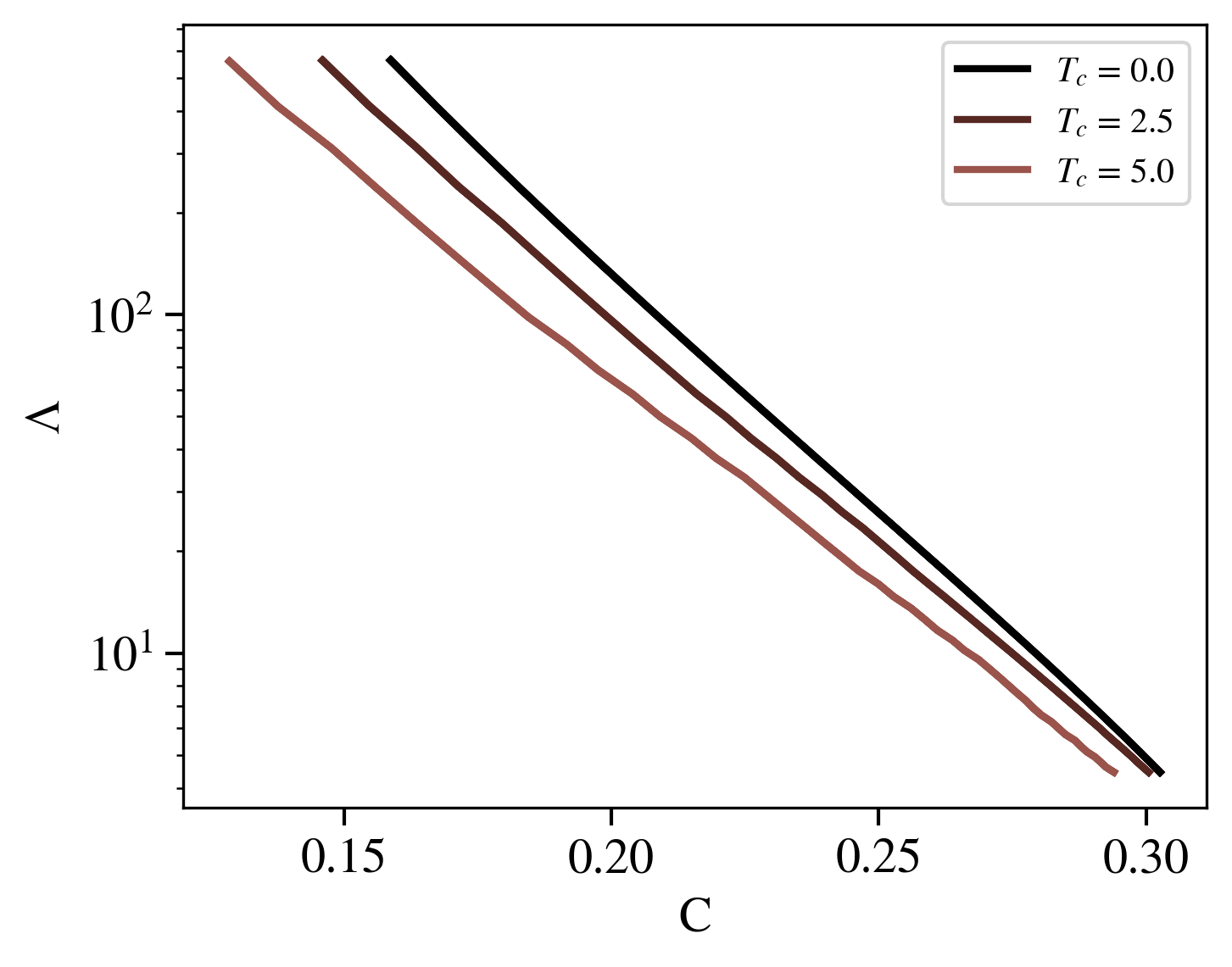}

    \caption{Dependence of the isentropic \emph{(top)} and globally thermally-equilibrated \emph{(bottom)} NS mass--radius relation \emph{(left)} and tidal deformability--compactness relation \emph{(right)} on varying the number density stopping condition within the range $n_B/n_{\rm sat}=10^{-8}$--$10^{-12}$. Visually, there is little distinction between each run.}
    \label{fig:StopConditionDifference}
\end{figure*}

To quantify this dependence, we selected a subset of temperatures considered for both the isentropic and globally thermally-equilibrated configurations and repeated the calculations while varying the stopping conditions over $n_B/n_{\rm sat}=10^{-8},10^{-9},10^{-10},10^{-11}$, and $10^{-12}$.
The resulting M-R and $\Lambda$-C relations are shown in Fig.~\ref{fig:StopConditionDifference} for the isentropic and globally thermally-equilibrated cases, respectively.
In both cases, the choice of stopping condition produces very little discernible variation in the macroscopic observables.

For the isentropic configurations, very little dependence is observed for either the M-R or $\Lambda$-C relations.
The largest fractional difference in mass across all central energy densities, relative to the configuration using $n_B /n_{\rm sat}$ = $10^{-9}$, occurs for $T_c = 15$ MeV and is $1.3 \times 10^{-6}$. 
The corresponding maximum fractional differences in radius and tidal deformability are $4.9 \times 10^{-4}$ and $9.4 \times 10^{-6}$, respectively.

The globally thermally-equilibrated configurations exhibit similarly strong convergence, although the fractional differences are slightly larger than in the isentropic case.
The largest fractional difference in mass across all central energy densities, relative to the configuration using $n_B/n_{\rm sat}=10^{-9}$, occurs for $T_c=5$ MeV and is below numerical precision of the integrator. 
The corresponding maximum fractional differences in radius and tidal deformability are $1\times10^{-3}$ and $6.8 \times 10^{-5}$, respectively.

These results demonstrate that the adopted stopping condition, $n_B/n_{\rm sat}=10^{-9}$, has a negligible effect on the macroscopic NS properties for both classes of configurations considered in this work. 
In particular, the resulting variations are substantially smaller than the physical variations explored throughout the main analysis.

\subsubsection{Finite-Temperature Expansion Coefficients}

As discussed when introducing the finite-temperature expansion employed to model core of the NSs considered in this work, the thermodynamic variables depend on several expansion coefficients.
Specifically, these are $s_T$ and $s_{T, \mu_B}$, as discussed in Eqs.~\eqref{eq:dsdTValue} and \eqref{eq:dsdTdmuValue}.
These values were selected to lie within the range reported in Mroczek et al.~\cite{Mroczek:2024sfp}. More specifically, \citet{Mroczek:2024sfp} find a range of approximately $s_T$ = 1--1.3$\times 10^5$ MeV$^2$ and approximately $s_{T, \mu_B}$ = 10--70 MeV.
To assess the sensitivity of the macroscopic observables to these uncertainties, we independently vary each coefficient over its reported range while holding the remaining coefficients fixed. 

\begin{figure*}[t]
    \centering

    \includegraphics[width=0.49\textwidth]{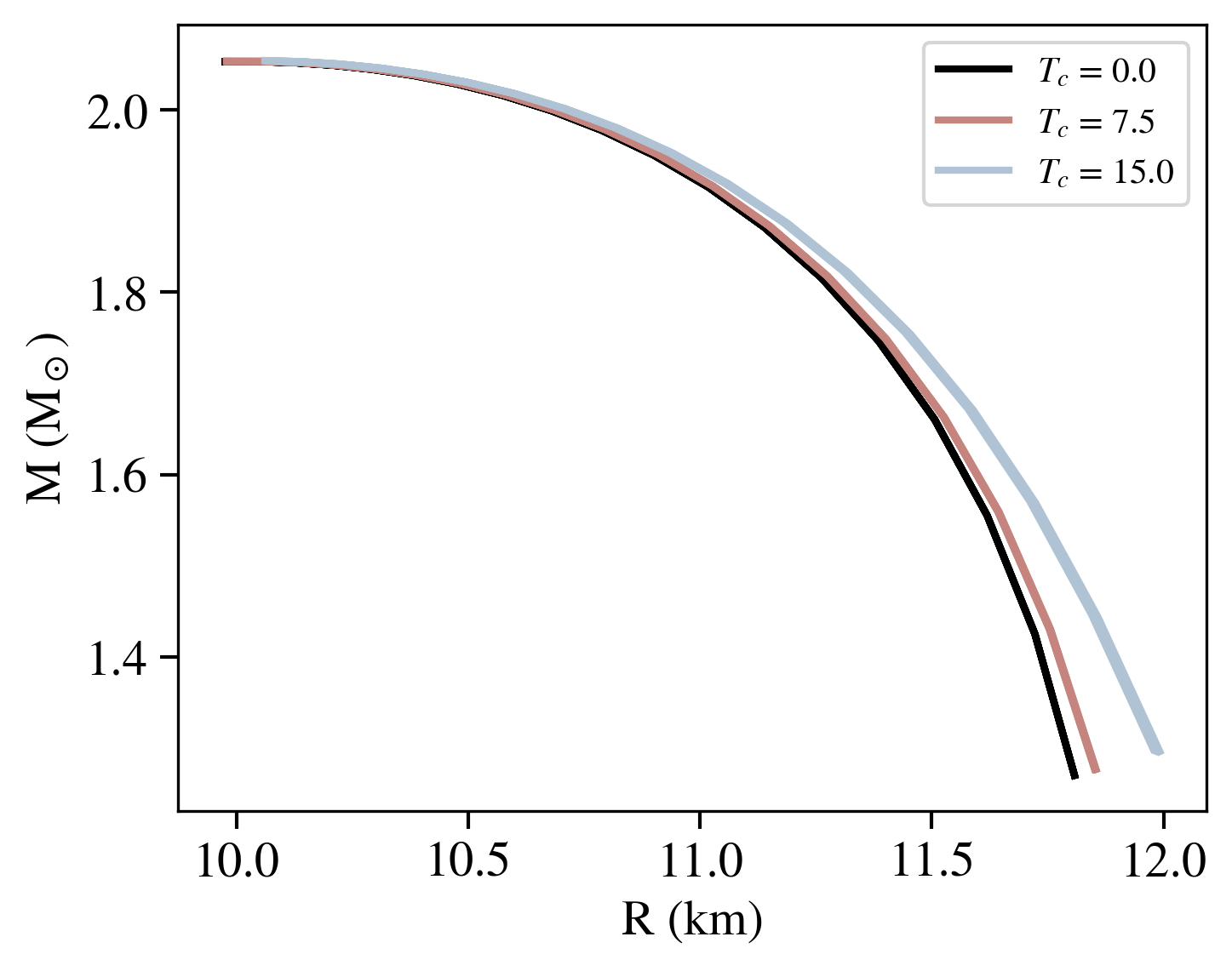}
    \includegraphics[width=0.49\textwidth]{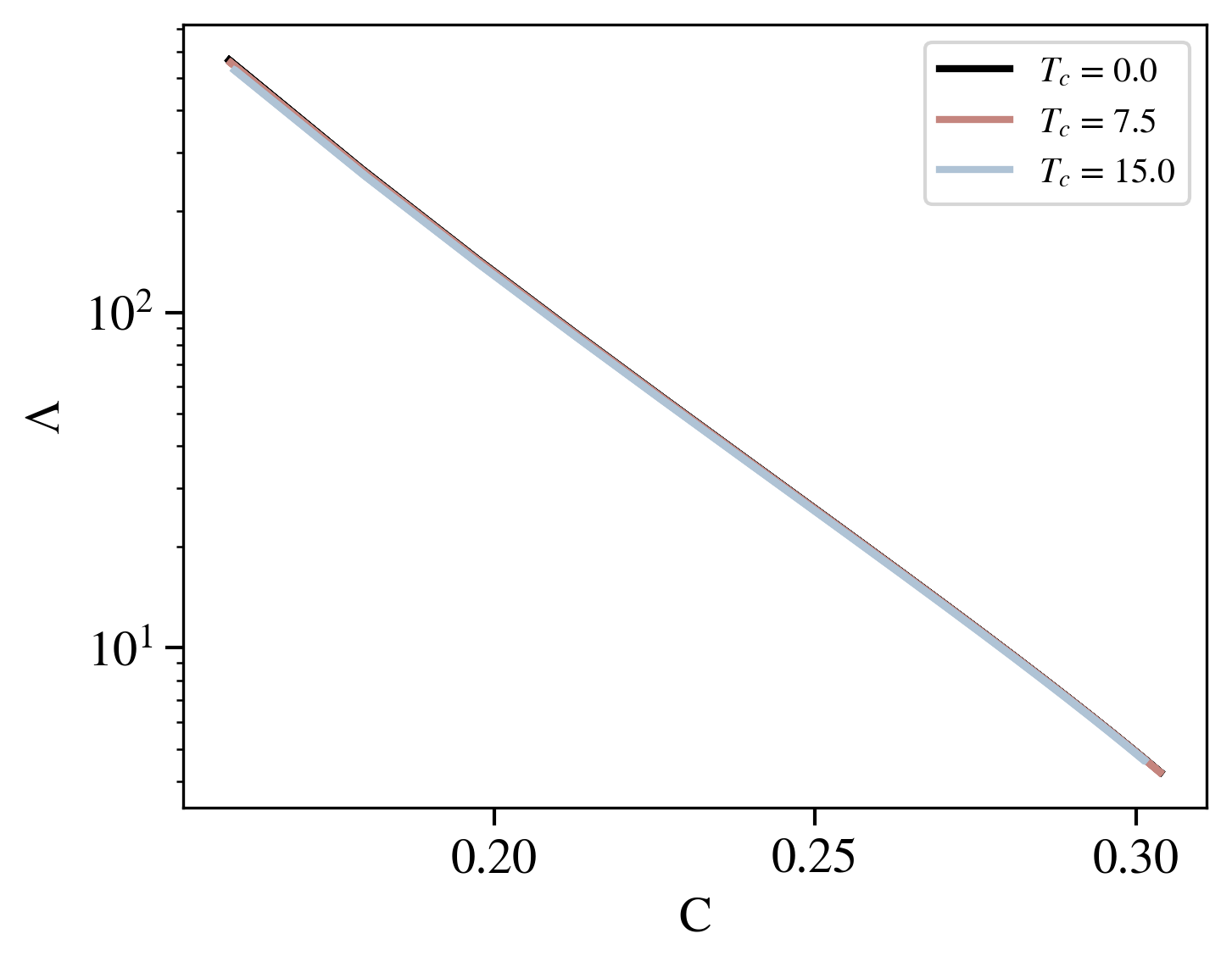}

    \includegraphics[width=0.49\textwidth]{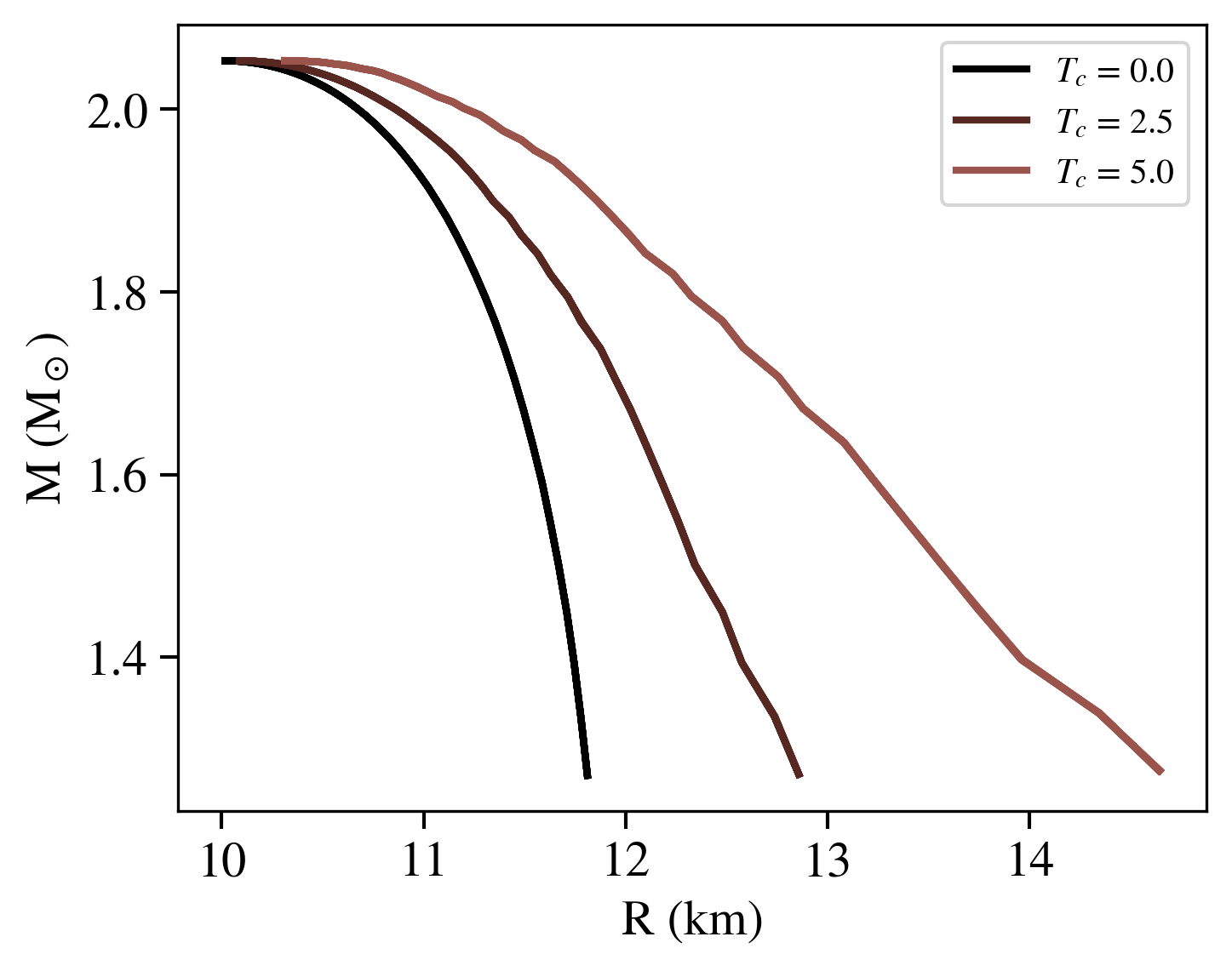}
    \includegraphics[width=0.49\textwidth]{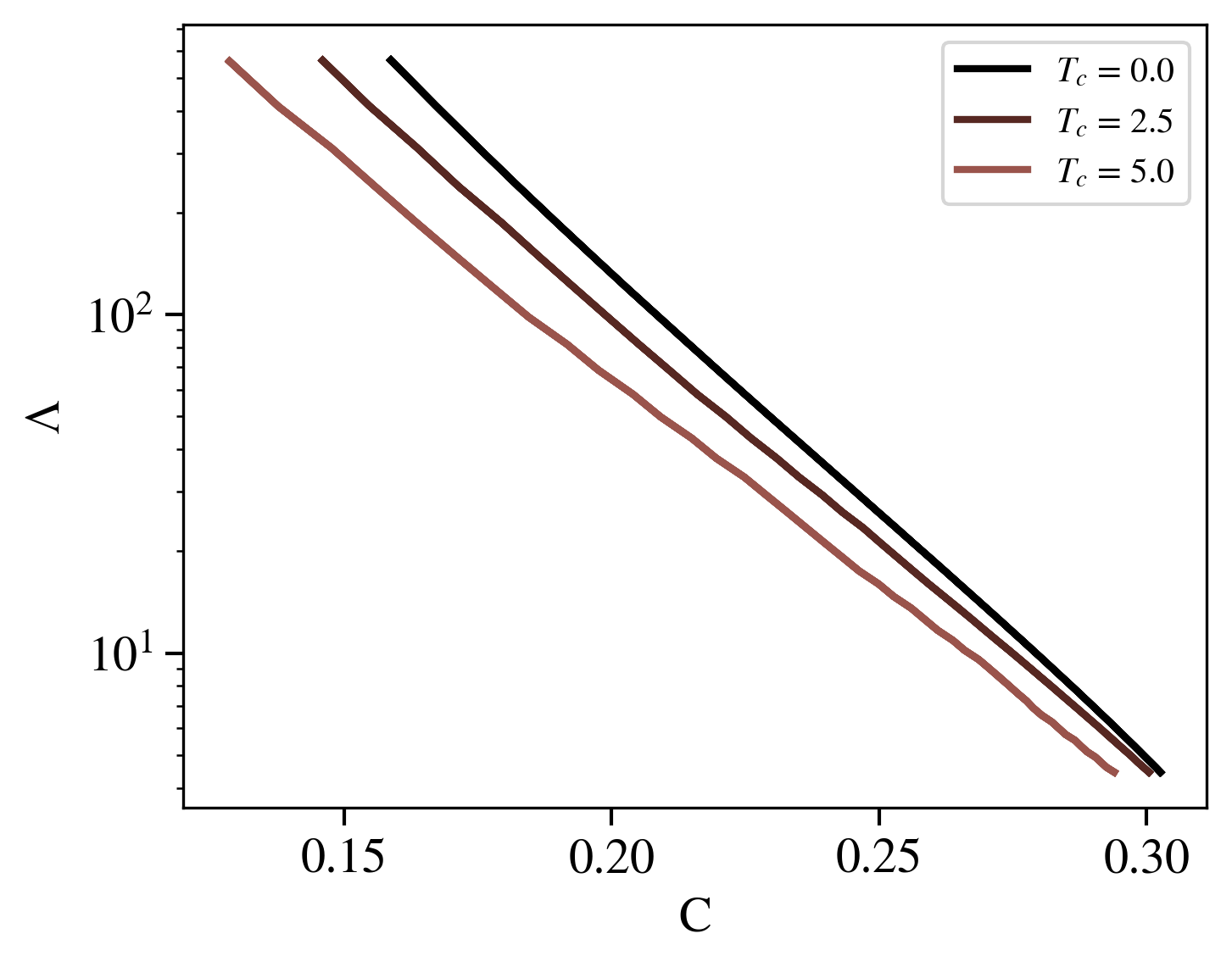}

    \caption{Dependence of the isentropic \emph{(top)} and globally thermally-equilibrated \emph{(bottom)} NS mass--radius relation \emph{(left)} and tidal deformability--compactness relation \emph{(right)} on varying the derivative $ s^{T, \mu_B}_{T=0,\mu_B}$ within the range 10--70 MeV.}
    \label{fig:dsdTdmuDifference}
\end{figure*}

First, we fix $s_T =1.3\times10^5~\mathrm{MeV}^2$ and vary $
s_{T, \mu_B}$ over the range 10-70 MeV.
The resulting M-R and $\Lambda$-C relations are shown in Fig.~\ref{fig:dsdTdmuDifference} for the isentropic and globally thermally-equilibrated configurations, respectively.
For the isentropic configurations, the largest fractional differences relative to the fiducial values adopted throughout this work (Eqs.~\eqref{eq:dsdTValue} and \eqref{eq:dsdTdmuValue}) are $1.4 \times10^{-3}$, $8.1 \times 10^{-4}$, and $8.8 \times 10^{-3}$ for mass, radius, and tidal deformability, respectively.
For the globally thermally-equilibrated configurations, the corresponding maximum fractional differences are $6.1 \times 10^{-4}$, $9.4 \times 10^{-4}$, and $1.7 \times 10^{-3}$. Thus, varying $s_{T, \mu_B}$ within the range reported by Mroczek et al.~\cite{Mroczek:2024sfp} has only a small effect in the macroscopic observables considered here.

\begin{figure*}[t]
    \centering

    \includegraphics[width=0.49\textwidth]{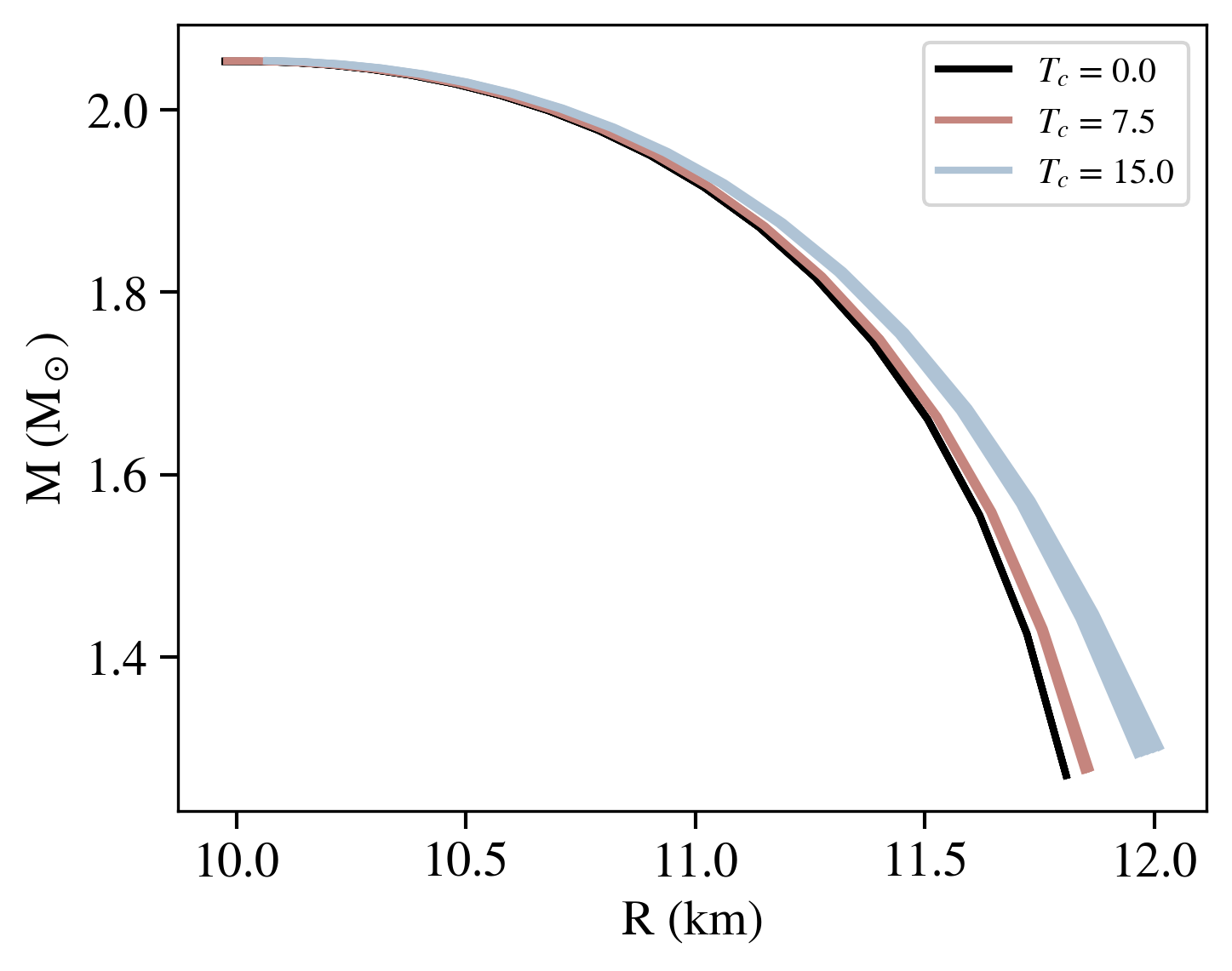}
    \includegraphics[width=0.49\textwidth]{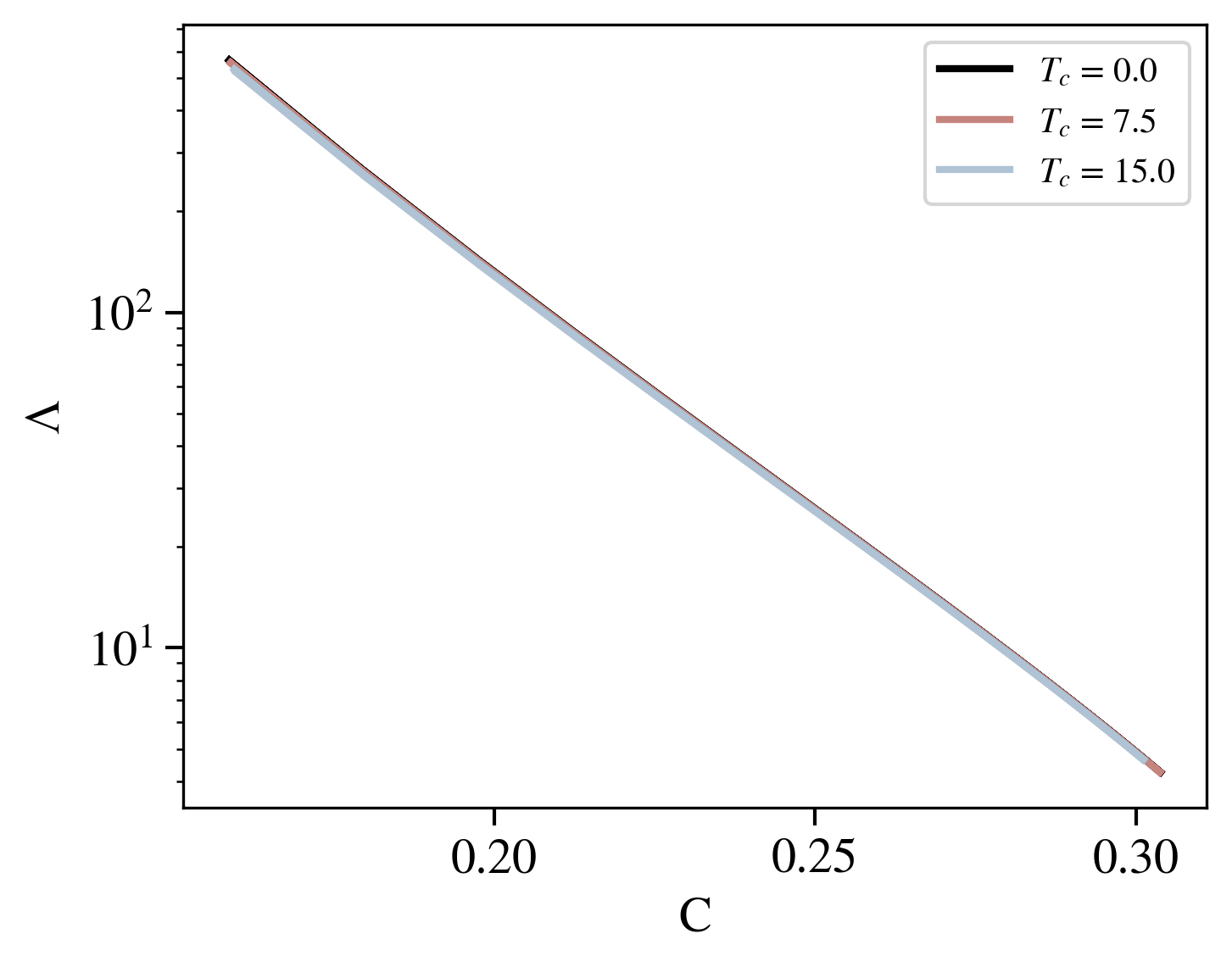}

    \includegraphics[width=0.49\textwidth]{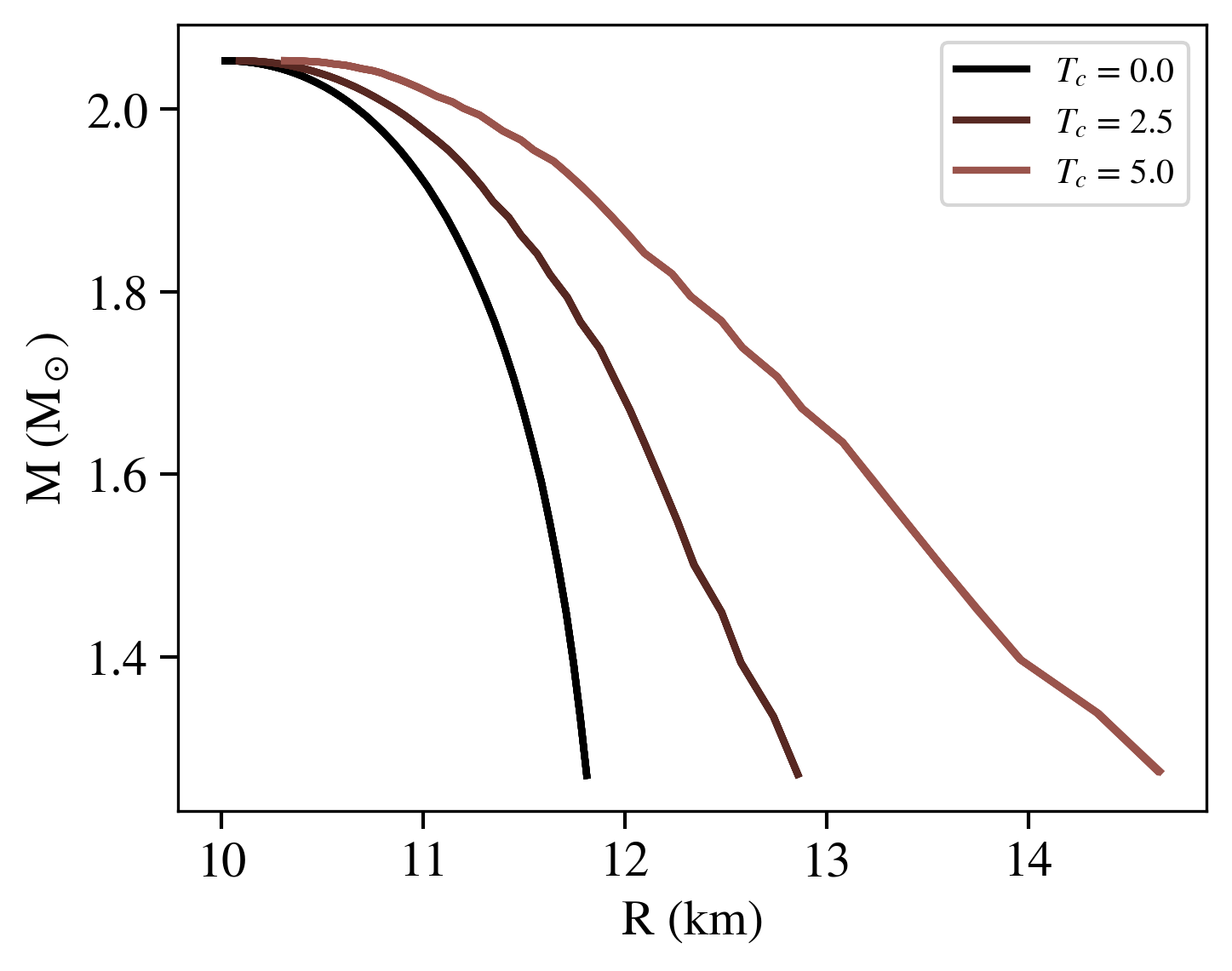}
    \includegraphics[width=0.49\textwidth]{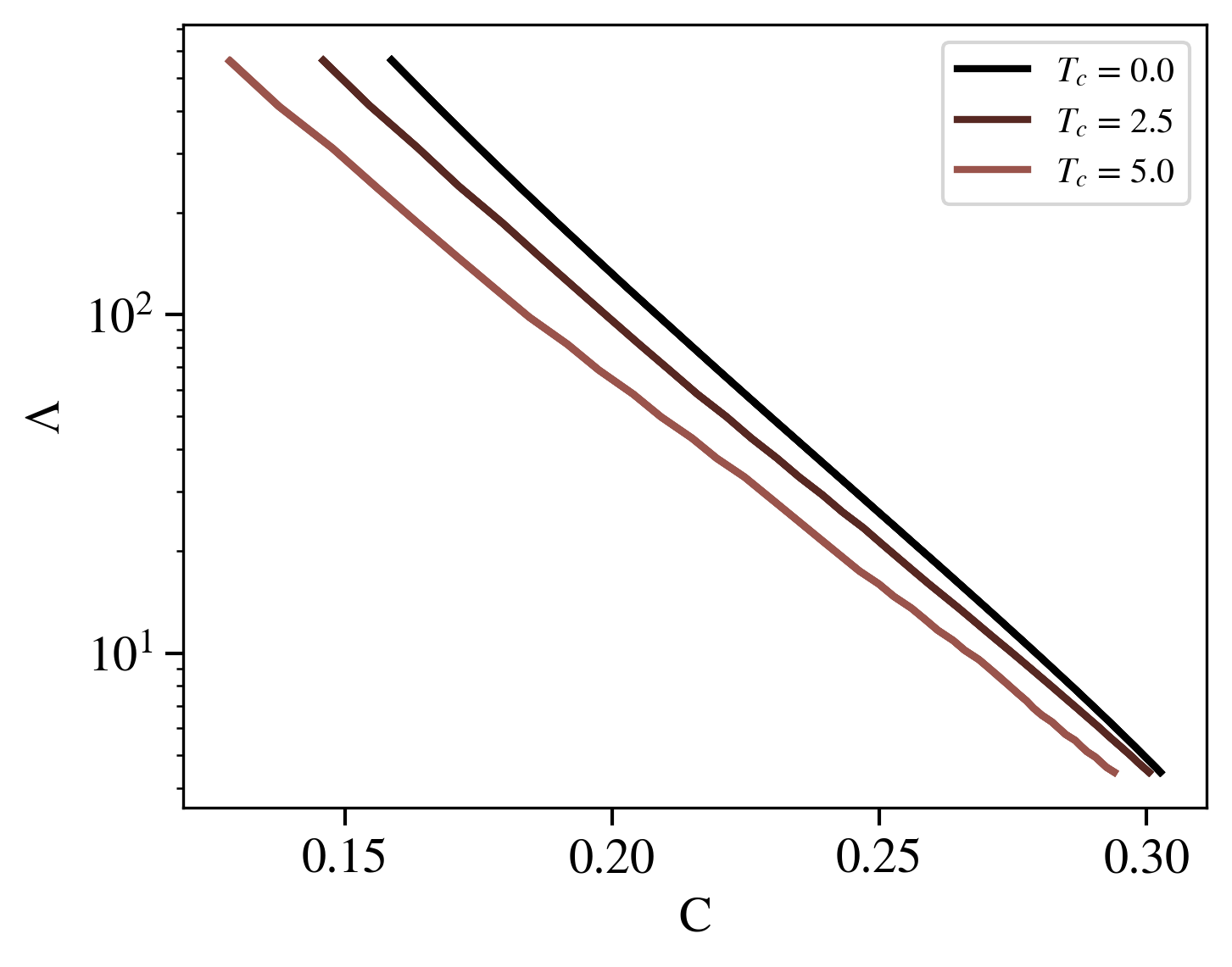}

    \caption{Dependence of the isentropic \emph{(top)} and globally thermally-equilibrated \emph{(bottom)} NS mass--radius relation \emph{(left)} and tidal deformability--compactness relation \emph{(right)} on varying the derivative $s^T_{T=0, \mu_B =1000 \mathrm{MeV}}$ over the range 1 --1.5 $\times 10^5$ MeV. }
    \label{fig:dsdTDifference}
\end{figure*}

We next fix $s_{T, \mu_B}$ = $50$ MeV and vary $s_T$ over the range 1.1 --1.5 $\times 10^5$ MeV$^2$.
The resulting M-R and $\Lambda$-C relations are shown in Fig.~\ref{fig:dsdTDifference} for the isentropic and globally thermally-equilibrated configurations, respectively.
For the isentropic configurations, the largest fractional differences relative to the fiducial values are $3.2 \times10^{-3}$, $2.1 \times 10^{-3}$, and $1.3 \times 10^{-2}$ for mass, radius, and tidal deformability, respectively. 
For the globally thermally-equilibrated configurations, the corresponding maximum fractional differences are $4.0 \times 10^{-4}$, $7.1 \times 10^{-4}$, and $1.8 \times 10^{-3}$.

These results indicate that the macroscopic observables are relatively insensitive to the precise values of the finite-temperature expansion coefficients over the ranges considered.
The largest sensitivity is observed in the isentropic tidal deformability, for which the maximum fractional variation is approximately 1.6\%.
Nevertheless, this variation remains modest compared with the broader range of physical behavior explored in this work.

\subsubsection{Integration Tolerance}

The stellar structure and tidal equations are integrated using an adaptive RK45 routine, for which the absolute and relative error tolerances and maximum integration step size may be specified.
These numerical choices are particularly relevant in the present calculation because the solution can develop rapidly varying gradients in certain regions, more notably near the core-crust transition and within the ideal gas atmosphere.

Throughout this work, we employ a relative tolerance of $10^{-8}$ and an absolute tolerance of $10^{-10}$.
These relatively stringent tolerances allow the adaptive integrator to resolve regions in which the thermodynamic quantities vary rapidly while maintaining numerical stability. 
We additionally impose a maximum integrator step of $0.1 r_c$, where $r_c$ is the initial radius used to begin the stellar integration.

The maximums step size is particularly relevant for the ideal gas atmosphere. 
In this region, the pressure and temperature can decrease rapidly near the stellar surface, and sufficiently large integration steps can cause the solver to step into an unphysical regime with negative thermodynamic quantities. 
For the ideal gas prescription, the baryon number density is related to the pressure and temperature through $n_B = Ap/T$.
Consequently, an integration step that produces an unphysical temperature and pressure can result in an invalid evaluation of the density and compromise the subsequent stellar integration. 
Limiting the maximum step size reduces the likelihood of overshooting and ensures the surface condition is adequately resolved.

\subsubsection{Lapse Rate}

As described in Sec.~\ref{sec:EoS}, the temperature within the ideal gas atmosphere for the globally thermally-equilibrated NSs is given by the lapse rate of an adiabatic gas.
The set of equations that describe this thermal gradient are Eqs.~\eqref{eq:ideal gas eps}, \eqref{eq:ideal gas nB}, and \eqref{eq:ideal gas dTdr}, namely
\begin{align}
    \frac{dT}{dr} = -\frac25 A m_N g.
\end{align}
The underlying assumption of the thermal gradient abiding by that of an adiabatic gas, which results in a steep and sudden decrease in temperature at the surface of the NS.
We therefore seek to quantify the impact of such an assumption on the macroscopic observables.

\begin{figure}[htbp]
    \centering
    \includegraphics[width=1\linewidth]{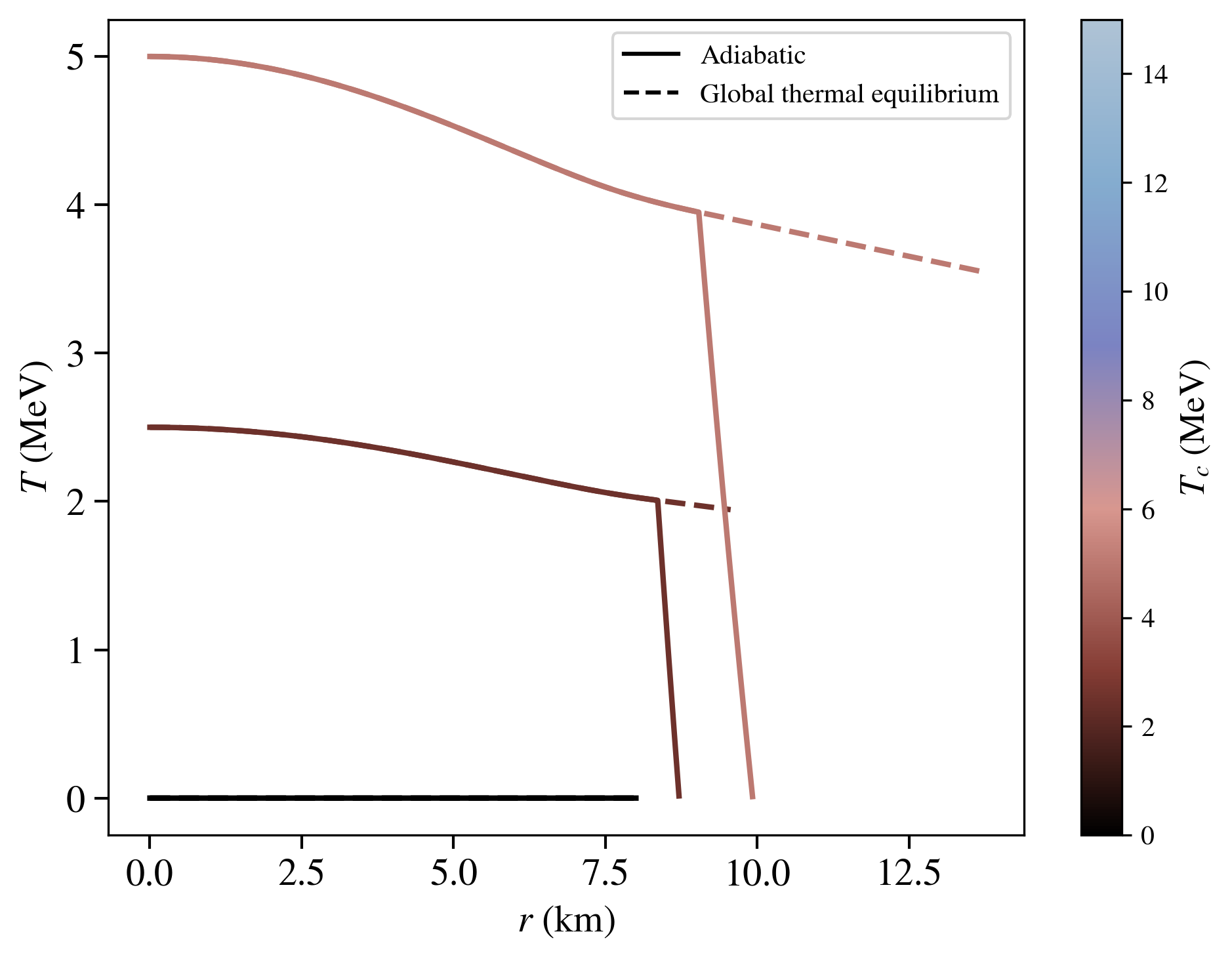}
    \caption{Temperature as a function of radius for the globally thermally-equilibrated configuration with central temperatures $T_c=0, 2.5, $ and 5 MeV. The dashed lines distinguish the runs where the thermal equilibrium thermal gradient is employed in the ideal gas atmosphere.}
    \label{fig:GTE_TvR_advsprev}
\end{figure}

With the knowledge of the impact of an extreme decrease in temperature, we seek to test the upper bound of this assumption and quantify the differences from our original treatment of an adiabatic gas.
To do so, we freeze the temperature gradient through the expression 
\begin{align}
    \frac{dT}{dr} = \left. \frac{dT}{dr} \right|_{\rm prev},
\end{align}
where $dT/dr|_{\rm prior}$ represents the last known value before the transition to the ideal gas atmosphere.
As expected for global thermal equilibrium, this results in the temperature maintaining a significant value without reaching zero at the surface, as seen in Fig.~\ref{fig:GTE_TvR_advsprev}.

The macroscopic properties that this variance in thermal gradient does not impact is the mass and tidal deformability. 
The maximum percent difference between $T_c = 0$ and 5 MeV for the mass with respect to the central energy density with an adiabatic gas gradient is $\sim 0.4 \%$, and using $dT/dr|_{\rm prior}$ similarly gives $\sim 0.4 \%$.
The maximum percent difference for the tidal deformability with respect to the central energy density with an adiabatic gas gradient is $\sim 0.2 \%$, while using $dT/dr|_{\rm prior}$ gives $\sim 0.8 \%$.
Despite this, as would be expected, the radius does experience a much more significant deviation from the cold assumption.
The maximum percent difference for the radius with respect to the central energy density with an adiabatic gas gradient is $\sim 26.7 \%$, while using $dT/dr|_{\rm prior}$ gives $\sim 70.4 \%$.
This result in radius is to be expected as we "smear" the atmosphere to higher radii, assuming temperature and therefore thermal pressure does not significantly reduce in the approach to the stellar surface.

\end{document}